\documentclass[reprint, twocolumn, amsmath, amssymb, aps, prl, superscriptaddress]{revtex4-2}
\usepackage[utf8]{inputenc}
\usepackage{amsthm,mathtools,bm}
\usepackage{physics}
\usepackage{graphicx}
\usepackage[colorlinks]{hyperref}
\hypersetup{linkcolor=magenta,urlcolor=blue,citecolor=blue}

\newtheorem{theorem}{Theorem}

\begin{document}

\title{Optimal Round Complexity of Quantum Weak Coin Flipping with Logarithmic Space}

\author{Xingze Qiu}
\email{xingze@tongji.edu.cn}
\affiliation{School of Physics Science and Engineering, Tongji University, Shanghai 200092, China}

\author{Jinfu Gu}
\affiliation{School of Physics Science and Engineering, Tongji University, Shanghai 200092, China}

\date{\today}

\begin{abstract}
Quantum weak coin flipping allows two mutually distrustful parties to generate a fair random bit with arbitrarily small cheating bias $\epsilon$, even against computationally unbounded adversaries. Determining the minimum number of communication rounds $R(\epsilon)$ needed to reach bias at most $\epsilon$ has remained open, with prior upper bounds exponential in $\epsilon^{-1}\ln(1/\epsilon)$ separated from Miller's universal lower bound exponential in $\epsilon^{-1/2}$. By constructing explicit finite point games, we establish $R(\epsilon) = {\rm exp}(\Theta(\epsilon^{-1/2}))$, or equivalently an optimal bias $\epsilon_{\mathrm{opt}}(T) = \Theta((\ln T)^{-2})$ as $T \to \infty$ when at most $T$ rounds are allowed. Replacing the continuum profile of conventional beta ladders with a fourth-power Chebyshev-Jackson profile lowers the required polynomial order from $\Theta(\epsilon^{-1})$ to $\Theta(\epsilon^{-1/2})$, while a symmetric kernel reconstruction keeps the total absolute move weight singly exponential. A sparse finite support and coordinate-preserving compilation allow the resulting protocols to use at most $(7/2)\log_2(1/\epsilon) + O(1)$ qubits during honest execution.
\end{abstract}

\maketitle

\textit{Introduction}---Generating a fair random bit between remote, mutually distrustful parties is a foundational task in two-party cryptography~\cite{Blum1983}. In the corresponding classical model without setup or computational assumptions, nontrivial weak coin flipping is impossible, as at least one dishonest party can force a preferred outcome (cheating bias $1/2$)~\cite{Cleve1986,AmbainisMulti,Aharonov2016,Miller2020}. Quantum coin flipping was introduced by Bennett and Brassard~\cite{Bennett1984}, and subsequent protocols achieved bias strictly below $1/2$ against unrestricted adversaries~\cite{Spekkens2002,KerenidisNayak2004,Mochon2004,Mochon2005,Ambainis2004}, even though ideal zero-bias coin tossing remains impossible~\cite{Lo1998}. In \emph{strong} coin flipping (where a cheater seeks to force either outcome), the bias cannot drop below $1/\sqrt{2} - 1/2$~\cite{Kitaev2002,AmbainisMulti,Chailloux2009,ChaillouxKerenidis2017}. By contrast, \emph{weak coin flipping} (WCF), where Alice favors $0$ and Bob favors $1$, permits arbitrarily small positive bias $\epsilon > 0$, as established by Mochon~\cite{Mochon2007} following earlier protocols~\cite{Spekkens2002,KerenidisNayak2004,Mochon2004,Mochon2005}. WCF also underpins optimal strong coin flipping, bit commitment, and dice rolling~\cite{Chailloux2009,Chailloux2011,ChaillouxKerenidis2017,Aharon2010}, and has motivated photonic protocols and experiments~\cite{Bozzio2020,Neves2023}.

Following Mochon's existence proof~\cite{Mochon2007}, a central question is how fast the minimum round count $R(\epsilon)$ must grow as $\epsilon \to 0^+$ in the standard stand-alone model without cheating penalties~\cite{Wu2025,Arora2025b}. Using point games, Aharonov \emph{et al.}~\cite{Aharonov2016} achieved an upper bound exponential in $\epsilon^{-1}\ln(1/\epsilon)$ with $O(\log_2(1/\epsilon))$ qubits of honest quantum memory; subsequent work gave explicit transition operators~\cite{Arora2019,Arora2021,Arora2025}. Conversely, Miller~\cite{Miller2020,Miller2022} strengthened Ambainis's $\Omega(\ln\ln(1/\epsilon))$ bound~\cite{Ambainis2004} to a universal lower bound $R(\epsilon) \ge {\rm exp}(\Omega(\epsilon^{-1/2}))$ valid for all standard protocols without any \emph{a priori} bound on local computation or register size. Whether this lower-bound exponent can be matched while retaining logarithmic quantum memory has remained open.

In this work, we close this gap, establishing $R(\epsilon) = {\rm exp}(\Theta(\epsilon^{-1/2}))$ [equivalently, $\epsilon_{\mathrm{opt}}(T) = \Theta((\ln T)^{-2})$ as $T \to \infty$ for at most $T$ rounds] via protocols holding at most $(7/2)\log_2(1/\epsilon) + O(1)$ qubits at any instant during honest execution. Our construction combines two quantitative improvements. First, whereas beta-ladder profiles~\cite{Mochon2007,Pelchat2013,Aharonov2016} shrink their second moment only as $d^{-1}$ in degree $d$ [requiring $d = \Theta(\epsilon^{-1})$ within that family], our fourth-power Chebyshev-Jackson profile achieves $d^{-2}$ decay, lowering the construction order to $n = \Theta(\epsilon^{-1/2})$, while a symmetric Cauchy representation and controlled kernel reconstruction realize it at singly exponential absolute weight ${\rm exp}(O(\epsilon^{-1/2}))$. Second, this weight bound limits the logarithmic window to $O(n)$; combined with analytic discretization at spacing $\Theta(n^{-1})$ and fixed-radius couplings, this yields $O(n^2)$ coordinates and $O(n^3)$ matrix entries, so support-reusing scheduling and sparse message-space compilation run on fixed registers using logarithmically many qubits.

\textit{Model and main result}---We study the standard stand-alone WCF model~\cite{Spekkens2002,Mochon2007,Aharonov2016,Miller2020}, where Alice favors $0$ and Bob favors $1$. Starting from a product state across the two parties with no preshared randomness or entanglement, they exchange a finite-dimensional quantum message register over a noiseless channel along a fixed finite alternating schedule, applying arbitrary local quantum channels between transmissions. Honest execution of a protocol $\Pi$ outputs the same uniformly random bit without aborting; upon detecting cheating, an honest party may output $\perp$, which never counts as a win. A cheater may use arbitrarily large private ancillas and unrestricted local operations.

Let $P_A^*(\Pi)$ be the supremum over Alice's strategies of the unconditional probability that honest Bob outputs $0$, and define $P_B^*(\Pi)$ symmetrically for honest Alice outputting $1$ when Bob cheats. Then $P^*(\Pi) := \max\{P_A^*(\Pi), P_B^*(\Pi)\}$ sets the cheating bias $P^*(\Pi) - 1/2$. Two resources quantify the cost of small bias, namely the number of single-direction messages $r(\Pi)$ (one round per transmission), measuring sequential communication cost, and the peak total qubits $q(\Pi)$ held simultaneously during honest execution across private, message, and auxiliary registers (counting the traveling message register once), measuring honest quantum memory. The optimal round complexity $R(\epsilon) := \min_{\Pi:\,P^*(\Pi)\le 1/2+\epsilon} r(\Pi)$ minimizes $r(\Pi)$ over all fair protocols of bias at most $\epsilon$, with no limit on $q(\Pi)$ [Supplemental Material (SM), Sec.~S2.1~\cite{OurSM}].

\begin{theorem}\label{thm:main}
There exist absolute constants $c_1, c_2, \epsilon_0 > 0$ such that for all $0 < \epsilon < \epsilon_0$,
\begin{equation}\label{eq:main_bound}
\exp(c_1\epsilon^{-1/2}) \le R(\epsilon) \le \exp(c_2\epsilon^{-1/2}).
\end{equation}
Moreover, for every $0 < \epsilon < \epsilon_0$, there exists a finite-dimensional, stand-alone WCF protocol $\Pi_\epsilon$ with fair honest outcomes satisfying $P^*(\Pi_\epsilon) \le 1/2 + \epsilon$, $r(\Pi_\epsilon) \le {\rm exp}(c_2\epsilon^{-1/2})$, and peak honest quantum memory
\begin{equation}\label{eq:space_bound}
q(\Pi_\epsilon) \le \frac{7}{2}\log_2(1/\epsilon) + O(1),
\end{equation}
where the $O(1)$ term is bounded independently of $\epsilon$.
\end{theorem}

\begin{figure}[t]
\centering
\includegraphics[width=1\columnwidth]{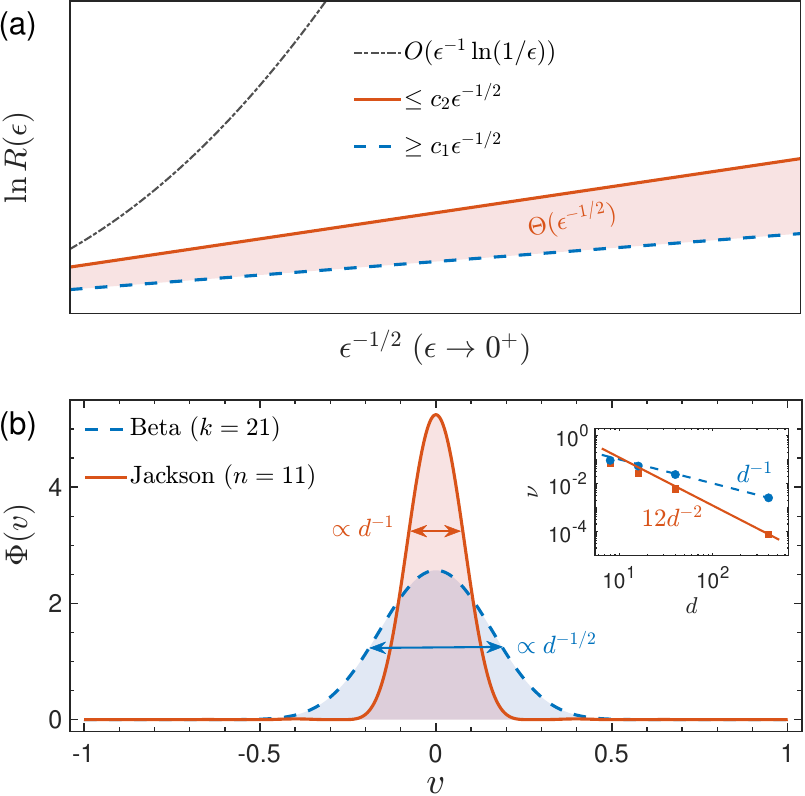}
\caption{Optimal round scaling and polynomial concentration. (a) Schematic asymptotic bounds on $\ln R(\epsilon)$ versus $\epsilon^{-1/2}$ as $\epsilon \to 0^+$, where our upper bound matches Miller's lower-bound scale~\cite{Miller2020}, closing the gap to Ref.~\cite{Aharonov2016} and determining the shaded $\Theta(\epsilon^{-1/2})$ band. (b) Normalized beta ($k=21$) and fourth-power Chebyshev-Jackson ($n=11$) continuum profiles $\Phi(v)$ at equal degree $d = 40$, with horizontal arrows spanning $[-\sqrt{\nu}, \sqrt{\nu}]$ where $\nu := \int_{-1}^1 v^2 \Phi(v)\,dv$; the inset compares numerical second moments $\nu$ at $d = 4(n-1) \in \{8, 16, 40, 400\}$ against $\nu_{\mathrm{B}}(d) \sim d^{-1}$ and $\nu_{\mathrm{J}}(d) \sim 12d^{-2}$ (SM Sec.~S3~\cite{OurSM}).}
\label{fig:concentration}
\end{figure}

Figure~\ref{fig:concentration}(a) shows how Eq.~\eqref{eq:main_bound} closes the exponential gap between the prior $O(\epsilon^{-1}\ln(1/\epsilon))$ upper-bound scale on $\ln R(\epsilon)$ and Miller's $\Omega(\epsilon^{-1/2})$ lower-bound scale, placing $\ln R(\epsilon)$ between two positive constant multiples of $\epsilon^{-1/2}$. Equivalently, for at most $T$ messages [$r(\Pi) \le T$], inverting Eq.~\eqref{eq:main_bound} yields an optimal bias $\epsilon_{\mathrm{opt}}(T) := \inf_{r(\Pi)\le T}[P^*(\Pi) - 1/2] = \Theta((\ln T)^{-2})$ as $T \to \infty$, with the upper-bound scaling achieved using at most $7\log_2\ln T + O(1)$ qubits of honest memory (SM Corollary~S16~\cite{OurSM}); no finite-dimensional local computation or register size can bypass this interaction cost. Conversely, the constructed protocols reuse the same registers throughout execution, so peak honest memory depends on the coordinate support rather than the number of scheduled cycles. For $m$-bit precision ($\epsilon = 2^{-m}$), rounds scale as ${\rm exp}(\Theta(2^{m/2}))$ (doubly exponential in $m$), yet $\Pi_\epsilon$ holds at most $(7/2)m + O(1)$ qubits at any instant (linear in $m$). Theorem~\ref{thm:main} thus matches Miller's optimal $\epsilon^{-1/2}$ round exponent within one protocol family while tightening the honest memory bound to coefficient $7/2$.

\textit{Point games and time-independent moves}---The lower bound in Eq.~\eqref{eq:main_bound} follows from Miller's theorem~\cite{Miller2020} after aligning conventions (SM Sec.~S2.1~\cite{OurSM}). For the upper bounds, Kitaev and Mochon's \emph{point-game} framework~\cite{Mochon2007,Aharonov2016} avoids optimizing over all cheating strategies by placing positive semidefinite security operators on Alice's and Bob's private registers. Their expectation values cannot increase under prescribed dual inequalities, even against arbitrary attacks, and at termination they upper-bound the opponent's winning probability. Acting on separate registers, the two operators commute; projecting the honest joint state onto their joint eigenspaces defines a finitely supported probability distribution $\sum_i w_i [x_i, y_i]$ ($\sum_i w_i = 1$) on $[0,\infty)^2$, where $[x, y]$ is a unit point mass (weight $1$) at $(x, y)$ and $w_i$ are squared projection norms. This spectral distribution represents the honest state mathematically, and the protocol need not measure the security operators during execution. A point game tracks it \emph{backward in protocol time} from $p_0 = \tfrac{1}{2}[0,1] + \tfrac{1}{2}[1,0]$, obtained by choosing terminal certificates matching the winning projectors on honest outcome spaces. Moving backward, only one party acts locally per round while the other's spectral label stays fixed, so Alice redistributes weight along horizontal lines (constant $y$) and Bob along vertical lines (constant $x$), coherently across parallel lines. Conversely, a matrix-realizable game merging all weight into $p_\beta = [\beta, \beta]$ compiles in reverse time into a fair protocol initialized in a product state with initial expectation value $\beta$ for both operators, certifying $P_A^*, P_B^* \le \beta$~\cite{Aharonov2016}; it thus suffices to reach $\beta \le 1/2 + \epsilon$ (SM Sec.~S2.2~\cite{OurSM}).

Along a line, an equal-total-mass transition $p_{\mathrm{in}} \to p_{\mathrm{out}}$ is \emph{expressible by matrices} (EBM) if finite-dimensional Hermitian operators $0 \preceq X \preceq Y$ and a common vector $|\psi\rangle$ have squared projection norms onto the eigenspaces of $X$ and $Y$ yielding $p_{\mathrm{in}}$ and $p_{\mathrm{out}}$. In reverse time ($p_{\mathrm{out}} \to p_{\mathrm{in}}$), $|\psi\rangle$ links honest states via a local unitary and consistency check, while $X \preceq Y$ preserves security against arbitrary attacks (SM Secs.~S2.3 and~S6.2~\cite{OurSM}). Writing $g := p_{\mathrm{out}} - p_{\mathrm{in}}$ [$\sum_x g(x) = 0$], operator inversion reverses matrix order~\cite{Loewner1934,Donoghue1974,Bhatia1997,Simon2019}, so $0 \preceq X \preceq Y$ implies $F_\lambda(X) \preceq F_\lambda(Y)$ for $F_\lambda(x) := x/(x + \lambda)$ ($\lambda > 0$), giving Loewner's validity test $\sum_x F_\lambda(x)g(x) \ge 0$ for all $\lambda > 0$ (forbidding isolated downward shifts). Conversely, any nonzero $g$ passing every test strictly with $\sum_x x\,g(x) > 0$ is \emph{strictly valid} and guaranteed to be EBM~\cite{Aharonov2016,Arora2025} (SM Sec.~S2.3~\cite{OurSM}).

Finding a sequential $N$-step game $p_0 \to \cdots \to p_N = p_\alpha$ directly is hard because every intermediate $p_k$ must stay nonnegative. Following Mochon~\cite{Mochon2007}, we temporarily omit time order by telescoping $p_k - p_{k-1}$ and grouping horizontal and vertical changes into signed net moves $H$ and $V$ obeying $H + V = p_\alpha - p_0$ ($p_\alpha = [\alpha, \alpha]$). By linearity, $H$ and $V$ stay valid on their lines even though $p_0 + H$ and $p_0 + V$ may have negative entries, defining a \emph{time-independent point game} (TIPG). Its total absolute weight $\lVert H \rVert_1 + \lVert V \rVert_1$ links directly to rounds. Each sequential step obeys $\lVert p_k - p_{k-1} \rVert_1 \le 2$, giving $\lVert H \rVert_1 + \lVert V \rVert_1 \le 2N$~\cite{Miller2020}; conversely, catalytic scheduling~\cite{Aharonov2016} restores nonnegative configurations on a strictly valid finite TIPG with rounds bounded by $\lVert H \rVert_1 + \lVert V \rVert_1$ times polynomial factors in the coordinate range and $(\beta - \alpha)^{-1}$ (SM Sec.~S2.4~\cite{OurSM}). Proving Theorem~\ref{thm:main} thus reduces to constructing strictly valid finite TIPGs, indexed by odd $n$, with endpoint excess $O(n^{-2})$, weight ${\rm exp}(O(n))$, polynomial positive coordinates, $O(n^2)$ labels per direction, and $O(n^3)$ occupied coordinate pairs (SM Sec.~S1~\cite{OurSM}). Below, we reduce symmetric TIPGs to a one-dimensional concentration target, realize an inverse-square profile at singly exponential weight on a finite grid, and then schedule and compile these moves onto fixed registers.

\textit{From security to concentration}---Restricting to symmetric TIPGs ($V = H^\top$), interior horizontal and vertical weights cancel everywhere in $(0,\infty)^2$ except at $[\alpha, \alpha]$. Indexing positive coordinates as $(\alpha/r, \alpha/s)$ on finite $S \subset (0,\infty)$ ($1 \in S$) and setting $M_{rs} := 2H(\alpha/r, \alpha/s)$ turns interior balance into $M + M^\top = 2E$ ($E_{11} = 1$, $0$ elsewhere). Since $F_\lambda(0) = 0$ and $F_\lambda(\alpha/r) = z/(r + z)$ ($z := \alpha/\lambda > 0$), line validity becomes $\sum_{r\in S} M_{rs}/(r + z) \ge 0$ for all $s \in S$ and $z > 0$, defining an \emph{admissible} matrix (SM Sec.~S2.5~\cite{OurSM}).

Although $M$ has signed entries, multiplying the Cauchy inequality by $z$ and letting $z \to \infty$ gives nonnegative column sums $\pi_s := \sum_{r\in S} M_{rs} \ge 0$, summing $M + M^\top = 2E$ fixes $\sum_{s\in S} \pi_s = 1$, and combining $z \to 0^+$ with $M + M^\top = 2E$ yields $\sum_{s\in S} \pi_s/s \le 2$ (SM Sec.~S2.5~\cite{OurSM}). Balancing each $\pi_s$ onto the axes completes $M$ into a valid symmetric TIPG if and only if $\alpha \ge \kappa(M) := \sum_{s\in S} s\pi_s$, as follows from resolvent convexity and its small-$\lambda$ expansion, adding at most $3$ to $\lVert M \rVert_1$ (SM Proposition~S1~\cite{OurSM}). Averaging $(s - 1/2)^2/s = s - 1 + 1/(4s)$ over $\pi_s$ yields
\begin{equation}\label{eq:bias_decomp}
\kappa(M) - \frac{1}{2} = \sum_{s\in S} \pi_s \frac{(s - 1/2)^2}{s} + \frac{1}{4}\!\left(2 - \sum_{s\in S}\frac{\pi_s}{s}\right),
\end{equation}
where both terms are nonnegative [so $\kappa(M) \ge 1/2$]. Reducing $\kappa(M) - 1/2$ thus requires concentrating $\pi_s$ near $s = 1/2$ while nearly saturating $\sum_s \pi_s/s \le 2$.

To eliminate the reciprocal-moment slack in a continuum reference target, set $s = (1 + v)/2$ [$v \in (-1, 1)$] and tilt any even normalized density $\Phi(v) \ge 0$ on $[-1, 1]$ into $(1 + v)\Phi(v)$ (SM Sec.~S3~\cite{OurSM}). Evenness preserves unit mass, while $(1 + v)$ cancels $1/s = 2/(1 + v)$ to fix the reciprocal moment at $2$, removing the second term of Eq.~\eqref{eq:bias_decomp}. Taking the mean of $s$ gives
\begin{equation}\label{eq:moment}
\kappa^{\mathrm{cont}} - \frac{1}{2} = \frac{\nu}{2}, \qquad \nu = \int_{-1}^{1} v^2\Phi(v)\,dv.
\end{equation}
The remaining design task is to sharpen $\nu$ while realizing $(1 + v)\Phi(v)$ via admissible signed moves of controlled absolute weight.

\textit{Concentration at controlled weight}---In the centered coordinate $v$, the continuum profile behind Mochon's beta ladder is proportional to $(1 - v^2)^{k-1}$ of degree $d = 2(k - 1)$~\cite{Mochon2007,Pelchat2013,Aharonov2016}. Its Gaussian-like peak of width $\Theta(d^{-1/2})$ has second moment $\nu_{\mathrm{B}}(d) = (d + 3)^{-1} \sim d^{-1}$ (SM Sec.~S3.1~\cite{OurSM}), requiring $d = \Theta(\epsilon^{-1})$ via Eq.~\eqref{eq:moment} within this family. For odd $n \ge 3$, we instead introduce the normalized fourth-power Chebyshev-Jackson profile~\cite{Jackson1912,DeVore1993},
\begin{equation}\label{eq:profile}
\Phi_n(v) = \frac{Q_n(v)}{\int_{-1}^{1} Q_n(w)\,dw}, \qquad Q_n(v) = \left(\frac{T_n(v)}{nv}\right)^4,
\end{equation}
where $T_n(\cos\varphi) = \cos(n\varphi)$ is the first-kind Chebyshev polynomial, $Q_n(0) = 1$, and $d = 4(n - 1)$. For odd $n$, $Q_n(v) = [\sin(n\arcsin v)/(nv)]^4$, which converges to $(\sin\tau/\tau)^4$ under the peak scaling $v = \tau/n$, giving central width and normalization integral both $\Theta(n^{-1})$. In $[T_n(v)/(nv)]^p$, $p = 2$ leaves an $(n|v|)^{-2}$ tail envelope whose normalized second moment stays $\Theta(n^{-1})$; taking $p = 4$ suppresses the tail envelope to $(n|v|)^{-4}$, yielding $\nu_n \sim 3/(4n^2)$, or $\nu_{\mathrm{J}}(d) := \nu_n \sim 12 d^{-2}$ (SM Lemma~S3 and Theorem~S4~\cite{OurSM}). This inverse-square scaling is also order-optimal among normalized nonnegative polynomial densities of bounded degree (SM Proposition~S5~\cite{OurSM}). At $d = 40$ [Fig.~\ref{fig:concentration}(b)], $\Phi_{11}$ nearly halves $\sqrt{\nu}$ and cuts $\nu$ roughly fourfold relative to the beta profile ($k = 21$), while the inset shows the $d^{-1} \to 12 d^{-2}$ shift lowering the required order to $n = \Theta(\epsilon^{-1/2})$.

To convert this concentration into a matching round upper bound, we must realize $\Phi_n$ at singly exponential weight ${\rm exp}(O(n))$; factorial weight $(4n)! = {\rm exp}(\Theta(n\ln n))$ would leave an extra logarithm in the round exponent. We achieve ${\rm exp}(O(n))$ weight in three stages. First, for a cutoff $0 < a < 1$ and scale $\theta > 0$, we separate cancellation ($M + M^\top = 2E$) from positivity by mapping $s_j \in (a, 1)$ to positive nodes $x_j = (s_j - a)/(1 - s_j)$ and setting $M_{ij} \propto (s_j - s_i)W_{ij}$ with real symmetric $W = W^\top$ (fixing row and column $s = 1$ accordingly). Admissibility then reduces to nonnegative column transforms $w_j(t) := \sum_i W_{ij}/(x_i + t)$ obeying $\theta\sum_j w_j(t) \le 1$ on $t \in [a, 1]$, where $t = 1$ sets $\pi_{s_j} = \theta w_j(1)$ (SM Theorem~S2~\cite{OurSM}).

Second, placing the nodes on a uniform logarithmic grid $x_j = e^{jh}$ of spacing $h$ with symmetric couplings $h\sqrt{x_i x_j}\,c_{i-j}$ ($c_{-\ell} = c_\ell$) turns node ratios into shifts, giving $w_j(t) = h e^{u/2}\sum_\ell c_\ell K(u + \ell h)$ on every complete interior column, with $K(u) := [2\cosh(u/2)]^{-1}$ and $u := \ln(x_j/t)$. Varying $j$ or $t$ merely shifts $u$, so positivity of one symmetric shift sum on $\mathbb{R}$ ensures positivity of all complete interior responses. Under $v = \tanh(u/2)$, the identities $e^{u/2}K(u) = (1 + v)/2$ and $dv/du = (1 - v^2)/2$ transform $(1 + v)\Phi_n(v)\,dv$ into $e^{u/2}(1 - v^2)\Phi_n(v)K(u)\,du$, reducing the discrete target to approximating $(1 - v^2)\Phi_n(v)K(u)$ by a symmetric shift sum of $K$ (SM Secs.~S3.3 and~S4~\cite{OurSM}).

Third, $K' = -vK/2$ expresses multiplication by powers of $v$ recursively through derivatives of $K$, compensating for the factorial weights of increasing derivative order and keeping the factorial-weighted differential norm within ${\rm exp}(O(n))$ (SM Lemma~S6~\cite{OurSM}). Approximating these derivatives via symmetric Lagrange interpolation over a fixed continuous radius~\cite{Fornberg1988} avoids the naive $h^{-4n} = {\rm exp}(\Theta(n\ln n))$ amplification of direct shrinking-mesh stencils, transferring the bound to signed shift weights of total magnitude $\Lambda \le {\rm exp}(O(n))$, while a small positive central correction renders the sum strictly positive on $\mathbb{R}$ (SM Proposition~S7~\cite{OurSM}). Because this spans the infinite line, we next restrict it to finitely many nodes.

\textit{Finite realization}---To obtain a finite-dimensional protocol for each odd $n$, we truncate the logarithmic grid while preserving concentration, singly exponential weight, and strict validity. Analytic quadrature keeps discretization error exponentially small at suitable spacing $h = \Theta(n^{-1})$~\cite{TrefethenWeideman2014} (SM Lemma~S8~\cite{OurSM}), while $\Lambda \le {\rm exp}(O(n))$ allows a window of length $O(\ln\Lambda + \ln n) = O(n)$ keeping omitted tails and accumulated reconstruction error well below $n^{-2}$. Any finite admissible matrix obeys $\kappa(M) - 1/2 \ge (\min S)/4$, requiring $\min S = O(n^{-2})$ for $O(n^{-2})$ excess (SM Sec.~S2.5~\cite{OurSM}); choosing the smaller cutoff $a = n^{-4}$ keeps the cutoff shift subleading and yields a finite reciprocal coordinate set $S_n \subset (n^{-4}, 1]$ of size $|S_n| = O(n^2)$, while coupling each node to $O(n)$ neighbors within the fixed radius leaves $O(n^3)$ nonzero entries.

\begin{figure}[t]
\centering
\includegraphics[width=1\columnwidth]{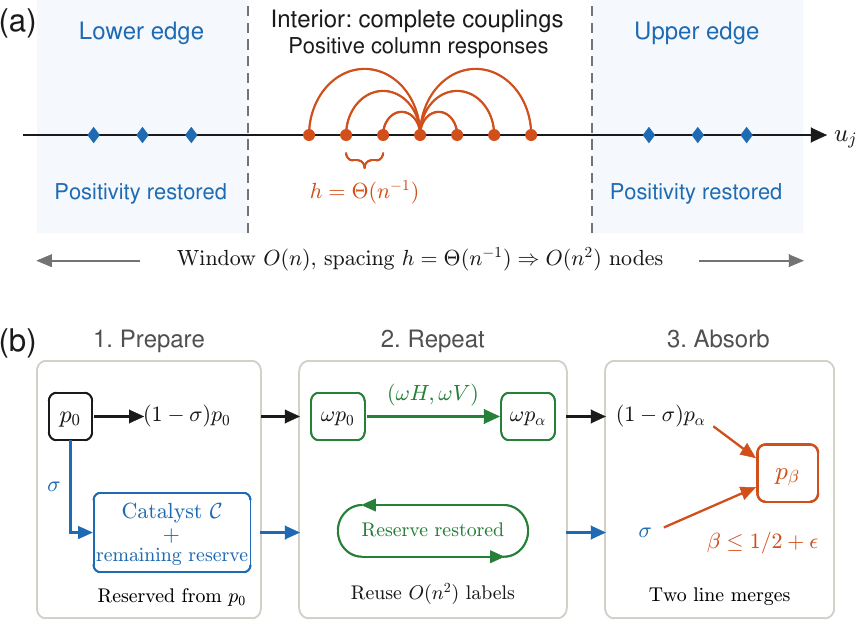}
\caption{Finite realization and scheduling (schematic). (a) A logarithmic window of length $O(n)$ with spacing $h = \Theta(n^{-1})$ contains $O(n^2)$ nodes; symmetric truncation preserves $M + M^\top = 2E$, representative red arcs indicate couplings within the fixed logarithmic radius covering $O(n)$ neighbors per interior node with positive column responses, and boundary corrections restore positivity at both ends. (b) Catalytic scheduling, where a reserved fraction $\sigma$ of $p_0$ supplies catalyst $\mathcal{C}$ and remaining reserve; each scaled pair $(\omega H, \omega V)$ transfers bulk mass $\omega$ while restoring the reserve and reusing a fixed set of $O(n^2)$ labels whose global occupied-pair union has size $O(n^3)$, and coordinate raises with two line merges absorb the reserve into $p_\beta$ ($\beta \le 1/2 + \epsilon$). See SM Figs.~S1 and~S2~\cite{OurSM}.}
\label{fig:grid_catalyst}
\end{figure}

Symmetric truncation preserves $M + M^\top = 2E$ identically, but omitting outer couplings near both ends can make boundary-column responses negative [Fig.~\ref{fig:grid_catalyst}(a)]. Since $(s_j - s_i)$ vanishes on the diagonal, adding $\Delta_j$ to $W_{jj}$ shifts $w_j(t)$ by $\Delta_j/(x_j + t)$ without altering entries of $M$ away from $s = 1$ or violating $M + M^\top = 2E$, restoring positivity independently at both edges (canceling the non-decaying part at the upper edge). Setting $\theta = (1 + a)^{-1}$ supplies a small normalization margin keeping column $s = 1$ strictly positive; both corrections add only lower-order $O(n^{-4})$ endpoint errors (SM Sec.~S5~\cite{OurSM}).

Denoting by $M_n$ the resulting finite admissible matrix on $S_n \subset (n^{-4}, 1]$ obtained from these truncated, boundary-repaired couplings associated with $\Phi_n$, SM Theorem~S9~\cite{OurSM} establishes
\begin{equation}\label{eq:Mn_bounds}
\begin{aligned}
\kappa(M_n) - \frac{1}{2} &= \frac{3}{8n^2} + o(n^{-2}), \\
\lVert M_n \rVert_1 &\le \exp(O(n)), \qquad |S_n| = O(n^2),
\end{aligned}
\end{equation}
with $\operatorname{nnz}(M_n) = O(n^3)$ nonzero entries. Completing $M_n$ at any $\alpha \in (\kappa(M_n), 1)$ places all positive game coordinates ($\alpha/s$) in $[1/2, B]$ with $B = n^4$. Because every Cauchy test of $M_n$ holds strictly down to $z = 0$ and $\alpha > \kappa(M_n)$ is strict on the axes, every nonzero completed line move is strictly valid and hence EBM-realizable without perturbing its coordinate labels (SM Theorem~S9 and Lemma~S12~\cite{OurSM}; Refs.~\cite{Aharonov2016,Arora2025}). It remains to schedule these moves in time and compile them onto fixed registers.

\textit{Round and memory bounds}---Choose odd $n = \Theta(\epsilon^{-1/2})$ with a sufficiently large constant so that $\kappa(M_n) < \alpha := 1/2 + \epsilon/2$. The completed TIPG obeys $H + V = p_\alpha - p_0$ with $\lVert H \rVert_1 \le {\rm exp}(O(n))$ and positive coordinates in $[1/2, B]$ ($B = n^4$). To restore legal temporal order, catalytic scheduling~\cite{Mochon2007,Aharonov2016} [Fig.~\ref{fig:grid_catalyst}(b)] reserves a fraction $\sigma$ of $p_0$ and uses $O(1)$ simple EBM splits and monotone raises to prepare a catalyst $\mathcal{C}$ of mass $\Theta(\sigma)$ proportional to the negative part $H^-$ of $H$. Choosing sufficiently small equal portions $\omega$ obeying $\omega H^- \le \mathcal{C}$ pointwise ensures that applying $\omega H$ leaves the intermediate configuration nonnegative, while $\omega V$ completes $\omega(p_\alpha - p_0)$, shifting bulk mass $\omega$ from $p_0$ to $p_\alpha$ and restoring the reserve intact. Repeating $O(1 + \lVert H \rVert_1/\sigma)$ pairs on the same labels moves $(1 - \sigma)p_0$ to $(1 - \sigma)p_\alpha$.

To absorb the reserve $\sigma$ into $p_\beta = [\beta, \beta]$, we raise it to $[B, B]$ and shift bulk mass $\sqrt{\sigma} - \sigma$ horizontally to $[B, \alpha]$, balancing the vertical and horizontal weighted-mean increases of two successive line merges at $(B - \alpha)\sqrt{\sigma} \le B\sqrt{\sigma}$; adding a small margin $\xi > 0$ supplies the strict first-moment gain needed for exact EBM realizability (SM Proposition~S15~\cite{OurSM}). Setting $\sigma = [\epsilon/(4B)]^2$ and $\xi = \epsilon/4$ uses the remaining $\epsilon/2$ allowance to guarantee $\beta \le \alpha + B\sqrt{\sigma} + \xi \le 1/2 + \epsilon$. With $B = n^4$ and $\epsilon^{-1} = O(n^2)$, total directional steps obey
\begin{equation}\label{eq:round_deriv}
N = O\!\left(1 + \frac{\lVert H \rVert_1 B^2}{\epsilon^2}\right) \le \exp\!\big(O(\epsilon^{-1/2})\big).
\end{equation}
Since each directional step compiles into one quantum message (up to constant scheduling overhead), combining Eq.~\eqref{eq:round_deriv} with Miller's lower bound proves Eq.~\eqref{eq:main_bound}.

For the memory bound, the scheduled game uses $k_A, k_B = O(n^2)$ horizontal and vertical labels. Moreover, because $\operatorname{nnz}(M_n) = O(n^3)$, every catalytic cycle reuses the same support, and preparation and absorption add only $O(n^2)$ auxiliary points, the global union $\Omega_n$ of all occupied coordinate pairs has size $|\Omega_n| = O(n^3)$, independent of rounds. Starting from the coordinate-separated compilation of Ref.~\cite{Aharonov2016} on private registers of dimensions $2k_A$ and $2k_B$ (SM Lemmas~S12 and~S13~\cite{OurSM}; Refs.~\cite{Arora2025,Arora2025b}), the orthogonal projection onto the message subspace spanned by $\Omega_n$ acts on a disjoint tensor factor and therefore commutes with the private security operators; compressing each accepted operation to this subspace preserves both honest amplitudes and dual security against arbitrary entangled adversarial inputs, and implements directly on a reduced message register of dimension $|\Omega_n| = O(n^3)$ with one reusable check qubit (SM Proposition~S14~\cite{OurSM}). Including power-of-two rounding and $O(1)$ reusable auxiliary qubits yields total simultaneous Hilbert-space dimension $O(k_A k_B |\Omega_n|) = O(n^7)$ and
\begin{equation}\label{eq:space_deriv}
\begin{aligned}
q(\Pi_\epsilon) &\le \log_2(k_A k_B |\Omega_n|) + O(1) \\
&\le 7\log_2 n + O(1) = \frac{7}{2}\log_2(1/\epsilon) + O(1),
\end{aligned}
\end{equation}
using $n = \Theta(\epsilon^{-1/2})$. Reverse-time execution on these fixed registers is fair under honest play and certifies $P^*(\Pi_\epsilon) \le \beta \le 1/2 + \epsilon$, completing Theorem~\ref{thm:main} (SM Sec.~S6.4~\cite{OurSM}).

\textit{Discussion}---We determine the optimal asymptotic round complexity of stand-alone quantum WCF. Realizing inverse-square concentration at singly exponential absolute move weight matches Miller's lower-bound scale, attains the optimal ${\rm exp}(\Theta(\epsilon^{-1/2}))$ weight scale of admissible matrices and TIPGs (SM Sec.~S5.3~\cite{OurSM}), and via sparse message-space compilation achieves $(7/2)\log_2(1/\epsilon) + O(1)$ qubits of honest quantum memory on fixed registers.

Our asymptotic bounds leave finite-parameter constants unoptimized. Implications for restricted composition models~\cite{Wu2025} and cheat-penalized payoffs~\cite{Arora2025b} require separate analysis. Likewise, Eq.~\eqref{eq:space_bound} is an upper bound rather than a memory lower bound and does not restrict adversary ancillas, classical counters, or gate synthesis, motivating space lower bounds and round-space trade-offs. Whether $\lim_{\epsilon\to 0^+}\sqrt{\epsilon}\ln R(\epsilon)$ exists and what value it takes remain open, as do tighter finite-parameter constructions, certified finite-precision implementations, and explicit transition-operator designs~\cite{Arora2019,Arora2021,Arora2025} for experimental platforms~\cite{Bozzio2020,Neves2023}.

\begin{acknowledgments}
This work was supported by the Shanghai Science and Technology Project (No.~24LZ1401600).
\end{acknowledgments}

\nocite{Stinespring1955}
\bibliography{Refs}

\end{document}


\title{Supplemental Material for ``Optimal Round Complexity of Quantum Weak Coin Flipping with Logarithmic Space''}

\author{Xingze Qiu}
\email{xingze@tongji.edu.cn}
\affiliation{School of Physics Science and Engineering, Tongji University, Shanghai 200092, China}

\author{Jinfu Gu}
\affiliation{School of Physics Science and Engineering, Tongji University, Shanghai 200092, China}

\date{\today}

\maketitle

This Supplemental Material provides complete proofs of Theorem~1 of the main text and its inverse bias-round trade-off, starting with a proof overview (Sec.~\ref{sec:sm_overview}) followed by five technical sections (Secs.~\ref{sec:sm_encoding}--\ref{sec:sm_protocol}). Throughout, $[x] := \delta_x$ and $[x,y] := \delta_{(x,y)}$ denote unit point masses (weight $1$) on $[0,\infty)$ and $[0,\infty)^2$. For a finitely supported signed measure $g$, $\lVert g \rVert_1 := \sum_x |g(x)|$; for a finite matrix $M$, $\lVert M \rVert_1 := \sum_{r,s} |M_{rs}|$ denotes the entrywise $\ell_1$ norm (not the induced matrix $1$-norm), and $\operatorname{nnz}(M)$ counts its nonzero entries. Hilbert spaces appear in calligraphic type ($\mathcal{H}_A, \mathcal{H}_B, \mathcal{M}_A, \mathcal{M}_B, \mathcal{V}$), and for a positive semidefinite operator $Y$, $\lVert Y \rVert_{\mathrm{op}} = \lambda_{\max}(Y)$. Identity operators carry space subscripts ($I_{\mathcal{V}}, I_{\mathcal{M}_A}$) to distinguish them from the node index set $I = \{-J,\dots,J\}$, spectral projections carry operator subscripts ($\Pi_X(x), \Pi_Y(x)$) to distinguish them from a protocol $\Pi$, and $\mathrm{i}$ is the imaginary unit. The symbols $O(\cdot)$, $\Omega(\cdot)$, $\Theta(\cdot)$, and $\sim$ ($f/g \to 1$) have their standard meanings; for each fixed $\epsilon > 0$, the resulting matrices, point games, and quantum protocols are strictly finite, and asymptotics refer to $\{\Pi_\epsilon\}$ as $\epsilon \to 0^+$ (equivalently, odd $n \to \infty$).

\tableofcontents

\section{Proof Strategy}
\label{sec:sm_overview}

Before entering the technical proofs, we outline the overall logic connecting stand-alone quantum weak coin flipping (WCF) protocols to Theorem~1 of the main text, clarifying what each subsequent section establishes and how our construction extends prior approaches.

\subsection{Quantitative targets}
\label{subsec:sm_targets}

Miller's universal lower bound~\cite{Miller2020} implies $R(\epsilon) \ge {\rm exp}(\Omega(\epsilon^{-1/2}))$ for all sufficiently small target bias $\epsilon > 0$, even without restrictions on local computation or register size. Earlier point-game constructions~\cite{Mochon2007,Aharonov2016} achieved bias $\epsilon$ with a round upper bound of ${\rm exp}(O(\epsilon^{-1}\ln(1/\epsilon)))$ and $O(\log_2(1/\epsilon))$ qubits of honest quantum memory. To match the lower-bound exponent while sharpening the logarithmic honest quantum memory bound, we construct a family of finite \emph{time-independent point games} (TIPGs) $(H_n, V_n)$, indexed by an odd integer $n$, meeting four simultaneous requirements.
\begin{enumerate}
\item \emph{Endpoint accuracy.} The provisional endpoint satisfies $\alpha - 1/2 = O(n^{-2})$.
\item \emph{Absolute weight.} The total move weight satisfies $\lVert H_n \rVert_1 + \lVert V_n \rVert_1 \le {\rm exp}(O(n))$.
\item \emph{Exact finite realization.} Every nonzero line move is strictly valid, and every positive coordinate lies in $[1/2, n^4]$.
\item \emph{Coordinate count and sparse support.} Each direction uses only $O(n^2)$ distinct coordinate labels and $|\operatorname{supp}(H_n)|$, $|\operatorname{supp}(V_n)| = O(n^3)$ (which ensures that the global union $\Omega_n$ of all occupied coordinate pairs across the scheduled game has cardinality $O(n^3)$).
\end{enumerate}

These four properties work together. The first property allows choosing $n = \Theta(\epsilon^{-1/2})$ with a sufficiently large proportionality constant so that $\alpha \le 1/2 + \epsilon/2$, leaving half of the bias allowance for scheduling. Together with the polynomial coordinate range $[1/2, n^4]$ and an inverse-polynomial scheduling allowance, the second and third properties guarantee an exact sequential realization at singly exponential round cost ${\rm exp}(O(n)) = {\rm exp}(O(\epsilon^{-1/2}))$. Finally, because catalytic scheduling reuses the same labels and support across every cycle, the fourth property combines with the fixed-register and sparse message-space compilation of Lemma~\ref{lem:uniform_embed} and Proposition~\ref{prop:sparse_compile} to yield the honest quantum memory bound $(7/2)\log_2(1/\epsilon) + O(1)$. The next subsection explains how all four properties are obtained together.

\subsection{Construction strategy}
\label{subsec:sm_mechanisms}

Sections~\ref{sec:sm_encoding}--\ref{sec:sm_protocol} establish these four properties in five stages, with each stage passing a concrete quantitative output to the next.
\begin{enumerate}
\item \emph{From security to a statistical target (Sec.~\ref{sec:sm_encoding}).} The point-game framework converts dual operator inequalities certifying quantum security into scalar constraints on the redistribution of discrete weights. Temporarily omitting temporal order allows horizontal and vertical moves to be designed as two signed net changes $(H, V)$. For symmetric games, encoding positive coordinates by reciprocals represents these moves through a finite admissible matrix whose column sums form a probability distribution governing the provisional endpoint. Passing to a continuum reference target eliminates the reciprocal-moment slack and reduces the continuum endpoint excess to $\kappa^{\mathrm{cont}} - 1/2 = \nu/2$ [Eq.~(4) of the main text], where $\nu$ is the second moment of an even probability density. This identifies concentration as a way to control the endpoint, while leaving the task of constructing an admissible finite game of controlled weight.

\item \emph{Improving concentration (Sec.~\ref{sec:sm_jackson}).} The continuum profile underlying conventional beta ladders has second moment $\Theta(d^{-1})$ in polynomial degree $d$, requiring $d = \Theta(\epsilon^{-1})$ within that family. Replacing it with a fourth-power Chebyshev-Jackson profile yields both a narrower central peak of width $\Theta(n^{-1})$ and sufficiently suppressed tails to achieve $\nu_n = \Theta(n^{-2}) = \Theta(d^{-2})$ (Lemma~\ref{lem:chebyshev} and Theorem~\ref{thm:asymp_const}), which is order-optimal among normalized nonnegative polynomial densities of bounded degree (Proposition~\ref{prop:poly_lb}). This reduces the required construction order from $\Theta(\epsilon^{-1})$ to $\Theta(\epsilon^{-1/2})$.

\item \emph{Controlling the realization cost (Sec.~\ref{sec:sm_reconstruction}).} Sharper concentration produces a matching round upper bound only when realized at singly exponential absolute weight ${\rm exp}(O(n))$; an estimate of ${\rm exp}(O(n\ln n))$ would leave an extra logarithmic factor in the round exponent. Our symmetric Cauchy representation (Theorem~\ref{thm:cauchy_encoding}) enforces interior cancellation identically, reducing admissibility to nonnegative column responses with rescaled total mass at most $1$. Placing auxiliary nodes on a uniform logarithmic grid describes all complete interior columns through translations of one positive hyperbolic-secant kernel. A differential representation with controlled factorial-weighted coefficients (Lemma~\ref{lem:diff_op}), followed by symmetric interpolation over a fixed continuous radius and a small positive lift (Proposition~\ref{prop:stencil}), realizes the concentrated target on $\mathbb{R}$ with strictly positive column responses and singly exponential absolute shift weight.

\item \emph{Preserving the construction on finitely many nodes (Sec.~\ref{sec:sm_finite}).} To obtain a finite-dimensional protocol, the logarithmic grid must be truncated without losing concentration, controlled weight, or strict validity. Analytic quadrature achieves exponentially small discretization error at a suitably chosen spacing $\Theta(n^{-1})$ (Lemma~\ref{lem:analytic_quad}), while the singly exponential weight bound permits a truncation window of length $O(n)$, leaving only $O(n^2)$ nodes and sparsity $\operatorname{nnz}(M_n) = O(n^3)$. Symmetric truncation preserves interior cancellation, while diagonal boundary corrections and a small normalization margin restore strict positivity across all columns with lower-order endpoint errors, establishing the finite admissible matrices of Theorem~\ref{thm:finite_M} and optimal asymptotic weight scaling (Corollaries~\ref{cor:matrix_weight} and~\ref{cor:matching_weights}).

\item \emph{Constructing the protocol (Sec.~\ref{sec:sm_protocol}).} Strict resolvent positivity down to $z = 0$ and a strict endpoint margin make every nonzero completed line move strictly valid and therefore EBM-realizable on its existing coordinates (Lemma~\ref{lem:ebm_compress}). Catalytic scheduling (Proposition~\ref{prop:catalyst}) restores nonnegative intermediate configurations by cycling scaled moves on the same $O(n^2)$ labels and $O(n^3)$ occupied coordinate pairs, absorbing a small reserved fraction within the remaining bias allowance at polynomial overhead in $n$. Starting from fixed coordinate-separated compilation (Lemma~\ref{lem:uniform_embed}), the orthogonal projection onto the sparse message subspace spanned by $\Omega_n$ acts on a disjoint tensor factor and therefore commutes with the private security operators; compressing each accepted operation to this subspace preserves both honest amplitudes and dual security and implements the entire game directly on fixed registers of dimensions $O(n^2)$, $O(n^2)$, and $O(n^3)$ (Proposition~\ref{prop:sparse_compile}). Setting $n = \Theta(\epsilon^{-1/2})$ establishes both bounds of Theorem~1 and the inverse bias-round trade-off (Corollary~\ref{cor:eps_opt}).
\end{enumerate}

\subsection{Relation to prior work}
\label{subsec:sm_prior}

We build directly on the point-game framework of Kitaev and Mochon~\cite{Mochon2007}, the EBM compilation, catalytic scheduling, and coordinate-separated register encoding of Aharonov \emph{et al.}~\cite{Aharonov2016}, the universal TIPG weight and round lower bounds of Miller~\cite{Miller2020}, and the strict-validity EBM criterion and spectral-compression tools of Arora \emph{et al.}~\cite{Arora2025,Arora2025b}.

Our construction departs from earlier beta-ladder constructions in the joint control of concentration, realization weight, and support sparsity. The fourth-power Chebyshev-Jackson profile yields inverse-square concentration, while the symmetric Cauchy representation, the differential representation with controlled factorial-weighted coefficients, and fixed-radius interpolation realize this profile at singly exponential absolute weight ${\rm exp}(O(n))$. The finite truncation and diagonal boundary repairs preserve both estimates together with strict resolvent positivity down to $z = 0$ on $O(n^2)$ coordinates in $[1/2, n^4]$ and $O(n^3)$ nonzero entries. Combined with sparse message-space compilation, these properties match Miller's optimal round exponent while achieving $(7/2)\log_2(1/\epsilon) + O(1)$ qubits of honest quantum memory within a single protocol family.

\section{Point Games and Matrix Reduction}
\label{sec:sm_encoding}

Direct optimization over quantum operations, measurements, and cheating strategies is difficult, especially when the number of rounds is large. Kitaev and Mochon's point-game formalism replaces this task by representing dual security bounds as finitely supported probability distributions on $[0,\infty)^2$. Here we formalize the stand-alone protocol model, verify compatibility with Miller's universal lower bound~\cite{Miller2020}, derive the point-game and TIPG framework in detail, and reduce low-bias symmetric TIPGs to finite admissible matrices governed by Loewner's resolvent criterion~\cite{Loewner1934,Donoghue1974,Bhatia1997,Simon2019,Aharonov2016}.

\subsection{Protocol model}
\label{subsec:sm_model}

In the standard stand-alone two-party model of quantum WCF, Alice and Bob hold separate finite-dimensional private quantum registers together with a message register. The initial state is a product across the two parties, with no preshared randomness or entanglement and with the message register initialized locally by the first sender (when Alice sends first, the initial state has the form $\rho_{A,\mathrm{msg}} \otimes \rho_B$; mixed local initial states may be purified independently within each laboratory without introducing entanglement between the two parties). The two parties exchange quantum messages over a noiseless channel along a fixed finite alternating schedule using arbitrary finite-dimensional local quantum channels whose register dimensions may depend on $\epsilon$. Upon detecting cheating, an honest party records a private rejection flag, transmits fixed predetermined dummy states in the remaining scheduled message slots to preserve the fixed schedule, and outputs $\perp$ at termination.

For a protocol $\Pi$, let $r(\Pi)$ denote its number of sequential single-direction messages (each single-direction transmission counts as one round), and let $q(\Pi)$ denote the peak total number of qubits held simultaneously during honest execution across both private registers, the message register (counted once), and any auxiliary qubits (peak honest quantum memory). At termination, Alice outputs $o_A \in \{0, 1, \perp\}$ and Bob outputs $o_B \in \{0, 1, \perp\}$. \emph{Honest fairness} requires
\begin{equation}
\Pr[o_A = o_B = 0 \mid \mathrm{honest}] = \Pr[o_A = o_B = 1 \mid \mathrm{honest}] = \frac{1}{2},
\end{equation}
so honest parties always agree on a uniformly random bit and never output $\perp$. Against a dishonest party, we allow arbitrary finite-dimensional private ancillas and computationally unrestricted local operations. Alice's and Bob's optimal unconditional cheating probabilities are
\begin{equation}
P_A^*(\Pi) := \sup_{\text{Alice's strategies}} \Pr[o_B = 0], \qquad P_B^*(\Pi) := \sup_{\text{Bob's strategies}} \Pr[o_A = 1],
\end{equation}
where the honest partner follows $\Pi$. The maximum cheating probability is
\begin{equation}
P^*(\Pi) := \max\big\{P_A^*(\Pi),\, P_B^*(\Pi)\big\},
\end{equation}
so the cheating bias of $\Pi$ is $P^*(\Pi) - 1/2$. For target bias $\epsilon > 0$, the optimal round complexity $R(\epsilon) := \min_{\Pi:\,P^*(\Pi)\le 1/2 + \epsilon} r(\Pi)$ ranges over all finite-dimensional, stand-alone protocols with fair honest outcomes in this model (with no bound on $q(\Pi)$), and is attained because $r(\Pi)$ is integer-valued and finite protocols exist for every $\epsilon > 0$~\cite{Mochon2007}.

Miller's universal lower bound~\cite[Definition~3.1 and Theorem~8.2]{Miller2020} is formulated for binary-output protocols without $\perp$, starting from a pure product state across the three registers, using local unitaries and intermediate projections, an even number of messages with Alice sending first, and final binary projective measurements on the private registers alone. Allowing mixed local initial states, arbitrary finite-dimensional local channels, rejection, and either starting party does not change the asymptotic lower-bound scale. Given any protocol $\Pi$ in our model with outputs in $\{0, 1, \perp\}$, first define a binary-output protocol $\Pi'$ by local post-processing at termination while leaving all communication unchanged, with Alice mapping $\perp \mapsto 0$ to obtain $o_A'$ and Bob mapping $\perp \mapsto 1$ to obtain $o_B'$. Clearly $r(\Pi') = r(\Pi)$, and honest fairness is preserved because $\Pr[o_A = \perp \mid \mathrm{honest}] = \Pr[o_B = \perp \mid \mathrm{honest}] = 0$. Against any cheating strategy by Alice, Bob's relabeling $\perp \mapsto 1$ never produces $0$, so
\begin{equation}
\{o_B' = 0\} = \{o_B = 0\} \quad \Longrightarrow \quad \Pr[o_B' = 0] = \Pr[o_B = 0],
\end{equation}
giving $P_A^*(\Pi') = P_A^*(\Pi)$. Symmetrically, Alice's relabeling $\perp \mapsto 0$ preserves $\{o_A' = 1\} = \{o_A = 1\}$, giving $P_B^*(\Pi') = P_B^*(\Pi)$ and hence $P^*(\Pi') = P^*(\Pi)$.

Next, we reduce $\Pi'$ to the pure-state unitary model of Ref.~\cite[Definition~3.1]{Miller2020}. We purify the local initial states independently within each laboratory (starting from a pure product state across all three registers and preparing the local purifications before the first transmission), replace each honest local quantum channel by a Stinespring unitary dilation~\cite{Stinespring1955} keeping the environment ancillas private, defer all intermediate measurements coherently into private ancillas, and realize the final binary measurements as projective measurements on the expanded private registers via Naimark dilation. The intermediate projectors in Miller's model may be taken to be the identity, with rejection flags and subsequent controlled operations retained coherently in the private registers. Tracing out the added private records and environments recovers the original externally accessible message channels (including dummy messages after rejection) against every adversarial strategy. If any message slot is embedded into a larger common message register via an isometry $J$ ($P := J J^\dagger$), the honest receiver first applies the local decoding channel $\mathcal{D}(\rho) = J^\dagger \rho J + \operatorname{tr}[(I - P)\rho]\,\tau_0$ for a fixed legal state $\tau_0$, which an original dishonest sender could simulate locally before transmitting. If the final receiver's original measurement accesses the message register, that party locally swaps it into a fresh private ancilla during an allowed local step prior to measuring. Prepending or appending a constant number of fixed dummy messages (discarded by the honest receiver) aligns the starting party, ensures an even total message count, and accommodates any final local message swap, yielding a protocol $\Pi''$ matching Miller's conventions with $P^*(\Pi'') \le P^*(\Pi)$ and $r(\Pi'') \le r(\Pi) + C$ for an absolute constant $C$. Since Miller's lower bound gives $r(\Pi'') \ge e^{c/\sqrt{\epsilon}}$, we have $r(\Pi) \ge e^{c/\sqrt{\epsilon}} - C$; for any fixed $0 < c' < c$, $(e^{c/\sqrt{\epsilon}} - C)e^{-c'/\sqrt{\epsilon}} \to \infty$ as $\epsilon \to 0^+$, so the constant shift is absorbed into the exponent constant $c_1$ for all sufficiently small $\epsilon > 0$.

\subsection{Dual security and point games}
\label{subsec:sm_point_games}

We now explain the physical and linear-algebraic mechanism behind Kitaev and Mochon's point-game formalism~\cite{Mochon2007,Aharonov2016}. Optimizing directly over all adversarial strategies with unbounded private ancillas is intractable. Instead, security can be certified through positive semidefinite operators $D_{A,t} \succeq 0$ on Alice's private register $\mathcal{H}_A$ and $D_{B,t} \succeq 0$ on Bob's private register $\mathcal{H}_B$ whose expectation values act as nonincreasing dual potentials. In the general dual formulation~\cite[Theorem~2]{Aharonov2016}, these operators may depend on the protocol round $t$; the fixed-register compilation in Lemma~\ref{lem:uniform_embed} and Proposition~\ref{prop:sparse_compile} allows us to take fixed security operators $D_A$ and $D_B$ throughout the execution of our constructed protocols.

Suppose Bob cheats while Alice executes an $N$-round protocol honestly. At protocol step $t \in \{0, \dots, N\}$, let $\rho_t$ be the subnormalized joint state of all systems (including Bob's arbitrary cheating ancillas) restricted to Alice's non-rejected branch, and define the scalar potential $V_t := \operatorname{tr}[(D_{A,t} \otimes I_{\mathrm{rest}})\,\rho_t] \ge 0$. The state $\rho_t$ is not renormalized after acceptance, because the security objective is an unconditional winning probability rather than a conditional probability given non-rejection. Four properties certify $P_B^*(\Pi) \le \beta$ against every possible cheating strategy.
\begin{enumerate}
\item[(a)] \emph{Initialization.} At $t = 0$, the honest product state yields $V_0 \le \beta$ (in our construction, it lies in the $\beta$-eigenspace of $D_A$, giving $V_0 = \beta$).
\item[(b)] \emph{Cheater's turn.} When Bob applies an arbitrary trace-preserving local quantum channel $\mathcal{E}_B$ outside Alice's private register and rejection flag, Alice's non-rejected reduced state $\operatorname{tr}_{\mathrm{rest}}(\rho_t)$ is unchanged even for entangled inputs. Keeping $D_{A,t+1} = D_{A,t}$ during Bob's turn therefore preserves $V_{t+1} = V_t$.
\item[(c)] \emph{Honest party's turn.} When Alice applies a local unitary $U_t$ followed by a consistency-check acceptance projector $E_t$, the accepted state is $\rho_{t+1} = E_t U_t \rho_t U_t^\dagger E_t$ (omitting identities on untouched systems). If the dual operator inequality
\begin{equation}\label{eq:sm_dual_step}
U_t^\dagger E_t (D_{A,t+1} \otimes I_{\mathcal{H}_{\mathrm{msg}}}) E_t U_t \preceq D_{A,t} \otimes I_{\mathcal{H}_{\mathrm{msg}}}
\end{equation}
holds on $\mathcal{H}_A \otimes \mathcal{H}_{\mathrm{msg}}$, then $V_{t+1} = \operatorname{tr}(U_t^\dagger E_t D_{A,t+1} E_t U_t \rho_t) \le \operatorname{tr}(D_{A,t}\rho_t) = V_t$ for every adversarial input $\rho_t$.
\item[(d)] \emph{Termination.} At the end of the protocol ($t = N$), Alice's projective measurement operator $P_{A,1}$ for outputting $1$ (Bob wins) satisfies $P_{A,1} \preceq D_{A,N}$.
\end{enumerate}
Chaining these inequalities yields $\Pr[o_A = 1] = \operatorname{tr}(P_{A,1}\rho_N) \le V_N \le V_0 \le \beta$ for every strategy of Bob, hence $P_B^*(\Pi) \le \beta$. Symmetrically, $\{D_{B,t}\}$ certifies $P_A^*(\Pi) \le \beta$, giving $P^*(\Pi) \le \beta$. Notice that $D_{A,t}$ and $D_{B,t}$ are positive semidefinite security operators rather than POVM elements, because they need not satisfy $D_{A,t}, D_{B,t} \preceq I$, and their eigenvalues may exceed $1$.

To connect these dual inequalities to point games without colliding protocol-time and game-time indices, expand $D_{A,t} = \sum_x x\,\Pi_{D_{A,t}}(x)$ and $D_{B,t} = \sum_y y\,\Pi_{D_{B,t}}(y)$ spectrally. Because $D_{A,t}$ and $D_{B,t}$ act on separate private registers, they commute and possess joint eigenspaces. Projecting the normalized honest joint state $|\Psi_t\rangle$ at physical protocol step $t$ onto these joint eigenspaces yields the forward-time spectral distribution
\begin{equation}
\mathsf{p}_t(x, y) := \langle\Psi_t|\big(\Pi_{D_{A,t}}(x) \otimes I_{\mathcal{H}_{\mathrm{msg}}} \otimes \Pi_{D_{B,t}}(y)\big)|\Psi_t\rangle \ge 0, \qquad \sum_{x,y} \mathsf{p}_t(x, y) = \langle\Psi_t|\Psi_t\rangle = 1.
\end{equation}
Collecting these weights defines a \emph{configuration} $\mathsf{p}_t = \sum_{x,y} \mathsf{p}_t(x,y)[x,y]$, where $[x,y] := \delta_{(x,y)}$ denotes a unit point mass (weight $1$) at the eigenvalue pair $(x,y)$ and $\mathsf{p}_t(x,y)$ is the squared projection norm. This spectral distribution is a mathematical representation of the honest state; the protocol need not measure $D_{A,t}$ or $D_{B,t}$ during execution. The bracket notation prevents confusing a multi-point distribution with a coordinate average; for instance, $\tfrac{1}{2}[0,1] + \tfrac{1}{2}[1,0]$ represents two separated half-masses at $(0,1)$ and $(1,0)$, not a single unit mass at their midpoint $(\tfrac{1}{2}, \tfrac{1}{2})$.

To see directly how Eq.~\eqref{eq:sm_dual_step} produces a line move, consider a protocol in the deferred-measurement unitary form of Sec.~\ref{subsec:sm_model} (so all intermediate projectors are the identity, avoiding the subtlety that an arbitrary noncommuting projection $E$ can alter the spectral measure of $D$ even when $E|\phi\rangle = |\phi\rangle$; see Ref.~\cite[Sec.~2.2.2, fn.~5]{Arora2025b}). When Alice applies $U_t$ to $\mathcal{H}_A \otimes \mathcal{H}_{\mathrm{msg}}$, we have $|\Psi_{t+1}\rangle = (U_t \otimes I_{\mathcal{H}_B})|\Psi_t\rangle$, $D_{B,t+1} = D_{B,t}$, and Eq.~\eqref{eq:sm_dual_step} reads $X := U_t^\dagger (D_{A,t+1} \otimes I_{\mathcal{H}_{\mathrm{msg}}}) U_t \preceq D_{A,t} \otimes I_{\mathcal{H}_{\mathrm{msg}}} =: Y$. Fixing any spectral label $y$ of $D_{B,t}$ and setting $|\psi_y\rangle := (I_{\mathcal{H}_A\otimes\mathcal{H}_{\mathrm{msg}}} \otimes \Pi_{D_{B,t}}(y))|\Psi_t\rangle$ gives $\langle\psi_y|\psi_y\rangle = \sum_x \mathsf{p}_t(x,y)$, while
\begin{equation}
\mathsf{p}_{t+1}(x, y) = \langle\psi_y|\Pi_X(x)|\psi_y\rangle, \qquad \mathsf{p}_t(x, y) = \langle\psi_y|\Pi_Y(x)|\psi_y\rangle
\end{equation}
(omitting identities on $\mathcal{H}_B$). Defining the \emph{backward-time point-game configurations} by $p_j := \mathsf{p}_{N-j}$ ($j = 0, \dots, N$), Alice's round transforms the distribution $p_j(\cdot, y) = \mathsf{p}_{t+1}(\cdot, y)$ (with $j := N - t - 1$) along each horizontal line $y = \mathrm{const}$ into $p_{j+1}(\cdot, y) = \mathsf{p}_t(\cdot, y)$ through ordered operators $0 \preceq X \preceq Y$ in the common vector $|\psi_y\rangle$, acting coherently across all parallel lines; symmetrically, Bob's rounds act along vertical lines $x = \mathrm{const}$.

Note that the inequality $P_{A,1} \preceq D_{A,N}$ alone does not force $D_{A,N}$ to have spectrum $\{0, 1\}$ (for example, $D_{A,N} = 2I_{\mathcal{H}_A}$ also dominates $P_{A,1}$). For the general protocol-to-point-game correspondence, one chooses tight terminal certificates $D_{A,N} = P_{A,1}$ and $D_{B,N} = P_{B,0}$; in our fixed-register compilation (Lemma~\ref{lem:uniform_embed}), the fixed operators $D_A$ and $D_B$ agree with those winning projectors on the honest terminal outcome spaces while dominating them on the full registers. Under honest fairness, outcome $0$ contributes $(0, 1)$ and outcome $1$ contributes $(1, 0)$ with probability $1/2$ each, fixing the canonical starting configuration $p_0 = \mathsf{p}_N$ and symmetric single-point target $p_\alpha$ (or final scheduled target $p_\beta = \mathsf{p}_0$),
\begin{equation}\label{eq:sm_p0_pa}
p_0 := \frac{1}{2}[0,1] + \frac{1}{2}[1,0], \qquad p_\alpha := [\alpha, \alpha] \quad (\alpha > 0).
\end{equation}
Our upper-bound proof uses the reverse compilation direction established in Lemma~\ref{lem:uniform_embed} and Proposition~\ref{prop:sparse_compile} (following Ref.~\cite[Theorem~3]{Aharonov2016}), whereby any finite alternating sequence of matrix-realizable moves merging $p_0$ into $p_\beta = [\beta, \beta]$ compiles in reverse time into a fair stand-alone protocol initialized in a product state with initial potential $V_0 = \beta$ for both parties, certifying $P^*(\Pi) \le \beta$. It therefore suffices to construct a matrix-realizable point game from $p_0$ to $p_\beta$ with $\beta \le 1/2 + \epsilon$.

\subsection{EBM moves and Loewner tests}
\label{subsec:sm_ebm_loewner}

Fix a single coordinate line (say constant $y$) and write $[x] := \delta_x$ for a one-dimensional unit point mass along that line. Consider a transition $p_{\mathrm{in}} \to p_{\mathrm{out}}$ between finitely supported nonnegative measures $p_{\mathrm{in}}$ and $p_{\mathrm{out}}$ of equal total mass $m := \lVert p_{\mathrm{in}} \rVert_1 = \lVert p_{\mathrm{out}} \rVert_1$. Motivated directly by Sec.~\ref{subsec:sm_point_games}, this transition is called \emph{expressible by matrices} (EBM) if there exist a finite-dimensional Hilbert space $\mathcal{H}$, positive semidefinite operators $0 \preceq X \preceq Y$ on $\mathcal{H}$ (both $X$ and $Y - X$ have nonnegative eigenvalues), and a vector $|\psi\rangle \in \mathcal{H}$ with $\langle\psi|\psi\rangle = m$ such that
\begin{equation}
p_{\mathrm{in}}(x) = \langle\psi|\Pi_X(x)|\psi\rangle, \qquad p_{\mathrm{out}}(x) = \langle\psi|\Pi_Y(x)|\psi\rangle,
\end{equation}
where $\Pi_X(x)$ and $\Pi_Y(x)$ are the spectral projections of $X$ and $Y$ onto eigenvalue $x$. In reverse-time compilation (running from $p_{\mathrm{out}}$ to $p_{\mathrm{in}}$), the operator order $X \preceq Y$ yields Eq.~\eqref{eq:sm_dual_step} on fixed registers via a local unitary and compatible consistency check (Lemma~\ref{lem:uniform_embed}).

Because constructing high-dimensional ordered matrices $0 \preceq X \preceq Y$ directly is difficult, one converts the operator-order constraint into a family of scalar inequalities on the signed net change $g := p_{\mathrm{out}} - p_{\mathrm{in}}$ ($\sum_x g(x) = 0$). A line move $g$ is called \emph{valid} if it conserves mass and satisfies Loewner's resolvent test for every $\lambda > 0$,
\begin{equation}\label{eq:sm_resolvent}
\sum_{x} F_\lambda(x)g(x) \ge 0 \qquad \text{for all } \lambda > 0, \qquad F_\lambda(x) := \frac{x}{x + \lambda} = 1 - \frac{\lambda}{x + \lambda}.
\end{equation}
Using $\sum_x g(x) = 0$ gives $\sum_x F_\lambda(x)g(x) = -\lambda \sum_x g(x)/(x + \lambda)$, so validity is equivalent to
\begin{equation}
\sum_{x} \frac{g(x)}{x + \lambda} \le 0 \qquad \text{for all } \lambda > 0.
\end{equation}
Every EBM transition is valid, because for any $\lambda > 0$, $0 \preceq X \preceq Y$ implies $0 \prec X + \lambda I_{\mathcal{H}} \preceq Y + \lambda I_{\mathcal{H}}$; operator inversion reverses the positive semidefinite order~\cite{Loewner1934,Donoghue1974,Bhatia1997,Simon2019}, yielding
\begin{equation}
F_\lambda(X) = I_{\mathcal{H}} - \lambda(X + \lambda I_{\mathcal{H}})^{-1} \preceq I_{\mathcal{H}} - \lambda(Y + \lambda I_{\mathcal{H}})^{-1} = F_\lambda(Y),
\end{equation}
and taking the expectation value in $|\psi\rangle$ gives $\sum_x F_\lambda(x)g(x) = \langle\psi|[F_\lambda(Y) - F_\lambda(X)]|\psi\rangle \ge 0$. Because $F_\lambda(x)$ is strictly increasing, an isolated point mass cannot move to a smaller coordinate, whereas a joint redistribution can move part of its weight downward if another part moves sufficiently upward.

\emph{Example (A two-dimensional EBM split).} Consider the split $[1] \to \tfrac{1}{4}[\tfrac{1}{2}] + \tfrac{3}{4}[2]$, which moves one-quarter of its mass downward from $1$ to $1/2$ while shifting three-quarters upward to $2$. On $\mathbb{C}^2$, set $|\psi_{\mathrm{sp}}\rangle := (\tfrac{1}{2}, \tfrac{\sqrt{3}}{2})^\top$, $X_{\mathrm{sp}} := |\psi_{\mathrm{sp}}\rangle\langle\psi_{\mathrm{sp}}|$, and $Y_{\mathrm{sp}} := \operatorname{diag}(1/2, 2)$. Since $X_{\mathrm{sp}}|\psi_{\mathrm{sp}}\rangle = |\psi_{\mathrm{sp}}\rangle$, the spectral distribution of $X_{\mathrm{sp}}$ in $|\psi_{\mathrm{sp}}\rangle$ is $p_{\mathrm{in}} = [1]$, whereas the diagonal operator $Y_{\mathrm{sp}}$ yields $p_{\mathrm{out}} = \tfrac{1}{4}[\tfrac{1}{2}] + \tfrac{3}{4}[2]$. Direct subtraction gives
\begin{equation}\label{eq:sm_split_witness}
Y_{\mathrm{sp}} - X_{\mathrm{sp}} = \begin{pmatrix} 1/4 & -\sqrt{3}/4 \\ -\sqrt{3}/4 & 5/4 \end{pmatrix},
\end{equation}
whose leading principal minor $1/4$ and determinant $5/16 - 3/16 = 1/8$ are both positive, confirming $0 \preceq X_{\mathrm{sp}} \preceq Y_{\mathrm{sp}}$. For the net change $g = \tfrac{1}{4}[\tfrac{1}{2}] + \tfrac{3}{4}[2] - [1]$, direct algebra gives $\sum_x F_\lambda(x)g(x) = \lambda(5\lambda + 1)/[4(\lambda + 1)(\lambda + 2)(2\lambda + 1)] > 0$ for all $\lambda > 0$, with first-moment gain $\sum_x x\,g(x) = 5/8 > 0$. This explicit EBM split is used directly in catalyst preparation (Proposition~\ref{prop:catalyst}).

Multiplying Eq.~\eqref{eq:sm_resolvent} by $\lambda$ and taking $\lambda \to \infty$ (using finite support of $g$ and $\lim_{\lambda\to\infty} \lambda F_\lambda(x) = x$) shows that validity implies $\sum_x x\,g(x) \ge 0$. Strict positivity of the finite-$\lambda$ tests alone does not imply $\sum_x x\,g(x) > 0$ and does not guarantee exact EBM realizability, as illustrated by the arithmetic-mean merge counterexample in Lemma~\ref{lem:ebm_compress}. Lemma~\ref{lem:ebm_compress}(i) gives a sufficient condition (\emph{strict validity}, meaning strict resolvent inequalities for all $\lambda > 0$ together with $\sum_x x\,g(x) > 0$), yielding the hierarchy strict validity (or the zero move) $\implies$ EBM $\implies$ validity.

\subsection{Time-independent point games}
\label{subsec:sm_tipg}

A two-dimensional \emph{horizontal move} $H$ is a finitely supported signed measure on $[0,\infty)^2$ whose restriction to every horizontal line $y = \mathrm{const}$ is valid; a \emph{vertical move} $V$ is defined symmetrically along every vertical line $x = \mathrm{const}$. An \emph{EBM point game} from $p_0$ to $[\alpha_B, \alpha_A]$ is a finite alternating sequence $p_0 \to p_1 \to \dots \to p_N = [\alpha_B, \alpha_A]$ of horizontal and vertical EBM transitions keeping every intermediate configuration $p_k$ nonnegative.

Designing a sequential $N$-step game directly is hard because every intermediate configuration must satisfy $p_k(x,y) \ge 0$, meaning no move may remove more weight from a point than is currently available. Following Mochon~\cite{Mochon2007}, we temporarily omit temporal order. Telescoping the step changes $g_k := p_k - p_{k-1}$ cancels all intermediate configurations, giving $\sum_{k=1}^N g_k = p_N - p_0$. Grouping all horizontal steps into one net signed measure $H$ and all vertical steps into one net signed measure $V$ gives $H + V = p_\alpha - p_0$ for a provisional symmetric target $p_\alpha = [\alpha, \alpha]$. Because mass conservation and Loewner's scalar test are linear, $H$ and $V$ remain valid on every horizontal and vertical line even though they are signed net changes. A pair $(H, V)$ of valid horizontal and vertical moves satisfying
\begin{equation}\label{eq:sm_tipg}
H + V = p_\alpha - p_0
\end{equation}
is called a \emph{time-independent point game} (TIPG).

To illustrate why a TIPG cannot generally be executed directly in two steps, consider the simple three-step monotone game $p_0 = \tfrac{1}{2}[0,1] + \tfrac{1}{2}[1,0] \xrightarrow{V_1} \tfrac{1}{2}[0,1] + \tfrac{1}{2}[1,1] \xrightarrow{H_1} [2,1] \xrightarrow{V_2} [2,2]$. Grouping directional steps yields $H = [2,1] - \tfrac{1}{2}[0,1] - \tfrac{1}{2}[1,1]$ and $V = \tfrac{1}{2}[1,1] - \tfrac{1}{2}[1,0] + [2,2] - [2,1]$, which obey $H + V = [2,2] - p_0$ because the intermediate points $[1,1]$ and $[2,1]$ cancel. Applying $H$ first yields $p_0 + H = [2,1] + \tfrac{1}{2}[1,0] - \tfrac{1}{2}[1,1]$, which produces negative mass at $(1,1)$ because $V_1$ has not yet delivered mass there; applying $V$ first also fails, because $p_0 + V = \tfrac{1}{2}[0,1] + \tfrac{1}{2}[1,1] + [2,2] - [2,1]$ contains a negative unit mass at $(2,1)$. A TIPG thus compresses an arbitrarily long legal sequence into two signed directional summaries, retaining line validity while deferring temporal feasibility.

The total absolute weight $\lVert H \rVert_1 + \lVert V \rVert_1$ gives a direct lower bound on the number of sequential steps. Because every intermediate configuration $p_k$ is a unit-mass probability distribution ($\lVert p_k \rVert_1 = 1$), each sequential step obeys $\lVert g_k \rVert_1 = \lVert p_k - p_{k-1} \rVert_1 \le \lVert p_k \rVert_1 + \lVert p_{k-1} \rVert_1 = 2$. Summing over all horizontal and vertical steps via the triangle inequality yields
\begin{equation}
\lVert H \rVert_1 + \lVert V \rVert_1 \le \sum_{k=1}^{N} \lVert g_k \rVert_1 \le 2N,
\end{equation}
so $N \ge (\lVert H \rVert_1 + \lVert V \rVert_1)/2$. Conversely, under the hypotheses of Proposition~\ref{prop:catalyst} (namely $1/2 \le \alpha \le 1$, $H(0,0) = V(0,0) = 0$, all positive coordinates in $[1/2, B]$ for $B \ge 2$, and every nonzero line component strictly valid), catalytic scheduling converts $(H, V)$ back into an alternating EBM point game ending at $p_\beta = [\beta, \beta]$ with $\beta \le \alpha + \delta + \xi$, using $O(1 + (1 + \lVert H \rVert_1)B^2/\delta^2)$ moves on the original coordinates plus $\{0, 1/2, 2, B, \beta\}$ (here $\delta$ bounds reserve absorption and $\xi > 0$ provides strict merge validity; setting $\delta = \xi = \Delta/2$ gives $\beta \le \alpha + \Delta$ in $O(1 + (1 + \lVert H \rVert_1)B^2/\Delta^2)$ moves). The problem is thus no longer to search for an exponentially long sequence of quantum operations, but rather to construct two finite signed moves with small endpoint excess, controlled absolute weight, and a small, sparse coordinate support. The next subsection uses symmetry to reduce this task to a matrix construction.

\subsection{Admissibility and bias}
\label{subsec:sm_admiss}

Because $p_0$ and $p_\alpha$ are invariant under swapping $x$ and $y$, we restrict to symmetric TIPGs ($V = H^\top$, where $H^\top(x,y) := H(y,x)$). In the open positive quadrant $(0, \infty)^2$, Eq.~\eqref{eq:sm_tipg} requires horizontal and vertical weights to cancel at every interior point except the target $[\alpha, \alpha]$. Along any positive horizontal line $y = \alpha/s$, the resolvent test has two simplifications, namely $F_\lambda(0) = 0$ removes the $y$-axis weight $H(0, \alpha/s)$ from the inequality, while indexing positive coordinates by their reciprocals $(\alpha/r, \alpha/s)$ turns $F_\lambda(\alpha/r) = (\alpha/\lambda)/(r + \alpha/\lambda)$ into a standard Cauchy fraction in $z := \alpha/\lambda > 0$. Doubling the interior weights via $M_{rs} := 2H(\alpha/r, \alpha/s)$ removes the factor $1/2$ in $p_0$ and encodes the interior of a symmetric TIPG into a finite real matrix whose column sums form a normalized probability distribution.

Formally, let $S \subset (0,\infty)$ be finite with $1 \in S$ (so $(1,1)$ labels $[\alpha,\alpha]$), and let $E \in \mathbb{R}^{S\times S}$ be the matrix with entry $1$ at $(1,1)$ and $0$ elsewhere ($E_{rs} = \delta_{r,1}\delta_{s,1}$). A real matrix $M \in \mathbb{R}^{S\times S}$ is called \emph{admissible} if
\begin{equation}
M + M^\top = 2E \qquad \text{and} \qquad \sum_{r\in S} \frac{M_{rs}}{r + z} \ge 0 \quad \text{for all } s \in S \text{ and } z > 0.
\end{equation}
Here $M$ is a signed-weight table rather than a density matrix; writing $M = E + A$, the condition $M + M^\top = 2E$ states $A^\top = -A$, so non-target interior weights cancel pairwise between horizontal and vertical moves.

Admissibility ensures that the column sums $\pi_s := \sum_{r\in S} M_{rs}$ form a probability distribution whose first moment $\kappa(M) := \sum_{s\in S} s\pi_s$ governs the endpoint threshold. Multiplying the resolvent inequality by $z > 0$ and letting $z \to \infty$ yields
\begin{equation}
\pi_s = \sum_{r\in S} M_{rs} = \lim_{z\to\infty} \sum_{r\in S} \frac{z}{r + z} M_{rs} \ge 0 \qquad (s \in S),
\end{equation}
while summing $M_{rs} + M_{sr} = 2E_{rs}$ over $r, s \in S$ gives $\sum_{s\in S} \pi_s = 1$, so $\{\pi_s\}_{s\in S}$ is a probability distribution. Taking $z \to 0^+$ gives $a_s := \sum_{r\in S} M_{rs}/r \ge 0$ for every $s \in S$, hence $\sum_{r,s\in S} M_{rs}/r = \sum_{s\in S} a_s \ge 0$. Dividing $M_{rs} + M_{sr} = 2E_{rs}$ by $r$, summing over $r, s \in S$, and relabeling dummy indices in the second term gives
\begin{equation}\label{eq:sm_recip_id}
2 = \sum_{r,s\in S} \frac{M_{rs} + M_{sr}}{r} = \sum_{r,s\in S} \frac{M_{rs}}{r} + \sum_{s\in S} \frac{\pi_s}{s},
\end{equation}
so $2 - \sum_{s\in S} \pi_s/s = \sum_{s\in S} a_s \ge 0$ and $\sum_{s\in S} \pi_s/s \le 2$. Applying Jensen's inequality to $s \mapsto 1/s$ gives $1/\kappa(M) \le \sum_{s\in S} \pi_s/s \le 2$, whence $\kappa(M) \ge 1/2$.

Averaging the elementary identity $(s - 1/2)^2/s = s - 1 + 1/(4s)$ against $\{\pi_s\}$ yields Eq.~(3) of the main text,
\begin{equation}\label{eq:sm_bias_decomp}
\kappa(M) - \frac{1}{2} = \sum_{s\in S} \pi_s \frac{(s - 1/2)^2}{s} + \frac{1}{4}\!\left(2 - \sum_{s\in S} \frac{\pi_s}{s}\right).
\end{equation}
Both terms on the right-hand side are nonnegative, so small endpoint excess $\kappa(M) - 1/2 \le \epsilon$ requires both concentrating $\pi_s$ near $s = 1/2$ and nearly saturating $\sum_s \pi_s/s \le 2$. In particular, when $S \subset (0, 1]$ and $\kappa(M) - 1/2 \le \epsilon$, we have $1/s \ge 1$ on $S$, and Eq.~\eqref{eq:sm_bias_decomp} implies
\begin{equation}
\sum_{s\in S} \pi_s\left(s - \frac{1}{2}\right)^2 = \operatorname{Var}_\pi(s) + \left(\kappa(M) - \frac{1}{2}\right)^2 \le \epsilon,
\end{equation}
bounding the root-mean-square spread about $s = 1/2$ by $\sqrt{\epsilon}$.

Note also that no finite admissible matrix can saturate $\sum_{s\in S} \pi_s/s \le 2$ exactly. Using $M + M^\top = 2E$ gives $\sum_{s\in S} a_s/s = \sum_{r,s\in S} M_{rs}/(rs) = \tfrac{1}{2}\sum_{r,s\in S} (M_{rs} + M_{sr})/(rs) = \sum_{r,s\in S} E_{rs}/(rs) = 1$. Writing $s_{\min} := \min S > 0$ and using $a_s \ge 0$ yields $1 = \sum_{s\in S} a_s/s \le s_{\min}^{-1}\sum_{s\in S} a_s$, so $2 - \sum_{s\in S} \pi_s/s = \sum_{s\in S} a_s \ge s_{\min} > 0$, and Eq.~\eqref{eq:sm_bias_decomp} implies $\kappa(M) - 1/2 \ge s_{\min}/4 > 0$. Achieving endpoint excess $O(n^{-2})$ therefore necessitates $s_{\min} = O(n^{-2})$ (equivalently, after removing unused zero rows and columns, a maximum positive point-game coordinate $B_{\mathrm{actual}} \ge \alpha/[4(\kappa(M) - 1/2)] = \Omega(\epsilon^{-1})$ when $\kappa(M) - 1/2 = O(\epsilon)$). In Sec.~\ref{sec:sm_finite} we choose the smaller cutoff $a = n^{-4}$ so that its contribution to the endpoint is lower order than the leading $\Theta(n^{-2})$ concentration term.

\subsection{Axis completion}
\label{subsec:sm_axis}

An admissible matrix $M$ specifies $H$ only on the positive interior $(0,\infty)^2$. To recover a complete symmetric TIPG $(H, V = H^\top)$ obeying $H + V = p_\alpha - p_0$, mass conservation on each horizontal line $y = \alpha/s$ uniquely fixes the $y$-axis weight $H(0, \alpha/s) = -\tfrac{1}{2}\pi_s$; by symmetry $V = H^\top$, balance on the $x$-axis ($y = 0$) then uniquely fixes $H(\alpha/s, 0) = \tfrac{1}{2}(\pi_s - \delta_{s,\alpha})$. The only remaining validity condition is Loewner's test along $y = 0$, which holds if and only if $\alpha \ge \kappa(M)$. Thus, for any fixed endpoint $\alpha > 0$, admissible matrices obeying $\kappa(M) \le \alpha$ correspond bijectively (up to adjoining zero rows and columns) to symmetric valid TIPGs ending at $p_\alpha$.

\begin{smproposition}[Axis completion]\label{prop:axis}
For every admissible matrix $M \in \mathbb{R}^{S\times S}$ and every $\alpha \ge \kappa(M)$, there exists a symmetric valid TIPG $(H, V)$ obeying $H + V = p_\alpha - p_0$ and $V(x,y) = H^\top(x,y) := H(y,x)$ such that
\begin{equation}\label{eq:sm_axis_norm}
\lVert H \rVert_1 + \lVert V \rVert_1 = \lVert M \rVert_1 + 3 - 2\pi_\alpha,
\end{equation}
where $\pi_\alpha = 0$ if $\alpha \notin S$. Moreover, $H(0,0) = V(0,0) = 0$, and all nonzero coordinates of $H$ and $V$ belong to $\{1\} \cup \{\alpha/s : s \in S\}$. Conversely, for any $\alpha > 0$, any valid TIPG $(H, V)$ ending at $p_\alpha$ symmetrizes to $(\bar{H}, \bar{V})$ without increasing its entrywise $\ell_1$ norm, and restricting $\bar{H}$ to its positive coordinates (taking reciprocals after dividing all coordinates by $\alpha$) yields an admissible matrix $M$ satisfying $\kappa(M) \le \alpha$ and
\begin{equation}\label{eq:sm_axis_converse}
\lVert H \rVert_1 + \lVert V \rVert_1 \ge \lVert \bar{H} \rVert_1 + \lVert \bar{V} \rVert_1 = \lVert M \rVert_1 + 3 - 2\pi_\alpha.
\end{equation}
\end{smproposition}

\begin{proof}
For the forward direction, if $\alpha \notin S$, expand $S$ to $S' := S \cup \{\alpha\}$ by adjoining a zero row and zero column (setting $\pi_\alpha = 0$ without changing admissibility, $\lVert M \rVert_1$, or $\kappa(M)$) and rename $S'$ back to $S$. Define a finitely supported signed measure $\tilde{H}$ on $[0,\infty)^2$ by
\begin{equation}
\tilde{H}(1/r, 1/s) = M_{rs}, \qquad \tilde{H}(0, 1/s) = -\pi_s, \qquad \tilde{H}(1/s, 0) = \pi_s - \delta_{s,\alpha}, \qquad \tilde{H}(0,0) = 0
\end{equation}
for all $r, s \in S$, and zero elsewhere. Mass conservation holds on every horizontal line, since $\sum_{r\in S} M_{rs} - \pi_s = 0$ on $y = 1/s$ and $\sum_{s\in S}(\pi_s - \delta_{s,\alpha}) = 0$ on $y = 0$.

For any $\lambda > 0$, setting $z := 1/\lambda > 0$ gives $F_\lambda(0) = 0$ and $F_\lambda(1/r) = 1/(1 + \lambda r) = \lambda^{-1}/(r + z)$. At positive height $y = 1/s$, admissibility of $M$ yields
\begin{equation}
\sum_{x} F_\lambda(x)\tilde{H}(x, 1/s) = \frac{1}{\lambda}\sum_{r\in S} \frac{M_{rs}}{r + z} \ge 0.
\end{equation}
Along $y = 0$, the map $s \mapsto (1 + \lambda s)^{-1}$ is convex and strictly decreasing on $(0,\infty)$, so Jensen's inequality and $\alpha \ge \kappa(M)$ give
\begin{equation}
\sum_{x} F_\lambda(x)\tilde{H}(x, 0) = \sum_{s\in S} \frac{\pi_s}{1 + \lambda s} - \frac{1}{1 + \lambda\alpha} \ge \frac{1}{1 + \lambda\kappa(M)} - \frac{1}{1 + \lambda\alpha} \ge 0.
\end{equation}
Thus $\tilde{H}$ is horizontally valid, $\tilde{H}^\top$ is vertically valid, and $\tilde{H} + \tilde{H}^\top = 2[1,1] - [1/\alpha, 0] - [0, 1/\alpha]$. Since $\alpha \ge \kappa(M) \ge 1/2 > 0$, define $H(x,y) := \tfrac{1}{2}\tilde{H}(x/\alpha, y/\alpha)$ and $V := H^\top$. Positive coordinate scaling preserves validity since $F_\lambda(\alpha x) = F_{\lambda/\alpha}(x)$. Hence $H + V = p_\alpha - p_0$, $H(0,0) = V(0,0) = 0$, all nonzero coordinates lie in $\{1\} \cup \{\alpha/s : s \in S\}$, and using $0 \le \pi_\alpha \le 1$,
\begin{equation}
\lVert H \rVert_1 + \lVert V \rVert_1 = \lVert \tilde{H} \rVert_1 = \sum_{r,s\in S} |M_{rs}| + \sum_{s\in S} \pi_s + \sum_{s\in S} |\pi_s - \delta_{s,\alpha}| = \lVert M \rVert_1 + 3 - 2\pi_\alpha,
\end{equation}
proving Eq.~\eqref{eq:sm_axis_norm}.

For the converse, let $(H, V)$ be any valid TIPG obeying $H + V = p_\alpha - p_0$ ($\alpha > 0$). Its symmetrization $\bar{H} := \tfrac{1}{2}(H + V^\top)$, $\bar{V} := \bar{H}^\top$ remains valid, obeys $\bar{H} + \bar{V} = p_\alpha - p_0$, and satisfies $\lVert \bar{H} \rVert_1 + \lVert \bar{V} \rVert_1 \le \lVert H \rVert_1 + \lVert V \rVert_1$ by the triangle inequality. Setting $\tilde{H}(x,y) := 2\bar{H}(\alpha x, \alpha y)$ gives a horizontally valid move with $\lVert \tilde{H} \rVert_1 = \lVert \bar{H} \rVert_1 + \lVert \bar{V} \rVert_1$, $\tilde{H} + \tilde{H}^\top = 2[1,1] - [1/\alpha, 0] - [0, 1/\alpha]$, and hence $\tilde{H}(0,0) = 0$. Let $S$ be the finite set of reciprocals of all positive coordinates in $\operatorname{supp}(\tilde{H})$, adjoining $1$ and $\alpha$ if absent, and set $M_{rs} := \tilde{H}(1/r, 1/s)$. Balance gives $M + M^\top = 2E$, and horizontal validity at $y = 1/s$ gives admissibility of $M$. Mass conservation at $y = 1/s$ fixes $\tilde{H}(0, 1/s) = -\pi_s$, and balance on $y = 0$ fixes $\tilde{H}(1/s, 0) = \pi_s - \delta_{s,\alpha}$, yielding Eq.~\eqref{eq:sm_axis_converse}. Finally, horizontal validity on $y = 0$ reads
\begin{equation}
\psi(\lambda) := \sum_{s\in S} \frac{\pi_s}{1 + \lambda s} - \frac{1}{1 + \lambda\alpha} \ge 0 \qquad (\lambda > 0).
\end{equation}
Since $\psi(0) = 0$, letting $\lambda \to 0^+$ gives $\psi'(0^+) = \alpha - \kappa(M) \ge 0$.
\end{proof}

\emph{Example (A two-label admissible matrix).} On $S = \{s, 1\}$ with $0 < s < 1$, the general matrix obeying $M + M^\top = 2E$ (indexing rows and columns in order $s, 1$) is
\begin{equation}
M = \begin{pmatrix} 0 & -b \\ b & 1 \end{pmatrix}.
\end{equation}
Its two column Cauchy transforms are $b/(1 + z)$ and $1/(1 + z) - b/(s + z) = [(s - b) + (1 - b)z]/[(1 + z)(s + z)]$, so $M$ is admissible if and only if $0 \le b \le s$. The column sums form the probability distribution $\pi_s = b$ and $\pi_1 = 1 - b$, with endpoint threshold $\kappa(M) = bs + (1 - b) = 1 - b(1 - s)$. Taking $b = s$ gives $\kappa(M) = 1 - s + s^2 = \tfrac{3}{4} + (s - \tfrac{1}{2})^2$, whose minimum in this two-label family is $\kappa_{\min} = 3/4$ at $s = b = 1/2$ (though column $1$ vanishes at $z = 0$); choosing $s = 1/2$ and $b = 1/4$ gives $\kappa(M) = 7/8$ with both column transforms strictly positive for all $z \ge 0$.

Thus axis completion changes the entrywise $\ell_1$ weight only by an additive constant $3 - 2\pi_\alpha \in [1, 3]$. Note that $\kappa(M)$ is the endpoint threshold for axis completion into a symmetric TIPG, rather than the cheating probability of a compiled protocol (which obeys $P^*(\Pi_\epsilon) \le \beta$ after scheduling in Sec.~\ref{sec:sm_protocol}).

\subsection{Symmetric Cauchy representation}
\label{subsec:sm_cauchy}

Admissibility couples two distinct requirements, namely antisymmetric cancellation of interior weights ($M + M^\top = 2E$) and positivity of every column transform ($\sum_r M_{rs}/(r+z) \ge 0$). Directly choosing entries of $M$ is awkward because adjusting one entry affects two columns and antisymmetry simultaneously. We therefore introduce real symmetric parameters $W = W^\top$ on bounded coordinate sets $S \subset (a, 1]$ so that cancellation holds identically, leaving only the positivity and normalization constraints to be controlled. Proving the resolvent identities for all $z \ge 0$ (including $z = 0$) supports strict positivity at $z = 0$ in Theorem~\ref{thm:finite_M}.

\begin{smtheorem}[Symmetric Cauchy parametrization]\label{thm:cauchy_encoding}
Fix $0 < a < 1$, $\theta > 0$, and a finite coordinate set $S = \{s_*\} \cup \{s_i : i \in I\} \subset (a, 1]$ with $s_* = 1$ and pairwise distinct $s_i \in (a, 1)$. Define the inverse M\"obius nodes $x_i := (s_i - a)/(1 - s_i) > 0$, so that $s_i = (x_i + a)/(1 + x_i)$. Writing $M_{ij} := M_{s_i,s_j}$, $M_{*j} := M_{1,s_j}$, $M_{j*} := M_{s_j,1}$, and $M_{**} := M_{1,1}$, the affine map $W \mapsto M = E + \mathcal{A}(W)$ defined by
\begin{equation}\label{eq:sm_M_param}
\begin{aligned}
M_{**} &= 1, \qquad M_{*j} = -M_{j*} = \frac{\theta}{1 + x_j}\sum_{i\in I} W_{ij}, \\
M_{ij} &= \frac{\theta W_{ij}(x_j - x_i)}{(1 + x_i)(1 + x_j)} = \frac{\theta}{1 - a}(s_j - s_i)W_{ij}
\end{aligned}
\end{equation}
is an affine bijection between real symmetric matrices $W = W^\top \in \mathbb{R}^{I\times I}$ and real matrices $M \in \mathbb{R}^{S\times S}$ satisfying $M + M^\top = 2E$. Defining the column Cauchy transforms $w_j(t) := \sum_{i\in I} W_{ij}/(x_i + t)$ for $t \in [0,\infty)$, the following properties hold.
\begin{enumerate}
\item[(i)] For every $z \ge 0$, setting $t := (a + z)/(1 + z) \in [a, 1)$ and $q_z(r) := (1 + z)/(r + z) > 0$ ($r \in S$),
\begin{equation}\label{eq:sm_col_identities}
(M^\top q_z)_j = \frac{\theta w_j(t)}{q_z(s_j)} \quad (j \in I), \qquad (M^\top q_z)_* = 1 - \theta\sum_{j\in I} w_j(t).
\end{equation}
\item[(ii)] Within this affine bijection, $M$ is admissible if and only if
\begin{equation}\label{eq:sm_w_cond}
w_j(t) \ge 0 \quad (j \in I) \qquad \text{and} \qquad \theta\sum_{j\in I} w_j(t) \le 1 \qquad \text{for all } t \in [a, 1].
\end{equation}
In that case, the column masses are $\pi_{s_j} = \theta w_j(1)$ ($j \in I$) and $\pi_1 = 1 - \theta\sum_{j\in I} w_j(1)$, and the first moment satisfies
\begin{equation}\label{eq:sm_kappa}
\kappa(M) = 1 - \theta(1 - a)\sum_{j\in I} \frac{w_j(1)}{1 + x_j}.
\end{equation}
\item[(iii)] Adding any diagonal matrix $\operatorname{diag}(\Delta_j : j \in I)$ to $W$ preserves every ordinary-block entry $M_{ij}$ ($i, j \in I$, i.e., all entries of $M$ away from $s_* = 1$) while shifting the distinguished entries and column transforms by
\begin{equation}
\Delta M_{*j} = \frac{\theta\Delta_j}{1 + x_j}, \qquad \Delta M_{j*} = -\frac{\theta\Delta_j}{1 + x_j}, \qquad \Delta w_j(t) = \frac{\Delta_j}{x_j + t} \qquad (j \in I).
\end{equation}
\end{enumerate}
\end{smtheorem}

\begin{proof}
Because $x \mapsto (x + a)/(1 + x) = 1 - (1 - a)/(1 + x)$ is a strictly increasing bijection from $(0,\infty)$ onto $(a,1)$, the nodes $\{x_i\}_{i\in I}$ are strictly positive and pairwise distinct. Direct subtraction gives
\begin{equation}
s_j - s_i = \frac{x_j + a}{1 + x_j} - \frac{x_i + a}{1 + x_i} = \frac{(1 - a)(x_j - x_i)}{(1 + x_i)(1 + x_j)},
\end{equation}
verifying both forms of $M_{ij}$ in Eq.~\eqref{eq:sm_M_param}. If $W = W^\top$, swapping $i$ and $j$ negates $s_j - s_i$ and preserves $W_{ij}$, so $M + M^\top = 2E$. Conversely, any $M \in \mathbb{R}^{S\times S}$ with $M + M^\top = 2E$ uniquely determines a symmetric $W$ via
\begin{equation}
W_{ij} = \frac{(1 - a)M_{ij}}{\theta(s_j - s_i)} \quad (i \ne j), \qquad W_{jj} = \frac{1 + x_j}{\theta} M_{*j} - \sum_{i\ne j} W_{ij},
\end{equation}
whose image under Eq.~\eqref{eq:sm_M_param} recovers $M$ identically. Because $(s_j - s_i)$ vanishes on the diagonal, adding $\operatorname{diag}(\Delta_j : j \in I)$ to $W$ preserves every ordinary-block entry $M_{ij}$ and yields part~(iii).

For part~(i), fix any $z \ge 0$, and set $t := (a + z)/(1 + z) \in [a, 1)$ and $q_z(r) := (1 + z)/(r + z) > 0$ (well defined at $z = 0$ since $r > a > 0$, with $q_0(r) = 1/r$). Then $q_z(1) = 1$ and
\begin{equation}\label{eq:sm_qz}
q_z(s_i) = \frac{1 + z}{\frac{x_i + a}{1 + x_i} + z} = \frac{(1 + z)(1 + x_i)}{(1 + z)x_i + (a + z)} = \frac{1 + x_i}{x_i + t}.
\end{equation}
Substituting Eqs.~\eqref{eq:sm_M_param} and~\eqref{eq:sm_qz} into an ordinary column $s_j$ cancels $(1 + x_i)$ and uses $1 + (x_j - x_i)/(x_i + t) = (x_j + t)/(x_i + t)$, yielding
\begin{equation}
\begin{aligned}
(M^\top q_z)_j &= q_z(1)M_{*j} + \sum_{i\in I} q_z(s_i) M_{ij}
= \frac{\theta}{1 + x_j}\sum_{i\in I} W_{ij}\left(1 + \frac{x_j - x_i}{x_i + t}\right) \\[3pt]
&= \frac{\theta(x_j + t)}{1 + x_j}\sum_{i\in I} \frac{W_{ij}}{x_i + t} = \frac{\theta w_j(t)}{q_z(s_j)}.
\end{aligned}
\end{equation}
For the distinguished column $s_* = 1$, applying $M_{i*} = -M_{*i}$ and $W_{ji} = W_{ij}$ cancels $(1 + x_i)$ directly, giving
\begin{equation}
(M^\top q_z)_* = 1 - \sum_{i\in I} \frac{1 + x_i}{x_i + t}\cdot\frac{\theta}{1 + x_i}\sum_{j\in I} W_{ji} = 1 - \theta\sum_{j\in I} w_j(t),
\end{equation}
and establishing Eq.~\eqref{eq:sm_col_identities}.

For part~(ii), admissibility at $z > 0$ is equivalent to $(M^\top q_z)_s \ge 0$ for all $s \in S$. Because $z \mapsto (a + z)/(1 + z)$ maps $(0,\infty)$ bijectively onto $(a, 1)$ and $q_z(s_j), \theta > 0$, part~(i) reduces admissibility to $w_j(t) \ge 0$ and $\theta\sum_{j\in I} w_j(t) \le 1$ on $(a, 1)$. Continuity of each rational function $w_j(t)$ on $[a, 1]$ extends these inequalities equivalently to $[a, 1]$ (with $t = 1$ corresponding to $z \to \infty$), proving Eq.~\eqref{eq:sm_w_cond}. Letting $z \to \infty$ gives $t \to 1$, $q_z(r) \to 1$, and $(M^\top q_z)_s \to \pi_s$, so Eq.~\eqref{eq:sm_col_identities} yields $\pi_{s_j} = \theta w_j(1)$ and $\pi_1 = 1 - \theta\sum_{j\in I} w_j(1)$. Using $\sum_{s\in S}\pi_s = 1$ and $1 - s_j = (1 - a)/(1 + x_j)$ gives
\begin{equation}
\kappa(M) = 1 - \sum_{s\in S}(1 - s)\pi_s = 1 - \sum_{j\in I} (1 - s_j)\theta w_j(1) = 1 - \theta(1 - a)\sum_{j\in I} \frac{w_j(1)}{1 + x_j},
\end{equation}
proving Eq.~\eqref{eq:sm_kappa}.
\end{proof}

Notice why the distinguished column response takes the simple residual form $(M^\top q_z)_* = 1 - \theta\sum_{j\in I} w_j(t)$. Because $M + M^\top = 2E$, any real vector $q$ obeys $q^\top M^\top q = q^\top E q = q(1)^2$; applying this identity to $q_z$ [$q_z(1) = 1$] and substituting $(M^\top q_z)_j = \theta w_j(t)/q_z(s_j)$ cancels $q_z(s_j)$ and leaves $(M^\top q_z)_* + \theta\sum_{j\in I} w_j(t) = 1$. In this representation, the ordinary responses $w_j(t)$ determine positivity and the column probabilities ($t = 1$ gives $\pi_{s_j}$, while $t = a$ corresponds to $z = 0$ and governs first-moment signs), their total rescaled mass controls the distinguished column, and the diagonal parameters allow individual responses to be corrected without changing any entry of $M$ away from $s = 1$ or violating $M + M^\top = 2E$.

\section{Polynomial Concentration}
\label{sec:sm_jackson}

Equation~\eqref{eq:sm_bias_decomp} shows that achieving a small endpoint excess requires concentrating the column probabilities near $s = 1/2$ while nearly saturating $\sum_s \pi_s/s \le 2$. To formulate a continuum reference target, set $a = 0$ and $t = 1$ in the centered coordinate $v = (x - t)/(x + t) \in (-1, 1)$, so that $(1 + v)/2 = x/(x + 1)$ coincides with $s = (x + a)/(1 + x)$, centering $s = 1/2$ at $v = 0$ with $1/s = 2/(1 + v)$. (For the finite construction with $a > 0$, the actual coordinate at $t = 1$ is $s = (x + a)/(1 + x) = a + (1 - a)(1 + v)/2$, introducing the controlled finite cutoff correction quantified in Theorem~\ref{thm:finite_M}.) Given any even probability density $\Phi(v) \ge 0$ on $[-1, 1]$ with second moment $\nu := \int_{-1}^1 v^2 \Phi(v)\,dv$, multiplying by $(1 + v)$ defines the tilted column-mass density $f(v) := (1 + v)\Phi(v)$ (with no residual atom at $s = 1$), which satisfies
\begin{equation}\label{eq:sm_tilt_bridge}
\int_{-1}^{1} (1 + v)\Phi(v)\,dv = 1, \qquad
\int_{-1}^{1} \frac{2}{1 + v}(1 + v)\Phi(v)\,dv = 2, \qquad
\int_{-1}^{1} \frac{1 + v}{2}(1 + v)\Phi(v)\,dv = \frac{1 + \nu}{2}.
\end{equation}
Evenness ($\int_{-1}^1 v\Phi(v)\,dv = 0$) preserves unit mass, and the factor $(1 + v)$ cancels the denominator in $1/s = 2/(1 + v)$ to fix $\mathbb{E}_f[1/s] = 2$ identically, removing the second term of Eq.~\eqref{eq:sm_bias_decomp} and reducing the continuum endpoint excess to $\kappa^{\mathrm{cont}} - 1/2 = \nu/2$ [Eq.~(4) of the main text]. Making the endpoint excess small therefore reduces to finding an even density $\Phi$ with a small second moment $\nu$ and realizing the resulting shifted family across $t \in [a, 1]$ so as to satisfy Eq.~\eqref{eq:sm_w_cond} simultaneously.

For clarity across the remainder of this document, the coordinate representations used below are summarized in the following table.

\begin{center}
\setlength{\tabcolsep}{10pt}
\renewcommand{\arraystretch}{1.25}
\begin{tabular}{ll}
\hline\hline
Coordinate representation & Definition \\
\hline
Point-game coordinates & $(x, y) \in [0,\infty)^2$ \\
Reciprocal matrix coordinates & $r = \alpha/x$, $s = \alpha/y$ (for positive coordinates; $s_* = 1$) \\
Ordinary Cauchy nodes ($j \in I$) & $x_j := (s_j - a)/(1 - s_j) \in (0,\infty)$ (for $s_j \in (a, 1)$) \\
Logarithmic grid nodes & $u_j := \ln x_j = jh \in \mathbb{R}$ \\
Relative logarithmic coordinate & $u := \ln(x/t) \in \mathbb{R}$ ($u = u_j - \ln t$ on the grid) \\
Bounded relative coordinates & $v_j(t) := (x_j - t)/(x_j + t) = \tanh((u_j - \ln t)/2) \in (-1, 1)$ \\
\hline\hline
\end{tabular}
\end{center}
The Cauchy nodes $x_j$ are auxiliary variables and are not the actual point-game coordinates; in general $x_j \ne \alpha/s_j$, and the distinguished coordinate $s_* = 1$ is handled separately with no finite Cauchy node.

\subsection{Beta and Jackson profiles}
\label{subsec:sm_profiles}

Mochon's continuum ladder with parameter $k$~\cite[Sec.~5.1, Eqs.~(160)--(163)]{Mochon2007} has axis density $\varrho_k(\chi) \propto (\chi - \chi_*)^{k-1}/\chi^{2k+1}$ for $\chi \ge \chi_*$, yielding the limiting cheating-probability bound $\chi_* = (k + 1)/(2k + 1) = 1/2 + 1/(4k + 2)$. Substituting $\tilde{w} := \chi_*/\chi \in (0, 1]$ gives $\chi = \chi_*/\tilde{w}$, $|d\chi| = \chi_* \tilde{w}^{-2}\,d\tilde{w}$, and
\begin{equation}
\varrho_k(\chi)\,|d\chi| \propto \frac{[\chi_*(1 - \tilde{w})/\tilde{w}]^{k-1}}{(\chi_*/\tilde{w})^{2k+1}}\cdot\frac{\chi_*}{\tilde{w}^2}\,d\tilde{w} \propto \tilde{w}^k(1 - \tilde{w})^{k-1}\,d\tilde{w},
\end{equation}
a $\mathrm{Beta}(k + 1, k)$ distribution. Setting $v := 2\tilde{w} - 1 \in (-1, 1]$ yields a tilted density proportional to $(1 + v)(1 - v^2)^{k-1}\,dv$, whose normalized even baseline is $\Phi_k^{\mathrm{B}}(v) := (1 - v^2)^{k-1}/I_k^{\mathrm{B}}$ of degree $2(k - 1)$, where $I_k^{\mathrm{B}} := \int_{-1}^1 (1 - v^2)^{k-1}\,dv$. Substituting $w = v^2$ on $v \in (0, 1)$ expresses both integrals via the beta function $B(p, q) = \Gamma(p)\Gamma(q)/\Gamma(p + q)$,
\begin{equation}
I_k^{\mathrm{B}} = B\!\left(\frac{1}{2}, k\right), \qquad \int_{-1}^{1} v^2(1 - v^2)^{k-1}\,dv = B\!\left(\frac{3}{2}, k\right),
\end{equation}
giving the exact second moment
\begin{equation}\label{eq:sm_beta_mom}
\nu_k^{\mathrm{B}} := \int_{-1}^{1} v^2 \Phi_k^{\mathrm{B}}(v)\,dv = \frac{\Gamma(3/2)\Gamma(k + 1/2)}{\Gamma(1/2)\Gamma(k + 3/2)} = \frac{1}{2k + 1}.
\end{equation}
Because $v^3\Phi_k^{\mathrm{B}}(v)$ is odd on $[-1, 1]$, the tilted density has the same second moment $\nu_k^{\mathrm{B}}$. By Eq.~\eqref{eq:sm_tilt_bridge}, the ideal excess $\nu_k^{\mathrm{B}}/2 = 1/(4k + 2)$ matches Mochon's threshold identically, requiring degree $2(k - 1) = \Theta(\epsilon^{-1})$ within the beta-ladder family.

To improve the second-moment scaling from inverse-degree to inverse-square-degree, fix an odd integer $n \ge 3$ and let $T_n(\cos\varphi) = \cos(n\varphi)$ be the first-kind Chebyshev polynomial. Writing $\varphi = \pi/2 - \vartheta$ ($v = \sin\vartheta$), oddness of $n$ gives $T_n(v) = (-1)^{(n-1)/2}\sin(n\vartheta)$. Thus $T_n(v)/(nv)$ extends continuously across $v = 0$ to an even polynomial of degree $n - 1$ taking value $(-1)^{(n-1)/2}$ at $v = 0$. Taking its fourth power defines our fourth-power Chebyshev-Jackson profile~\cite{Jackson1912,DeVore1993} [Eq.~(5) of the main text],
\begin{equation}\label{eq:sm_Qn_def}
Q_n(v) := \left(\frac{T_n(v)}{nv}\right)^4, \qquad I_n := \int_{-1}^{1} Q_n(v)\,dv, \qquad \Phi_n(v) := \frac{Q_n(v)}{I_n}, \qquad P_n(v) := (1 - v^2)\Phi_n(v),
\end{equation}
with continuous extension $Q_n(0) = 1$, $\deg Q_n = d := 4n - 4$, $\deg P_n = 4n - 2$, and second moment $\nu_n := \int_{-1}^1 v^2 \Phi_n(v)\,dv$.

Within the even-power family $Q_n^{(p)}(v) := [T_n(v)/(nv)]^p$, the second power ($p = 2$, Fej\'er-type) fails to improve the second-moment scaling. Substituting $v = \cos\varphi$ gives
\begin{equation}
\int_{-1}^{1} v^2 Q_n^{(2)}(v)\,dv = \frac{1}{2n^2}\int_{0}^{\pi} [1 + \cos(2n\varphi)]\sin\varphi\,d\varphi = \frac{1}{n^2}\left(1 - \frac{1}{4n^2 - 1}\right) = \Theta(n^{-2}).
\end{equation}
Meanwhile, using $0 \le Q_n^{(2)}(v) \le \min(1, (n|v|)^{-2})$ and $Q_n^{(2)}(v) \ge 1/4$ on $|v| \le 1/(4n)$ (proved as in Steps~1--2 of Lemma~\ref{lem:chebyshev}) yields
\begin{equation}
\frac{1}{8n} \le I_n^{(2)} := \int_{-1}^{1} Q_n^{(2)}(v)\,dv \le 2\int_{0}^{1/n} 1\,dv + 2\int_{1/n}^{\infty} \frac{dv}{n^2 v^2} = \frac{4}{n},
\end{equation}
so $\nu_n^{(2)} = \Theta(n^{-2})/\Theta(n^{-1}) = \Theta(n^{-1})$. As summarized below, the fourth power suppresses the oscillatory tail envelope while keeping the normalization integral of order $n^{-1}$.

\begin{center}
\setlength{\tabcolsep}{16pt}
\renewcommand{\arraystretch}{1.25}
\begin{tabular}{lcc}
\hline\hline
Quantity & $p = 2$ (Fej\'er-type) & $p = 4$ (Jackson-type) \\
\hline
Central peak width & $\Theta(n^{-1})$ & $\Theta(n^{-1})$ \\
Tail upper envelope & $(n|v|)^{-2}$ & $(n|v|)^{-4}$ \\
Normalization integral & $\Theta(n^{-1})$ & $\Theta(n^{-1})$ \\
Unnormalized second moment & $\Theta(n^{-2})$ & $\Theta(n^{-3})$ \\
Normalized second moment $\nu$ & $\Theta(n^{-1})$ & $\Theta(n^{-2})$ \\
\hline\hline
\end{tabular}
\end{center}

\subsection{Concentration bounds}
\label{subsec:sm_conc_bounds}

For any polynomial $f(v) = \sum_j a_j v^j$, define its monomial coefficient norm $\lVert f \rVert_{\mathrm{coef}} := \sum_j |a_j|$, which is submultiplicative ($\lVert fg \rVert_{\mathrm{coef}} \le \lVert f \rVert_{\mathrm{coef}}\lVert g \rVert_{\mathrm{coef}}$).

\begin{smlemma}[Concentration bounds]\label{lem:chebyshev}
For every odd integer $n \ge 3$,
\begin{equation}\label{eq:sm_cheb_bounds}
\frac{1}{32n} \le I_n \le \frac{8}{3n}, \qquad \frac{1}{4096n^2} \le \nu_n \le \frac{256}{3n^2}.
\end{equation}
Moreover, $P_n$ is an even polynomial, nonnegative on $[-1,1]$, of degree $4n - 2 < 4n$, satisfying $\max_{v\in[-1,1]} P_n(v) \le 32n$, $\lVert \Phi_n \rVert_{\mathrm{coef}} \le 32n\,3^{4n}$, and $\lVert P_n \rVert_{\mathrm{coef}} \le 64n\,3^{4n}$.
\end{smlemma}

\begin{proof}
\emph{Step 1 (Pointwise envelope).} Setting $\vartheta := \arcsin v \in [-\pi/2, \pi/2]$ gives $|T_n(v)| = |\sin(n\vartheta)| \le \min(1, n|\sin\vartheta|) = \min(1, n|v|)$ (by the sine addition formula and induction), whence $Q_n(0) = 1$ and
\begin{equation}\label{eq:sm_Qn_env}
0 \le Q_n(v) \le \min\!\big(1,\, (n|v|)^{-4}\big) \qquad \text{for all } v \in [-1,1]\setminus\{0\}.
\end{equation}

\emph{Step 2 (Central lower bounds).} For $|v| \le 1/(4n)$ ($n \ge 3$, so $|v| \le 1/12$), $(1 - \tau^2)^{-1/2} \in [1, 2]$ on $[0, 1/12]$ gives $|v| \le |\vartheta| \le 2|v|$ and $n|\vartheta| \le 1/2 < \pi/2$. Concavity of $\sin$ on $[0, \pi/2]$ yields $|\sin(n\vartheta)| \ge n|\vartheta|/2 \ge n|v|/2$, so $Q_n(v) \ge 1/16$ on $[-1/(4n), 1/(4n)]$. Integrating gives
\begin{equation}
I_n \ge \frac{1}{16}\cdot\frac{1}{2n} = \frac{1}{32n} \qquad \text{and} \qquad \int_{-1}^{1} v^2 Q_n(v)\,dv \ge \frac{1}{16}\int_{-1/(4n)}^{1/(4n)} v^2\,dv = \frac{1}{1536n^3}.
\end{equation}

\emph{Step 3 (Split-domain upper bounds).} Splitting $[-1,1]$ at $|v| = 1/n$ and applying Eq.~\eqref{eq:sm_Qn_env} gives
\begin{equation}
I_n \le 2\int_{0}^{1/n} 1\,dv + 2\int_{1/n}^{\infty} (nv)^{-4}\,dv = \frac{8}{3n}, \qquad \int_{-1}^{1} v^2 Q_n(v)\,dv \le 2\int_{0}^{1/n} v^2\,dv + 2\int_{1/n}^{\infty} v^2(nv)^{-4}\,dv = \frac{8}{3n^3}.
\end{equation}
Taking ratios proves Eq.~\eqref{eq:sm_cheb_bounds}.

\emph{Step 4 (Coefficient norms).} Clearly $P_n(v) = (1 - v^2)Q_n(v)/I_n$ is even, nonnegative on $[-1,1]$, of degree $4n - 2$, and obeys $P_n(v) \le I_n^{-1} \le 32n$. From $T_0 = 1$, $T_1 = v$, and $T_{j+1} = 2vT_j - T_{j-1}$, induction gives $\lVert T_j \rVert_{\mathrm{coef}} \le 3^j$. Dividing odd $T_n(v)$ by $v$ preserves coefficients, so $\lVert T_n(v)/(nv) \rVert_{\mathrm{coef}} \le 3^n$ and $\lVert Q_n \rVert_{\mathrm{coef}} \le 3^{4n}$. Multiplying by $I_n^{-1} \le 32n$ and by $1 - v^2$ ($\lVert 1 - v^2 \rVert_{\mathrm{coef}} = 2$) gives $\lVert \Phi_n \rVert_{\mathrm{coef}} \le 32n\,3^{4n}$ and $\lVert P_n \rVert_{\mathrm{coef}} \le 64n\,3^{4n}$.
\end{proof}

\begin{smtheorem}[Exact concentration asymptotics]\label{thm:asymp_const}
As $n \to \infty$ over odd integers,
\begin{equation}\label{eq:sm_asymp_const}
\lim_{n\to\infty} n I_n = \frac{2\pi}{3} \qquad \text{and} \qquad \lim_{n\to\infty} n^2 \nu_n = \frac{3}{4}.
\end{equation}
In particular, at equal degree $d = 4(n - 1) = 2(k - 1)$, writing $\nu_{\mathrm{B}}(d) := \nu_k^{\mathrm{B}}$ and $\nu_{\mathrm{J}}(d) := \nu_n$, we have $\nu_{\mathrm{B}}(d) = (d + 3)^{-1} \sim d^{-1}$ whereas $\nu_{\mathrm{J}}(d) \sim 12 d^{-2}$.
\end{smtheorem}

\begin{proof}
Set $v = \tau/n$ and define $\tilde{Q}_n(\tau) := Q_n(\tau/n)$ for $|\tau| \le n$ and $0$ for $|\tau| > n$. Pointwise, $\tilde{Q}_n(\tau) \to (\sin\tau/\tau)^4$ as odd $n \to \infty$, while Eq.~\eqref{eq:sm_Qn_env} gives the integrable dominating bounds $\tilde{Q}_n(\tau) \le \min(1, |\tau|^{-4})$ and $\tau^2\tilde{Q}_n(\tau) \le \min(\tau^2, |\tau|^{-2})$. Dominated convergence yields
\begin{equation}
\lim_{n\to\infty} n I_n = \int_{\mathbb{R}} \frac{\sin^4\tau}{\tau^4}\,d\tau \qquad \text{and} \qquad \lim_{n\to\infty} n^3 \int_{-1}^{1} v^2 Q_n(v)\,dv = \int_{\mathbb{R}} \frac{\sin^4\tau}{\tau^2}\,d\tau.
\end{equation}
We evaluate both integrals from the standard identity $\int_{\mathbb{R}} (1 - \cos(c\tau))\tau^{-2}\,d\tau = \pi|c|$ ($c \in \mathbb{R}$), which follows by integration by parts from the Dirichlet integral $\int_0^\infty (\sin x/x)\,dx = \pi/2$ (verified via $J(\gamma) := \int_0^\infty e^{-\gamma x}(\sin x/x)\,dx = \pi/2 - \arctan\gamma$ for $\gamma > 0$ and the uniform tail bound $|\int_R^\infty e^{-\gamma x}(\sin x/x)\,dx| \le 2/R$ from integration by parts). Expanding $\sin^4\tau = \tfrac{1}{8}[4(1 - \cos 2\tau) - (1 - \cos 4\tau)]$ yields
\begin{equation}
\int_{\mathbb{R}} \frac{\sin^4\tau}{\tau^2}\,d\tau = \frac{4(2\pi) - 4\pi}{8} = \frac{\pi}{2}.
\end{equation}
Because $\sin^4\tau = O(\tau^4)$ and $(\sin^4\tau)' = O(\tau^3)$ near $\tau = 0$ while the numerator and its derivatives are bounded at infinity, the boundary terms vanish at both the origin and infinity. Integrating by parts twice and using $(\sin^4\tau)'' = 2[(1 - \cos 4\tau) - (1 - \cos 2\tau)]$ therefore gives
\begin{equation}
\int_{\mathbb{R}} \frac{\sin^4\tau}{\tau^4}\,d\tau = \frac{1}{6}\int_{\mathbb{R}} \frac{(\sin^4\tau)''}{\tau^2}\,d\tau = \frac{4\pi - 2\pi}{3} = \frac{2\pi}{3}.
\end{equation}
Taking the ratio proves Eq.~\eqref{eq:sm_asymp_const}, and substituting $n = d/4 + 1$ yields $\nu_{\mathrm{J}}(d) \sim 12 d^{-2}$.
\end{proof}

Direct numerical evaluation at the four equal degrees $d = 4(n - 1) = 2(k - 1)$ plotted in Fig.~1(b) of the main text illustrates the asymptotic laws of Theorem~\ref{thm:asymp_const} (at $d = 40$, $\sqrt{\nu}$ drops from $0.1525$ to $0.0770$).

\begin{center}
\setlength{\tabcolsep}{12pt}
\renewcommand{\arraystretch}{1.25}
\begin{tabular}{ccccc}
\hline\hline
$d$ & $(n,\,k)$ & $\nu_{\mathrm{B}}(d) = (d + 3)^{-1}$ & $\nu_{\mathrm{J}}(d) = \nu_n$ & $n^2\nu_n$ (limit $0.75$) \\
\hline
$8$ & $(3,\,5)$ & $0.090909$ & $0.068978$ & $0.6208$ \\
$16$ & $(5,\,9)$ & $0.052632$ & $0.026988$ & $0.6747$ \\
$40$ & $(11,\,21)$ & $0.023256$ & $0.005923$ & $0.7167$ \\
$400$ & $(101,\,201)$ & $0.002481$ & $0.00007317$ & $0.7464$ \\
\hline\hline
\end{tabular}
\end{center}

Within the class of normalized nonnegative polynomial densities of bounded degree on $[-1, 1]$, no polynomial profile can improve upon the inverse-square degree scaling achieved by $\Phi_n$.

\begin{smproposition}[Optimal concentration order for polynomial densities]\label{prop:poly_lb}
For every integer $d \ge 0$, define
\begin{equation}
m_d := \inf\left\{\int_{-1}^{1} v^2 p(v)\,dv : p \in \mathbb{R}[v],\; \deg p \le d,\; p(v) \ge 0\text{ on }[-1, 1],\; \int_{-1}^{1} p(v)\,dv = 1\right\}.
\end{equation}
Then $m_d \ge 9\pi^2/[512(2d + 5)^2]$ for all $d \ge 0$, and $m_d = \Theta(d^{-2})$ as $d \to \infty$ (with the exact same infimum when restricted to even polynomials).
\end{smproposition}

\begin{proof}
Let $p \in \mathbb{R}[v]$ be any admissible polynomial density of degree at most $d$, and define the nonnegative trigonometric polynomial $B(\varphi) := \sin^2\varphi\,p(\cos\varphi)$ of trigonometric degree at most $d + 2$. Using the reflection symmetry $B(2\pi - \varphi) = B(\varphi)$ and substituting $v = \cos\varphi$ gives
\begin{equation}
\int_{0}^{2\pi} B(\varphi)\,d\varphi = 2\int_{0}^{\pi} \sin^2\varphi\,p(\cos\varphi)\,d\varphi = 2\int_{-1}^{1} \sqrt{1 - v^2}\,p(v)\,dv \le 2\int_{-1}^{1} p(v)\,dv = 2.
\end{equation}
Expanding $B(\varphi) = \sum_{k=-(d+2)}^{d+2} \hat{B}_k e^{\mathrm{i} k\varphi}$, nonnegativity of $B$ yields $|\hat{B}_k| \le \tfrac{1}{2\pi}\int_0^{2\pi} B(\varphi)\,d\varphi \le 1/\pi$ for each of the $2d + 5$ Fourier terms, hence $B(\varphi) \le (2d + 5)/\pi$ everywhere. For $|v| \le 1/2$, we have $1 - v^2 \ge 3/4$ and thus $p(v) = B(\arccos v)/(1 - v^2) \le 4(2d + 5)/(3\pi)$. Setting $b_d := 3\pi/[16(2d + 5)] < 1/2$, the probability mass inside $[-b_d, b_d]$ is at most $2b_d\cdot 4(2d + 5)/(3\pi) = 1/2$. At least half of the mass therefore lies outside $[-b_d, b_d]$, yielding
\begin{equation}
\int_{-1}^{1} v^2 p(v)\,dv \ge b_d^2 \int_{|v| > b_d} p(v)\,dv \ge \frac{b_d^2}{2} = \frac{9\pi^2}{512(2d + 5)^2} = \Omega(d^{-2}).
\end{equation}
For the matching upper bound when $d \ge 8$, choosing the largest odd $n \ge 3$ with $d_n := 4(n - 1) \le d$ satisfies $d_n > d - 8$ and hence $m_d \le \nu_n = O(d_n^{-2}) = O(d^{-2})$ by Lemma~\ref{lem:chebyshev} and Theorem~\ref{thm:asymp_const}. Finally, replacing any admissible $p$ by its even symmetrization $[p(v) + p(-v)]/2$ preserves nonnegativity, degree, normalization, and second moment, showing that restricting to even polynomials leaves the exact infimum $m_d$ unchanged.
\end{proof}

Proposition~\ref{prop:poly_lb} is a class-specific optimality statement for nonnegative polynomial densities on $[-1, 1]$ (cf.\ classical polynomial approximation bounds~\cite{DeVore1993}); it does not claim optimality of the constant $12$ in Theorem~\ref{thm:asymp_const}, nor does it serve as a lower bound for unrestricted quantum WCF protocols.

\subsection{Analytic target densities}
\label{subsec:sm_analytic_dens}

Passing to logarithmic coordinates $u \in \mathbb{R}$ via $v(u) := \tanh(u/2) \in (-1, 1)$ and $K(u) := [2\cosh(u/2)]^{-1}$, we have $du = 2\,dv/(1 - v^2)$ and $(1 + e^u)^{-1} = (1 - v(u))/2$. For Sec.~\ref{sec:sm_finite}, define the three nonnegative target integrands below.
\begin{itemize}
\item $G_n(u) := \tfrac{1}{2}[1 + v(u)]P_n(v(u))$, controlling the ordinary-column sum $\sum_j w_j(t)$ on $t \in [a, 1]$;
\item $\hat{G}_n(u) := G_n(u)/(1 + e^u)$, controlling the bias sum $\sum_j w_j(1)/(1 + x_j)$ in Eq.~\eqref{eq:sm_kappa};
\item $G_{n,2}(u) := v(u)^2 G_n(u)$, controlling the additional uniform second-moment property in Theorem~\ref{thm:finite_M} (whereas $G_n$ and $\hat{G}_n$ already suffice for Theorem~1 of the main text).
\end{itemize}
Because $P_n(v) = (1 - v^2)\Phi_n(v)$ cancels $du/dv = 2/(1 - v^2)$, Eq.~\eqref{eq:sm_tilt_bridge} gives the exact continuum integrals
\begin{equation}\label{eq:sm_cont_ints}
\begin{aligned}
\int_{\mathbb{R}} G_n(u)\,du &= \int_{-1}^{1} (1 + v)\Phi_n(v)\,dv = 1, \\[3pt]
\int_{\mathbb{R}} \hat{G}_n(u)\,du &= \int_{-1}^{1} \frac{1 - v^2}{2}\Phi_n(v)\,dv = \frac{1 - \nu_n}{2}, \\[3pt]
\int_{\mathbb{R}} G_{n,2}(u)\,du &= \int_{-1}^{1} v^2(1 + v)\Phi_n(v)\,dv = \nu_n,
\end{aligned}
\end{equation}
yielding $\kappa_n^{\mathrm{cont}} := 1 - \int_{\mathbb{R}} \hat{G}_n(u)\,du = 1/2 + \nu_n/2$. On $\mathbb{R}$, using $1 - v(u)^2 = \operatorname{sech}^2(u/2) \le 4e^{-|u|}$ and $\Phi_n(v) \le 32n$ gives
\begin{equation}\label{eq:sm_exp_env}
0 \le \hat{G}_n(u),\, G_{n,2}(u) \le G_n(u) \le 32n\,\operatorname{sech}^2(u/2) \le 128n\,e^{-|u|}.
\end{equation}

Writing $\zeta = u + \mathrm{i} y$ ($u, y \in \mathbb{R}$), the poles of $v(\zeta) = \tanh(\zeta/2)$ and $(1 + e^\zeta)^{-1} = (1 - v(\zeta))/2$ lie at $\zeta \in \mathrm{i}\pi(2\mathbb{Z} + 1)$, so all three densities are holomorphic on an open neighborhood of $|\operatorname{Im}\zeta| \le 1$. Throughout $|\operatorname{Im}\zeta| \le 1$, $\cos y \ge \cos 1 > 0$ and $\cosh u \ge \tfrac{1}{2}e^{|u|}$, whence
\begin{equation}
|v(\zeta)|^2 = \frac{\cosh u - \cos y}{\cosh u + \cos y} \le 1, \qquad |1 - v(\zeta)^2| = \frac{2}{\cosh u + \cos y} \le \frac{2}{\cosh u} \le 4e^{-|u|}.
\end{equation}
By Lemma~\ref{lem:chebyshev}, $|\Phi_n(v(\zeta))| \le \lVert \Phi_n \rVert_{\mathrm{coef}} \le 32n\,3^{4n}$. Combining with $|(1 \pm v(\zeta))/2| \le 1$ and $|v(\zeta)|^2 \le 1$, every $F \in \{G_n, \hat{G}_n, G_{n,2}\}$ obeys
\begin{equation}\label{eq:sm_strip_bound}
|F(\zeta)| \le 128n\,3^{4n} e^{-|\operatorname{Re}\zeta|} \qquad \text{for all } |\operatorname{Im}\zeta| \le 1.
\end{equation}
Both the strip half-width ($1$) and the spatial decay rate ($e^{-|\operatorname{Re}\zeta|}$) are independent of $n$, while the prefactor grows singly exponentially in $n$.

\section{Controlled Kernel Reconstruction}
\label{sec:sm_reconstruction}

We now realize the concentrated target $G_n(u)$ through column Cauchy transforms $w_j(t) = \sum_i W_{ij}/(x_i + t)$ of a real symmetric matrix $W$, keeping the total absolute reconstruction weight singly exponential in $n$. On the uniform logarithmic grid $x_j = e^{jh}$ used in Sec.~\ref{sec:sm_finite}, a symmetric coefficient sequence $\{c_\ell\}$ ($c_{-\ell} = c_\ell$, extended by $c_\ell := 0$ outside its finite support whenever written in unrestricted sums) leads to couplings $W_{ij}^{(0)} = h\sqrt{x_i x_j}\,c_{i-j}$. Setting $u := \ln(x_j/t)$ and rescaling symmetrically by $\sqrt{x_i x_j}$, the Cauchy kernel takes the common shifted-kernel representation
\begin{equation}
\frac{\sqrt{x_i x_j}}{x_i + t} = \sqrt{\frac{x_j}{t}}\cdot\frac{\sqrt{x_i t}}{x_i + t} = e^{u/2} K\!\left(u + \ln\frac{x_i}{x_j}\right),
\end{equation}
converting node ratios $x_i/x_j$ into additive shifts so that one weight set $\{c_\ell\}$ represents every complete interior column as $w_j(t) = h e^{u/2}\sum_\ell c_\ell K(u + \ell h)$. Because $e^{u/2}K(u) = x_j/(x_j + t) = (1 + v(u))/2$, realizing the discrete column target $h G_n(u) = \tfrac{1}{2}h[1 + v(u)]P_n(v(u))$ reduces to approximating $P_n(v(u))K(u) = (1 - v(u)^2)\Phi_n(v(u))K(u)$ on $\mathbb{R}$ by a strictly positive shift sum $\sum_{\ell=-L}^L c_\ell K(u + \ell\rho/L)$ with symmetric (signed) coefficients and singly exponential total absolute coefficient weight (stencil weight) $\Lambda := \max(1, \sum_\ell |c_\ell|)$.

The construction proceeds in two steps designed to control the factorial-weighted coefficients and avoid shrinking-mesh amplification. Lemma~\ref{lem:diff_op} expresses multiplication by $P_n(v)$ as an even differential operator acting on $K$ with singly exponential $m!$-weighted norm, and Proposition~\ref{prop:stencil} converts those derivatives into finite shifts via Lagrange interpolation over a fixed continuous radius $\rho$.

\subsection{Differential representation}
\label{subsec:sm_diff_rep}

For a formal differential polynomial $A(D) = \sum_m a_m D^m \in \mathbb{R}[D]$, define its factorial-weighted norm $\lVert A \rVert_! := \sum_m m! |a_m|$. Tracking these $m!$ weights during the exact conversion from multiplication by $v$ to differentiation $D = d/du$ avoids an additional factorial factor $(4n)! = {\rm exp}(\Theta(n\ln n))$ in the coefficient bound.

\begin{smlemma}[Differential coefficient bound]\label{lem:diff_op}
For every odd integer $n \ge 3$, there exists an even formal polynomial $\mathcal{D}_n(D) = \sum_{m=0}^{4n} b_m D^m \in \mathbb{R}[D]$ ($b_m = 0$ for odd $m$) such that, acting via $D = d/du$,
\begin{equation}\label{eq:sm_diff_op}
\mathcal{D}_n(D)K = P_n(v)K \qquad \text{and} \qquad \sum_{m=0}^{4n} m! |b_m| \le 64n\,3^{8n}.
\end{equation}
\end{smlemma}

\begin{proof}
Differentiating $K(u) = [2\cosh(u/2)]^{-1}$ and $v(u) = \tanh(u/2)$ gives $K' = -vK/2$ and $v' = (1 - v^2)/2$. Applying the product rule to $v^j K$ ($j \ge 1$) yields
\begin{equation}
D(v^j K) = j v^{j-1}\frac{1 - v^2}{2}K - \frac{1}{2}v^{j+1}K = \frac{j}{2}v^{j-1}K - \frac{j + 1}{2}v^{j+1}K,
\end{equation}
so $v^{j+1}K = [j\,v^{j-1}K - 2D(v^j K)]/(j + 1)$. Define formal polynomials $A_j(D) \in \mathbb{R}[D]$ recursively by $A_0(D) := 1$, $A_1(D) := -2D$, and
\begin{equation}\label{eq:sm_Aj_rec}
A_{j+1}(D) := \frac{j A_{j-1}(D) - 2D A_j(D)}{j + 1} \qquad (j \ge 1).
\end{equation}
For illustration, $A_2(D) = \tfrac{1}{2} + 2D^2$ and $A_3(D) = -\tfrac{5}{3}D - \tfrac{4}{3}D^3$. By induction on $j \ge 0$, each $A_j$ satisfies $v^j K = A_j(D)K$, $\deg A_j \le j$, and parity $j \pmod 2$.

For any polynomial $A(D) = \sum_{m=0}^j \tilde{b}_m D^m$ of degree at most $j$, multiplying by $D$ shifts $D^m \mapsto D^{m+1}$ and multiplies each weight $m!$ by $m + 1 \le j + 1$, giving
\begin{equation}
\lVert D A \rVert_! = \sum_{m=0}^{j} (m + 1)!\,|\tilde{b}_m| \le (j + 1)\lVert A \rVert_!.
\end{equation}
In Eq.~\eqref{eq:sm_Aj_rec}, the denominator $j + 1$ compensates for this factor, yielding
\begin{equation}
\lVert A_{j+1} \rVert_! \le \frac{j}{j + 1}\lVert A_{j-1} \rVert_! + \frac{2(j + 1)}{j + 1}\lVert A_j \rVert_! \le \lVert A_{j-1} \rVert_! + 2\lVert A_j \rVert_!.
\end{equation}
Since $\lVert A_0 \rVert_! = 1 \le 3^0$ and $\lVert A_1 \rVert_! = 2 \le 3^1$, induction yields $\lVert A_j \rVert_! \le 3^j$ for all $j \ge 0$. Expanding the even polynomial $P_n(v) = \sum_{j=0}^{4n} \gamma_j v^j$ ($\gamma_j = 0$ for odd $j$) and setting $\mathcal{D}_n(D) := \sum_{j=0}^{4n} \gamma_j A_j(D)$ gives an even formal polynomial satisfying $\mathcal{D}_n(D)K = P_n(v)K$. By the triangle inequality and Lemma~\ref{lem:chebyshev},
\begin{equation}
\lVert \mathcal{D}_n \rVert_! \le \sum_{j=0}^{4n} |\gamma_j|\,\lVert A_j \rVert_! \le 3^{4n}\lVert P_n \rVert_{\mathrm{coef}} \le 3^{4n}\cdot 64n\,3^{4n} = 64n\,3^{8n},
\end{equation}
proving Eq.~\eqref{eq:sm_diff_op}.
\end{proof}

\subsection{Kernel interpolation}
\label{subsec:sm_interp}

To avoid the naive $h^{-4n}$ coefficient amplification that would arise from directly discretizing derivatives of order $O(n)$ on a shrinking mesh as $h = \Theta(n^{-1})$ decreases, we interpolate the kernel over a fixed continuous radius $\rho$ rather than approximating each derivative independently at the mesh scale.

\begin{smproposition}[Positive kernel reconstruction]\label{prop:stencil}
For every odd integer $n \ge 101$, fix the stencil half-width, fixed continuous radius, and positive lift parameter as
\begin{equation}
L := 8n, \qquad \rho := 2^{-16}, \qquad \eta := n^{-10}.
\end{equation}
There exist real (signed) coefficients $c_{-\ell} = c_\ell$ ($|\ell| \le L$, extended by $c_\ell := 0$ for $|\ell| > L$) with stencil weight $\Lambda := \max(1, \sum_{\ell=-L}^L |c_\ell|) \le 2e^{100n}$ such that the reconstructed function is strictly positive on $\mathbb{R}$ and obeys, for every $u \in \mathbb{R}$,
\begin{equation}\label{eq:sm_stencil}
P_n(v(u))K(u) < \sum_{\ell=-L}^{L} c_\ell K(u + \ell\rho/L) \le \big[P_n(v(u)) + 2\eta\big]K(u).
\end{equation}
\end{smproposition}

\begin{proof}
\emph{Step 1 (Interpolation weights).}
Let $\phi_j(\tau)$ ($-L \le j \le L$) be the Lagrange cardinal polynomial for node $j/L$ on the symmetric grid $\{i/L : -L \le i \le L\}$~\cite{Fornberg1988},
\begin{equation}
\phi_j(\tau) := \prod_{\substack{i=-L\\ i\ne j}}^{L} \frac{\tau - i/L}{j/L - i/L}.
\end{equation}
Using the coefficients $b_m$ from Lemma~\ref{lem:diff_op}, define the raw weights
\begin{equation}
c_j^{(0)} := \sum_{m=0}^{4n} b_m \rho^{-m}\phi_j^{(m)}(0) \qquad (-L \le j \le L).
\end{equation}

\emph{Step 2 (Exact reproduction).}
For any polynomial $f$ of degree at most $2L$, Lagrange interpolation gives $f(\rho\tau) = \sum_{j=-L}^L f(j\rho/L)\phi_j(\tau)$. Differentiating $m$ times at $\tau = 0$, multiplying by $b_m \rho^{-m}$, and summing over $0 \le m \le 4n$ yields
\begin{equation}\label{eq:sm_poly_repro}
\sum_{j=-L}^{L} c_j^{(0)} f(j\rho/L) = \sum_{m=0}^{4n} b_m f^{(m)}(0).
\end{equation}
Grid symmetry implies $\phi_{-j}(\tau) = \phi_j(-\tau)$, hence $\phi_{-j}^{(m)}(0) = (-1)^m \phi_j^{(m)}(0)$. Since $b_m = 0$ for odd $m$, it follows that $c_{-j}^{(0)} = c_j^{(0)}$, guaranteeing $W = W^\top$ in Sec.~\ref{sec:sm_finite}.

\emph{Step 3 (Weight bound).}
Each linear factor $(\tau - i/L)$ has coefficient norm $1 + |i|/L \le 2$, so the numerator of $\phi_j(\tau)$ has coefficient norm at most $2^{2L}$. For the denominator,
\begin{equation}
\prod_{\substack{i=-L\\ i\ne j}}^{L} \frac{|j - i|}{L} = \frac{(L + j)!(L - j)!}{L^{2L}} \ge \frac{(L!)^2}{L^{2L}} \ge e^{-2L},
\end{equation}
where the first inequality uses $(L + |j|)!(L - |j|)!/(L!)^2 = \prod_{i=1}^{|j|} (L + i)/(L - i + 1) \ge 1$ and the second uses $\ln(L!) \ge \int_1^L \ln\tau\,d\tau > L\ln L - L$. Thus $\lVert \phi_j \rVert_{\mathrm{coef}} \le (2e)^{2L}$, so $|\phi_j^{(m)}(0)| \le m!(2e)^{2L}$ for $0 \le m \le 2L$. Since $0 < \rho < 1$ and $m \le 4n$, we have $\rho^{-m} \le \rho^{-4n}$ (singly exponential in $n$ because $\rho$ is fixed). Combining with Lemma~\ref{lem:diff_op} (using $2^{2L}\rho^{-4n} = 2^{80n}$) yields
\begin{equation}\label{eq:sm_c0_norm}
\sum_{j=-L}^{L} |c_j^{(0)}| \le (2L + 1)(2e)^{2L}\rho^{-4n}\sum_{m=0}^{4n} m!|b_m| \le (16n + 1)64n\,e^{16n} 2^{80n} 3^{8n} \le e^{100n} \qquad (n \ge 101).
\end{equation}
Indeed, at $n = 101$, $\ln[(16n + 1)64n] < 17 < n$ with derivative below $1$, and $16 + 80\ln 2 + 8\ln 3 < 81$, so the total logarithm is below $82n < 100n$.

\emph{Step 4 (Analytic remainder).}
Fix any $u \in \mathbb{R}$. The poles of $\zeta \mapsto K(u + \zeta) = [2\cosh((u + \zeta)/2)]^{-1}$ lie at $\zeta \in -u + \mathrm{i}\pi(2\mathbb{Z} + 1)$, at distance at least $\pi$ from $0$, so $K(u + \zeta)$ is holomorphic on a neighborhood of $|\zeta| \le 1$. Setting $u_1 := (u + \operatorname{Re}\zeta)/2$ and $u_2 := (\operatorname{Im}\zeta)/2 \in [-1/2, 1/2]$, we have $\cosh u_1 \ge e^{-1/2}\cosh(u/2)$ and
\begin{equation}
|\cosh(u_1 + \mathrm{i} u_2)| = \sqrt{\cosh^2 u_1\cos^2 u_2 + \sinh^2 u_1\sin^2 u_2} \ge \cos(1/2)e^{-1/2}\cosh(u/2) > \frac{1}{2}\cosh(u/2),
\end{equation}
since $\cos(1/2)e^{-1/2} > 0.53 > 1/2$. Hence $|K(u + \zeta)| \le 2K(u)$ on $|\zeta| \le 1$, and Cauchy's estimate gives $|K^{(m)}(u)/m!| \le 2K(u)$ for every $m \ge 0$. Splitting $K(u + \zeta) = \mathcal{T}_{2L,u}(\zeta) + \mathcal{R}_{2L,u}(\zeta)$ into its degree-$2L$ Taylor polynomial and remainder yields, on $|\zeta| \le \rho$,
\begin{equation}
|\mathcal{R}_{2L,u}(\zeta)| \le 2K(u)\sum_{m=2L+1}^{\infty} \rho^m = \frac{2\rho^{2L+1}}{1 - \rho}K(u).
\end{equation}
Since $2L = 16n > 4n$, Eq.~\eqref{eq:sm_poly_repro} and Lemma~\ref{lem:diff_op} give $\sum_{j=-L}^L c_j^{(0)} \mathcal{T}_{2L,u}(j\rho/L) = \mathcal{D}_n(D)K(u) = P_n(v(u))K(u)$. Using Eq.~\eqref{eq:sm_c0_norm}, $2\rho/(1 - \rho) < 1$, $100 - 256\ln 2 < -77$, and $10\ln n < 70n$ for $n \ge 101$,
\begin{equation}
\left|\sum_{\ell=-L}^{L} c_\ell^{(0)} K(u + \ell\rho/L) - P_n(v(u))K(u)\right| \le K(u)\frac{2e^{100n}\rho^{16n+1}}{1 - \rho} < e^{-70n}K(u) < \eta K(u).
\end{equation}

\emph{Step 5 (Positivity).}
Setting $c_0 := c_0^{(0)} + \eta$ and $c_\ell := c_\ell^{(0)}$ ($\ell \ne 0$) adds $\eta K(u)$ everywhere, placing the reconstruction error in $(0, 2\eta K(u)]$ while preserving $c_{-\ell} = c_\ell$ and $\Lambda \le e^{100n} + n^{-10} \le 2e^{100n}$. Since $P_n(v(u)) \ge 0$ and $K(u) > 0$, this yields Eq.~\eqref{eq:sm_stencil}, establishing strict positivity on $\mathbb{R}$ with kernel-relative error control (although the individual coefficients $\{c_\ell\}$ are signed).
\end{proof}

After Cauchy rescaling by $h e^{u/2}$, the positive lift contributes an error bounded by $2\eta h e^{u/2} K(u) = 2\eta h e^u/(1 + e^u)$, which does not decay as $u \to +\infty$. Its accumulated contribution is therefore controlled on the finite logarithmic window of length $O(n)$ in Sec.~\ref{sec:sm_finite} rather than summed on an infinite grid.

\section{Finite Matrix Construction}
\label{sec:sm_finite}

Proposition~\ref{prop:stencil} achieves strict positivity on $\mathbb{R}$, whereas a finite-dimensional protocol requires a finite coordinate grid. Three tasks must be balanced simultaneously, namely (i) keeping discretization error far below the $\Theta(n^{-2})$ endpoint excess, (ii) truncating the grid to polynomially many nodes ($O(n^2)$) with $O(n^3)$ nonzero entries without destroying the singly exponential weight bound, and (iii) repairing truncated boundary columns while maintaining strict positivity across all columns (including $s = 1$) down to $z = 0$. Below, Lemma~\ref{lem:analytic_quad} establishes exponentially small quadrature error for the decaying targets at a suitably chosen uniform spacing $h = \Theta(n^{-1})$, Theorem~\ref{thm:finite_M} combines an $O(n)$ truncation window with independent diagonal boundary repairs and cutoff/margin $a = n^{-4}$, and Sec.~\ref{subsec:sm_opt_weight} determines the optimal asymptotic weight scaling of low-bias admissible matrices and TIPGs.

\subsection{Analytic quadrature}
\label{subsec:sm_quad}

\begin{smlemma}[Analytic quadrature~\cite{TrefethenWeideman2014}]\label{lem:analytic_quad}
Let $F$ be holomorphic on an open neighborhood of the closed strip $|\operatorname{Im}\zeta| \le 1$, and suppose $|F(\zeta)| \le C_F e^{-|\operatorname{Re}\zeta|}$ throughout that strip for a constant $C_F > 0$. Then for every step size $h > 0$ and every real shift $u_0 \in \mathbb{R}$ (cf.\ Ref.~\cite[Theorem~5.1]{TrefethenWeideman2014}),
\begin{equation}\label{eq:sm_trap_bound}
\left|h\sum_{j\in\mathbb{Z}} F(jh - u_0) - \int_{\mathbb{R}} F(u)\,du\right| \le \frac{4 C_F}{e^{2\pi/h} - 1}.
\end{equation}
\end{smlemma}

\begin{proof}
Define the Fourier transform $\hat{F}(\omega) := \int_{\mathbb{R}} F(u)e^{-\mathrm{i}\omega u}\,du$ ($\omega \in \mathbb{R}$). For $\omega > 0$, apply Cauchy's integral theorem to $F(\zeta)e^{-\mathrm{i}\omega\zeta}$ on the rectangle with vertices $\pm R$ and $\pm R - \mathrm{i}$. On the vertical sides $\zeta = \pm R + \mathrm{i}y$ ($y \in [-1, 0]$), $|F(\zeta)e^{-\mathrm{i}\omega\zeta}| \le C_F e^{-R}$, so both vertical integrals vanish as $R \to \infty$. Shifting to $\operatorname{Im}\zeta = -1$ gives
\begin{equation}
|\hat{F}(\omega)| = \left|\int_{\mathbb{R}} F(u - \mathrm{i})e^{-\omega}e^{-\mathrm{i}\omega u}\,du\right| \le e^{-\omega}\int_{\mathbb{R}} C_F e^{-|u|}\,du = 2C_F e^{-\omega}.
\end{equation}
Shifting upward to $\operatorname{Im}\zeta = +1$ for $\omega < 0$ (and noting $|\hat{F}(0)| \le 2C_F$) yields $|\hat{F}(\omega)| \le 2C_F e^{-|\omega|}$ for all $\omega \in \mathbb{R}$.

Define the $h$-periodic function $P_h(x) := \sum_{j\in\mathbb{Z}} F(x + jh)$. By the exponential bound $|F(u)| \le C_F e^{-|u|}$, $P_h$ is continuous and integrable on $[0, h]$, and Fubini's theorem gives its $k$th Fourier coefficient as
\begin{equation}
\frac{1}{h}\int_{0}^{h} P_h(x) e^{-2\pi\mathrm{i} k x/h}\,dx = \frac{1}{h}\sum_{j\in\mathbb{Z}} \int_{jh}^{(j+1)h} F(u) e^{-2\pi\mathrm{i} k u/h}\,du = \frac{1}{h}\hat{F}(2\pi k/h).
\end{equation}
Because $|\hat{F}(2\pi k/h)| \le 2C_F e^{-2\pi |k|/h}$ decays exponentially in $|k|$, the Fourier series converges uniformly, and uniqueness of Fourier coefficients identifies its sum with $P_h(x)$. Evaluating at $x = -u_0$ and multiplying by $h$ yields the Poisson summation identity
\begin{equation}
h\sum_{j\in\mathbb{Z}} F(jh - u_0) = \sum_{k\in\mathbb{Z}} e^{-2\pi\mathrm{i} k u_0/h}\hat{F}(2\pi k/h).
\end{equation}
Subtracting the $k = 0$ term $\hat{F}(0) = \int_{\mathbb{R}} F(u)\,du$ and summing over $k \ne 0$ gives
\begin{equation}
\left|h\sum_{j\in\mathbb{Z}} F(jh - u_0) - \int_{\mathbb{R}} F(u)\,du\right| \le 4C_F\sum_{k=1}^{\infty} e^{-2\pi k/h} = \frac{4C_F}{e^{2\pi/h} - 1},
\end{equation}
proving Eq.~\eqref{eq:sm_trap_bound}.
\end{proof}

\subsection{Grid and boundary corrections}
\label{subsec:sm_grid_repair}

\begin{figure}[t]
\centering
\includegraphics[width=0.88\textwidth]{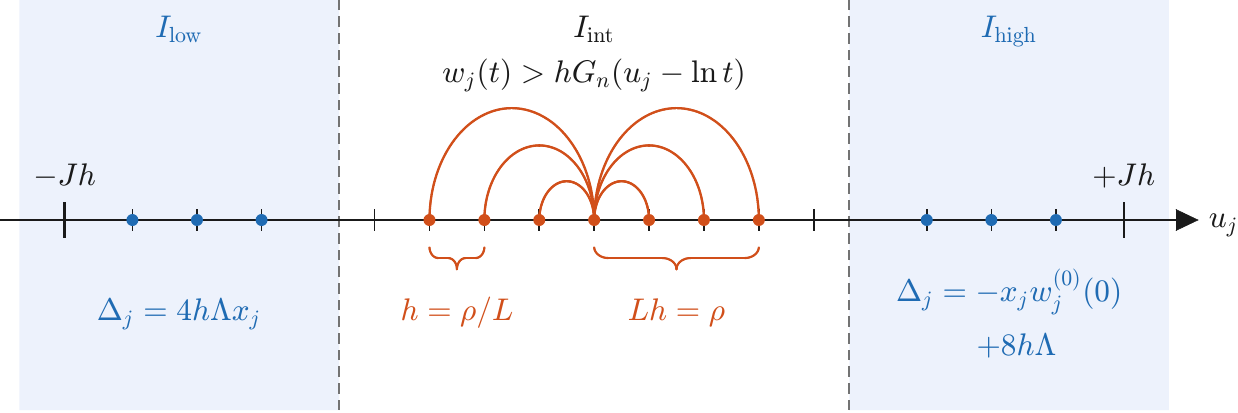}
\caption{Single-scale logarithmic mesh $u_j = jh \in [-Jh, Jh]$ ($h = \rho/L$, $|I| = O(n^2)$; tick density schematic) used in Theorem~\ref{thm:finite_M}. Representative red arcs indicate selected symmetric stencil couplings within the fixed logarithmic radius $Lh = \rho$ covering $2L + 1 = O(n)$ neighbors per interior node $j \in I_{\mathrm{int}}$, obeying $w_j(t) > h G_n(u_j - \ln t)$; truncated outer bands $I_{\mathrm{low}}$ and $I_{\mathrm{high}}$ receive distinct diagonal repairs $\Delta_j$ ($\Delta W_{jj} = \Delta_j$), where $w_j^{(0)}$ denotes the raw column transform prior to repair.}
\label{fig:sm_grid}
\end{figure}

\begin{smtheorem}[Finite admissible matrices]\label{thm:finite_M}
For every odd integer $n \ge 101$, there exists a finite admissible matrix $M_n$ on a coordinate set $S_n \subset (n^{-4}, 1]$ of cardinality $|S_n| = O(n^2)$ satisfying the following three main properties.
\begin{enumerate}
\item[(i)] \emph{Strict resolvent positivity.} Every column obeys
\begin{equation}\label{eq:sm_strict_res}
\sum_{r \in S_n} \frac{(M_n)_{rs}}{r + z} > 0 \qquad \text{for all } s \in S_n \text{ and } z \ge 0.
\end{equation}
\item[(ii)] \emph{Bias accuracy and uniform bounds.} The first moment obeys
\begin{equation}\label{eq:sm_bias_bounds}
\left|\kappa(M_n) - \frac{1}{2} - \frac{\nu_n}{2}\right| \le \frac{2}{n^4}, \qquad 0 < \kappa(M_n) - \frac{1}{2} < \frac{45}{n^2},
\end{equation}
with the refined finite-grid expansion $\kappa(M_n) - 1/2 - \nu_n/2 = n^{-4} + O(n^{-6})$ relative to the exact continuum threshold $1/2 + \nu_n/2$, so that $\kappa(M_n) - 1/2 = 3/(8n^2) + o(n^{-2})$ as odd $n \to \infty$.
\item[(iii)] \emph{Singly exponential weight and bounded TIPG coordinates.} The entrywise weight obeys $\lVert M_n \rVert_1 \le e^{102n}$, and for every $\alpha \in (\kappa(M_n), 1)$, the completed symmetric TIPG from Proposition~\ref{prop:axis} satisfies $H(0,0) = V(0,0) = 0$ with all nonzero coordinates in $[1/2, n^4]$.
\end{enumerate}
In addition, $M_n$ has sparsity $\operatorname{nnz}(M_n) = O(n^3)$, and its normalized ordinary column transforms $\hat{w}_j(t) := w_j(t)/\sum_{i\in I} w_i(t)$ via Theorem~\ref{thm:cauchy_encoding} (with $a = n^{-4}$, omitting the distinguished atom $s_* = 1$) satisfy the uniform second-moment concentration
\begin{equation}
\mathbb{E}_{\hat{w}(t)}\!\left[v_j(t)^2\right] = \nu_n + O(n^{-9}) = \Theta(n^{-2}) \qquad \text{uniformly for } t \in [n^{-4}, 1].
\end{equation}
\end{smtheorem}

\begin{proof}
\emph{Step 1 (Single-scale logarithmic mesh).}
Retain the even weights $\{c_\ell\}_{|\ell|\le L}$ from Proposition~\ref{prop:stencil} ($L = 8n$, $\rho = 2^{-16}$, $\eta = n^{-10}$, $1 \le \Lambda \le 2e^{100n}$) and fix
\begin{equation}
h := \frac{\rho}{L} = 2^{-19}n^{-1}, \qquad a := n^{-4}, \qquad U := \ln\!\left(\frac{\Lambda n^{12}}{a}\right) = \ln(\Lambda n^{16}), \qquad J := \lceil U/h \rceil.
\end{equation}
Because $\ln\Lambda = O(n)$, we have $U = O(n)$, $J = O(n^2)$, and $|S_n| = 2J + 2 = O(n^2)$, where we set $u_j := jh$ for all $j \in \mathbb{Z}$, retain the finite index set $I := \{-J, \dots, J\}$, define $x_j := e^{u_j}$ ($j \in I$), and set
\begin{equation}
S_n := \{1\} \cup \left\{\frac{x_j + a}{1 + x_j} : j \in I\right\} \subset (a, 1].
\end{equation}
Explicitly, for all $n \ge 101$,
\begin{equation}
16\ln n \le U \le 100n + \ln 2 + 16\ln n \le 117n, \qquad U \le Jh < U + h, \qquad (2J + 1)h < 2U + 3h \le 235n.
\end{equation}
Define the raw symmetric banded matrix $W^{(0)} \in \mathbb{R}^{I\times I}$ by
\begin{equation}
W_{ij}^{(0)} := \begin{cases}
h\sqrt{x_i x_j}\,c_{i-j}, & |i - j| \le L, \\
0, & \text{otherwise}.
\end{cases}
\end{equation}
Evenness $c_{-\ell} = c_\ell$ guarantees $W^{(0)} = (W^{(0)})^\top$ with $\operatorname{nnz}(W^{(0)}) \le (2L + 1)|I| = O(n^3)$. Every coupled pair obeys $|i - j|h \le Lh = \rho = 2^{-16}$, so $1/2 \le e^{-\rho} \le x_i/x_j \le e^\rho \le 2$. Since $U \ge 16\ln 101 > 73 > \rho$, we have $J > L$, partitioning $I$ into
\begin{equation}
I_{\mathrm{low}} := \{-J, \dots, -J + L - 1\}, \qquad I_{\mathrm{int}} := \{-J + L, \dots, J - L\}, \qquad I_{\mathrm{high}} := \{J - L + 1, \dots, J\},
\end{equation}
with $0 \in I_{\mathrm{int}}$. Set $I_{\mathrm{edge}} := I_{\mathrm{low}} \cup I_{\mathrm{high}}$ and $w_j^{(0)}(t) := \sum_{i\in I} W_{ij}^{(0)}/(x_i + t)$ for $t \ge 0$.

\emph{Step 2 (Interior positivity).}
For $j \in I_{\mathrm{int}}$, all $2L + 1$ shifted indices $i = j + \ell$ ($|\ell| \le L$) lie in $I$. Setting $\Delta_j := 0$ on $I_{\mathrm{int}}$ so that $w_j(t) = w_j^{(0)}(t)$, letting $u := u_j - \ln t = \ln(x_j/t)$ for $t > 0$, and multiplying Eq.~\eqref{eq:sm_stencil} by $h e^{u/2}$ gives
\begin{equation}\label{eq:sm_int_pos}
0 < w_j(t) - h G_n(u_j - \ln t) \le 2\eta h\frac{x_j}{x_j + t} \qquad (j \in I_{\mathrm{int}},\; t > 0).
\end{equation}

\emph{Step 3 (Boundary repairs).}
As illustrated in Fig.~\ref{fig:sm_grid}, symmetric truncation keeps $W^{(0)} = (W^{(0)})^\top$ and therefore preserves the antisymmetric balance $M + M^\top = 2E$ identically, but omitting outer couplings can make the boundary column responses $w_j^{(0)}(t)$ negative on $I_{\mathrm{edge}}$. By Theorem~\ref{thm:cauchy_encoding}(iii), setting $W := W^{(0)} + \operatorname{diag}(\Delta_j : j \in I)$ preserves symmetry and every ordinary-block entry $M_{ij}$ while shifting $w_j(t) = w_j^{(0)}(t) + \Delta_j/(x_j + t)$. Choose
\begin{equation}\label{eq:sm_diag_repair}
\Delta_j := \begin{cases}
4h\Lambda x_j, & j \in I_{\mathrm{low}}, \\
0, & j \in I_{\mathrm{int}}, \\
-x_j w_j^{(0)}(0) + 8h\Lambda, & j \in I_{\mathrm{high}},
\end{cases}
\end{equation}
where $w_j^{(0)}(0)$ is the auxiliary evaluation at $t = 0$ (distinct from the validity endpoint $z = 0$, which corresponds to $t = a$).
On $I_{\mathrm{low}}$ and $t \in [a, 1]$, any coupled index $i$ has $r := x_i/x_j \in [1/2, 2]$, so
\begin{equation}
\frac{\sqrt{x_i x_j}/(x_i + t)}{x_j/(x_j + t)} = \sqrt{r}\,\frac{x_j + t}{r x_j + t} \le \max\!\left(\sqrt{r},\, \frac{1}{\sqrt{r}}\right) \le \sqrt{2} < 2.
\end{equation}
Hence $|w_j^{(0)}(t)| \le 2h\Lambda x_j/(x_j + t)$, and adding $\Delta_j/(x_j + t)$ yields
\begin{equation}
0 < \frac{2h\Lambda x_j}{x_j + t} \le w_j(t) \le \frac{6h\Lambda x_j}{x_j + t} \le \frac{6h\Lambda x_j}{a} \qquad (j \in I_{\mathrm{low}},\; t \in [a, 1]).
\end{equation}
On $I_{\mathrm{high}}$ and $t \in [a, 1]$, because $x_j/(x_j + t) \to 1$ does not decay, we first cancel the non-decaying part via the auxiliary $t = 0$ response, obtaining
\begin{equation}
w_j^{(0)}(t) - \frac{x_j w_j^{(0)}(0)}{x_j + t} = \sum_{i\in I} W_{ij}^{(0)}\frac{t(x_i - x_j)}{x_i(x_i + t)(x_j + t)}.
\end{equation}
In each nonzero term, $|W_{ij}^{(0)}| = h\sqrt{x_i x_j}|c_{i-j}|$, $t \le 1$, $\sqrt{x_j/x_i} < 2$, and $|x_i - x_j|/(x_i + t) \le |1 - x_j/x_i| \le 1 < 2$, so the canceled transform has magnitude at most $4h\Lambda/(x_j + t)$. Adding the positive correction $8h\Lambda/(x_j + t)$ yields
\begin{equation}
0 < \frac{4h\Lambda}{x_j + t} \le w_j(t) \le \frac{12h\Lambda}{x_j + t} \le \frac{12h\Lambda}{x_j} \qquad (j \in I_{\mathrm{high}},\; t \in [a, 1]).
\end{equation}
Thus $w_j(t) > 0$ for all $j \in I$ and $t \in [a, 1]$. Using $x_j \le e^{-U + \rho}$ on $I_{\mathrm{low}}$, $x_j \ge e^{U - \rho}$ on $I_{\mathrm{high}}$, $Lh = \rho$, $e^\rho < 2$, and $a < 1$, the combined boundary contribution obeys
\begin{equation}\label{eq:sm_edge_mass}
E_{\mathrm{edge}}(t) := \sum_{j\in I_{\mathrm{edge}}} w_j(t) \le L\left(\frac{6h\Lambda e^{-U+\rho}}{a} + 12h\Lambda e^{-U+\rho}\right) \le \frac{36\rho\Lambda e^{-U}}{a} = 36\rho n^{-12} \le 36n^{-12}.
\end{equation}

\emph{Step 4 (Error decomposition and strict admissibility).}
By Eq.~\eqref{eq:sm_strip_bound} and Lemma~\ref{lem:analytic_quad} (with $C_F = 128n\,3^{4n}$ and $2\pi/h = 2\pi\cdot 2^{19}n > 3.29\times 10^6 n$), every decaying target $F \in \{G_n, \hat{G}_n, G_{n,2}\}$ and real shift $u_0$ satisfy
\begin{equation}\label{eq:sm_quad_err}
\left|h\sum_{j\in\mathbb{Z}} F(u_j - u_0) - \int_{\mathbb{R}} F(u)\,du\right| \le \frac{512n\,3^{4n}}{e^{2\pi/h} - 1} < n^{-9} \qquad (n \ge 101).
\end{equation}
Pair each integrand $F$ with its multiplier $m_j(t) \in [0, 1]$ obeying $F(u_j - \ln t) = m_j(t) G_n(u_j - \ln t)$, taking $m_j = 1$ for $G_n$ ($t \in [a, 1]$), $m_j = (1 + x_j)^{-1}$ for $\hat{G}_n$ ($t = 1$), and $m_j = v_j(t)^2$ for $G_{n,2}$ ($t \in [a, 1]$). Splitting $I = I_{\mathrm{int}} \sqcup I_{\mathrm{edge}}$ and using $F(u_j - \ln t) = m_j(t)G_n(u_j - \ln t)$, the discrepancy $\mathcal{R}_F(t) := \sum_{j\in I} m_j(t)w_j(t) - \int_{\mathbb{R}} F(u)\,du$ satisfies the exact identity
\begin{equation}\label{eq:sm_unified_err}
\mathcal{R}_F(t) = \mathcal{R}_{\mathrm{quad}} - \mathcal{R}_{\mathrm{tail}} + \mathcal{R}_{\mathrm{rec}} + \mathcal{R}_{\mathrm{edge}},
\end{equation}
where the four error components are defined by
\begin{equation}\label{eq:sm_err_defs}
\begin{aligned}
\mathcal{R}_{\mathrm{quad}} &:= h\sum_{j\in\mathbb{Z}} F(u_j - \ln t) - \int_{\mathbb{R}} F(u)\,du, &
\mathcal{R}_{\mathrm{tail}} &:= h\sum_{j\in\mathbb{Z}\setminus I_{\mathrm{int}}} F(u_j - \ln t), \\[2pt]
\mathcal{R}_{\mathrm{rec}} &:= \sum_{j\in I_{\mathrm{int}}} m_j(t)\big[w_j(t) - h G_n(u_j - \ln t)\big], &
\mathcal{R}_{\mathrm{edge}} &:= \sum_{j\in I_{\mathrm{edge}}} m_j(t)w_j(t).
\end{aligned}
\end{equation}
Here $|\mathcal{R}_{\mathrm{quad}}| < n^{-9}$ by Eq.~\eqref{eq:sm_quad_err}, $0 \le \mathcal{R}_{\mathrm{rec}} \le 2\eta(2J + 1)h \le 470n^{-9}$ by Eq.~\eqref{eq:sm_int_pos} and $m_j(t) \le 1$, and $0 \le \mathcal{R}_{\mathrm{edge}} \le E_{\mathrm{edge}}(t) \le 36n^{-12}$ by Eq.~\eqref{eq:sm_edge_mass}. For $\mathcal{R}_{\mathrm{tail}}$, every $j \in \mathbb{Z}\setminus I_{\mathrm{int}}$ obeys $|u_j - \ln t| \ge U - \rho - \ln(1/a) = \ln(\Lambda n^{12}) - \rho > 0$ on $t \in [a, 1]$, so $h/(1 - e^{-h}) \le 2$ and Eq.~\eqref{eq:sm_exp_env} give
\begin{equation}
0 \le \mathcal{R}_{\mathrm{tail}} \le 2\cdot 128n\cdot h\sum_{m=0}^{\infty} e^{-(U - \rho - \ln(1/a) + mh)} \le \frac{512n e^\rho e^{-U}}{a} \le \frac{1024n e^{-U}}{a} \le 1024n^{-11}.
\end{equation}

\begin{center}
\setlength{\tabcolsep}{16pt}
\renewcommand{\arraystretch}{1.25}
\begin{tabular}{lll}
\hline\hline
Term & Source & Uniform bound ($n \ge 101$) \\
\hline
$\mathcal{R}_{\mathrm{quad}}$ & Infinite-grid analytic quadrature & $n^{-9}$ \\
$\mathcal{R}_{\mathrm{tail}}$ & Omitted target-grid tails & $1024n^{-11}$ \\
$\mathcal{R}_{\mathrm{rec}}$ & Interior positivity-lift excess & $470n^{-9}$ \\
$\mathcal{R}_{\mathrm{edge}}$ & Repaired boundary columns & $36n^{-12}$ \\
\hline\hline
\end{tabular}
\end{center}

Summing these bounds yields the uniform ceiling
\begin{equation}
\mathcal{E}_n := 471n^{-9} + 1024n^{-11} + 36n^{-12} = O(n^{-9}) < n^{-4} = a \qquad (n \ge 101).
\end{equation}
Indeed, $\mathcal{E}_n/a = 471n^{-5} + 1024n^{-7} + 36n^{-8}$ decreases strictly with $n$ and is below $10^{-7}$ at $n = 101$, so $\mathcal{E}_n < a$ for all $n \ge 101$. Applying Eqs.~\eqref{eq:sm_unified_err} and~\eqref{eq:sm_cont_ints} to $G_n$, $\hat{G}_n$, and $G_{n,2}$ gives
\begin{equation}
\left|\sum_{j\in I} w_j(t) - 1\right| \le \mathcal{E}_n, \qquad
\left|\sum_{j\in I} \frac{w_j(1)}{1 + x_j} - \frac{1 - \nu_n}{2}\right| \le \mathcal{E}_n, \qquad
\left|\sum_{j\in I} v_j(t)^2 w_j(t) - \nu_n\right| \le \mathcal{E}_n.
\end{equation}
Writing $Z(t) := \sum_{j\in I} w_j(t)$ ($|Z(t) - 1| \le \mathcal{E}_n$) gives the uniform second-moment property on $t \in [a, 1]$,
\begin{equation}
\left|\mathbb{E}_{\hat{w}(t)}\!\left[v_j(t)^2\right] - \nu_n\right| = \left|\frac{\sum_{j\in I} v_j(t)^2 w_j(t) - \nu_n Z(t)}{Z(t)}\right| \le \frac{(1 + \nu_n)\mathcal{E}_n}{1 - \mathcal{E}_n} = O(n^{-9}).
\end{equation}
Setting $\theta := (1 + a)^{-1}$ in Theorem~\ref{thm:cauchy_encoding}, the distinguished column obeys
\begin{equation}
1 - \theta\sum_{j\in I} w_j(t) \ge 1 - \frac{1 + \mathcal{E}_n}{1 + a} = \frac{a - \mathcal{E}_n}{1 + a} > 0 \qquad (t \in [a, 1]).
\end{equation}
Since $z \ge 0$ maps via $t = (a + z)/(1 + z)$ into $[a, 1)$, Theorem~\ref{thm:cauchy_encoding}(i) establishes Eq.~\eqref{eq:sm_strict_res}, proving part~(i).

\emph{Step 5 (Bias accuracy, weight bound, sparsity, and TIPG coordinates).}
Evaluating Eq.~\eqref{eq:sm_strict_res} at $z = 0$ and substituting into Eqs.~\eqref{eq:sm_recip_id} and~\eqref{eq:sm_bias_decomp} yields $\kappa(M_n) - 1/2 \ge \tfrac{1}{4}\sum_{r,s\in S_n} (M_n)_{rs}/r > 0$. Defining $e_n^{\mathrm{bias}} := \sum_{j\in I} w_j(1)/(1 + x_j) - (1 - \nu_n)/2$ ($|e_n^{\mathrm{bias}}| \le \mathcal{E}_n < a$) and substituting $\theta = (1 + a)^{-1}$ into Eq.~\eqref{eq:sm_kappa} gives
\begin{equation}\label{eq:sm_exact_kappa_diff}
\kappa(M_n) - \frac{1}{2} - \frac{\nu_n}{2} = \frac{a(1 - \nu_n) - (1 - a)e_n^{\mathrm{bias}}}{1 + a},
\end{equation}
whence $|\kappa(M_n) - 1/2 - \nu_n/2| \le a + \mathcal{E}_n \le 2a = 2n^{-4}$. More precisely, subtracting $a = n^{-4}$ from Eq.~\eqref{eq:sm_exact_kappa_diff} yields $[-a\nu_n - a^2 - (1 - a)e_n^{\mathrm{bias}}]/(1 + a) = O(n^{-6})$ using $\nu_n = O(n^{-2})$ and $e_n^{\mathrm{bias}} = O(n^{-9})$, so $\kappa(M_n) - 1/2 - \nu_n/2 = n^{-4} + O(n^{-6})$ relative to the exact continuum threshold $1/2 + \nu_n/2$ (Theorem~\ref{thm:asymp_const} determines only the leading $3/(4n^2)$ term of $\nu_n$, so no comparison with the subleading continuum-profile remainder is needed). Combining with Lemma~\ref{lem:chebyshev} and Theorem~\ref{thm:asymp_const} yields $0 < \kappa(M_n) - 1/2 \le \tfrac{128}{3n^2} + \tfrac{2}{n^4} < \tfrac{45}{n^2}$ for $n \ge 101$ and $\kappa(M_n) - 1/2 = 3/(8n^2) + o(n^{-2})$, proving part~(ii).

For the entrywise $\ell_1$ norm, stencil coupling gives $\sqrt{x_i/x_j} \le 2$ and $\sqrt{x_j/x_i} \le 2$, so $\sum_{i\in I} |W_{ij}^{(0)}| \le 2h\Lambda x_j$ and $|w_j^{(0)}(0)| \le 2h\Lambda$. Adding $\Delta_j$ from Eq.~\eqref{eq:sm_diag_repair} yields $\sum_{i\in I} |W_{ij}| \le 8h\Lambda(1 + x_j)$ across all three bands, so $|M_{*j}| = |M_{j*}| \le 8h\Lambda$ ($\theta < 1$). For coupled off-diagonal pairs ($i \ne j$), $1/2 \le x_i/x_j \le 2$ implies $\sqrt{x_i x_j} \le 2x_j$, $|x_j - x_i| \le x_j$, and $1 + x_i \ge (1 + x_j)/2$, whence
\begin{equation}
\sum_{i\ne j} |M_{ij}| \le \sum_{i\ne j} \frac{|W_{ij}^{(0)}|\,|x_j - x_i|}{(1 + x_i)(1 + x_j)} \le \sum_{i\ne j} \frac{2h|c_{i-j}| x_j^2}{\frac{1}{2}(1 + x_j)^2} \le 4h\Lambda.
\end{equation}
Summing over $j \in I$ together with $M_{**} = 1$ gives
\begin{equation}\label{eq:sm_Mn_norm}
\lVert M_n \rVert_1 \le 1 + 20(2J + 1)h\Lambda \le 1 + 4700n\Lambda \le 1 + 9400n\,e^{100n} \le 9401n\,e^{100n} < e^{102n} \qquad (n \ge 101),
\end{equation}
since $f(n) := 2n - \ln(9401n)$ is strictly increasing for $n \ge 101$ with $f(101) > 188 > 0$. The finite construction and boundary corrections therefore preserve the singly exponential order of the reconstruction weight. Moreover, $\operatorname{nnz}(M_n) \le \operatorname{nnz}(W^{(0)}) + 2|I| + 1 = O(n^3)$, and for any $\alpha \in (\kappa(M_n), 1)$, Proposition~\ref{prop:axis} confines all nonzero TIPG coordinates to $\{1\} \cup \{\alpha/s : s \in S_n\} \subset [1/2, n^4]$, proving part~(iii).
\end{proof}

Thus the discretization and positivity corrections preserve the leading inverse-square endpoint scaling, while the strict matrix inequalities in Eq.~\eqref{eq:sm_strict_res} ensure strict line validity of the completed symmetric TIPG once $\alpha$ is chosen strictly above $\kappa(M_n)$, as verified in Sec.~\ref{subsec:sm_res_bounds}. Note that the explicit parameters in Theorem~\ref{thm:finite_M} are chosen conservatively to simplify asymptotic estimates rather than to minimize finite-parameter constants (for instance, at $n = 101$ the lower bound $U \ge 16\ln n$ and $h = 2^{-19}n^{-1}$ already give $2J + 1 > 7.8\times 10^9$ ordinary grid nodes).

\subsection{Optimal weight scaling}
\label{subsec:sm_opt_weight}

Combining Proposition~\ref{prop:axis}, Miller's TIPG weight lower bound~\cite{Miller2020}, and Theorem~\ref{thm:finite_M} determines the optimal asymptotic weight scaling of finite admissible matrices and TIPGs.

\begin{smcorollary}[Optimal weight scaling]\label{cor:matrix_weight}
For every $\epsilon > 0$, define
\begin{equation}
\begin{aligned}
\mathcal{L}(\epsilon) &:= \inf\left\{\lVert M \rVert_1 : M \in \mathbb{R}^{S\times S}\text{ admissible on finite } S \subset (0,\infty)\text{ with } 1\in S,\; \kappa(M) \le \tfrac{1}{2} + \epsilon\right\}, \\
\mathcal{T}(\epsilon) &:= \inf\left\{\lVert H \rVert_1 + \lVert V \rVert_1 : (H,V)\text{ valid TIPG},\; H + V = p_{1/2+\epsilon} - p_0\right\}.
\end{aligned}
\end{equation}
Then $\mathcal{L}(\epsilon) + 1 \le \mathcal{T}(\epsilon) \le \mathcal{L}(\epsilon) + 3$ for all $\epsilon > 0$, and both $\mathcal{L}(\epsilon) = {\rm exp}(\Theta(\epsilon^{-1/2}))$ and $\mathcal{T}(\epsilon) = {\rm exp}(\Theta(\epsilon^{-1/2}))$ as $\epsilon \to 0^+$.
\end{smcorollary}

\begin{proof}
By Proposition~\ref{prop:axis}, completing any admissible $M$ with $\kappa(M) \le 1/2 + \epsilon$ at $p_{1/2+\epsilon}$ yields $\mathcal{T}(\epsilon) \le \mathcal{L}(\epsilon) + 3$, while Eq.~\eqref{eq:sm_axis_converse} yields $\mathcal{T}(\epsilon) \ge \mathcal{L}(\epsilon) + 1$. By Miller's TIPG weight lower bound~\cite[Proposition~8.1]{Miller2020}, $\mathcal{T}(\epsilon) \ge e^{c/\sqrt{\epsilon}}$ for an absolute constant $c > 0$ and all sufficiently small $\epsilon > 0$; once $e^{c/\sqrt{\epsilon}} \ge 6$, we obtain $\mathcal{L}(\epsilon) \ge \mathcal{T}(\epsilon) - 3 \ge \tfrac{1}{2}e^{c/\sqrt{\epsilon}} = {\rm exp}(\Omega(\epsilon^{-1/2}))$. For the matching upper bound, choosing the least odd $n \ge \max(101, \sqrt{45/\epsilon})$ in Theorem~\ref{thm:finite_M} gives $n = O(\epsilon^{-1/2})$, $\kappa(M_n) < 1/2 + 45/n^2 \le 1/2 + \epsilon$, and $\lVert M_n \rVert_1 \le e^{102n} = {\rm exp}(O(\epsilon^{-1/2}))$.
\end{proof}

\begin{smcorollary}[Matching weight bounds]\label{cor:matching_weights}
The finite admissible matrices $M_n$ of Theorem~\ref{thm:finite_M} and the stencil weights $\Lambda$ of Proposition~\ref{prop:stencil} satisfy $\lVert M_n \rVert_1 = {\rm exp}(\Theta(n))$ and $\Lambda = {\rm exp}(\Theta(n))$ as odd $n \to \infty$.
\end{smcorollary}

\begin{proof}
Setting $\epsilon_n := 45/n^2$, Theorem~\ref{thm:finite_M}(ii) gives $\kappa(M_n) < 1/2 + \epsilon_n$, so Corollary~\ref{cor:matrix_weight} yields $\lVert M_n \rVert_1 \ge \mathcal{L}(\epsilon_n) = {\rm exp}(\Omega(n))$, matching Eq.~\eqref{eq:sm_Mn_norm}. Rearranging $\lVert M_n \rVert_1 \le 1 + 4700n\Lambda$ from Eq.~\eqref{eq:sm_Mn_norm} gives $\Lambda \ge (\lVert M_n \rVert_1 - 1)/(4700n)$, hence $\Lambda = {\rm exp}(\Omega(n))$; the matching upper bound $\Lambda \le 2e^{100n}$ follows from Proposition~\ref{prop:stencil}.
\end{proof}

\section{Protocol Compilation}
\label{sec:sm_protocol}

We now compile the matrices $M_n$ of Theorem~\ref{thm:finite_M} into finite-dimensional quantum WCF protocols attaining both optimal round complexity and $(7/2)\log_2(1/\epsilon) + O(1)$ qubits of honest quantum memory. The compilation proceeds in four steps, namely establishing exact EBM realization and $(2k - 1)$-dimensional spectral-projection compression (Sec.~\ref{subsec:sm_ebm}), embedding all moves uniformly into fixed coordinate-separated quantum registers and compressing the accepted operations onto the sparse global message support $\Omega_n$ via a commuting message-only projection while preserving dual security against arbitrary entangled adversarial inputs (Sec.~\ref{subsec:sm_fixed_reg}), restoring nonnegative temporal order on reused coordinates and support via catalytic scheduling (Sec.~\ref{subsec:sm_catalyst}), and assembling all resource bounds to prove Theorem~1 and Corollary~\ref{cor:eps_opt} (Sec.~\ref{subsec:sm_res_bounds}). Throughout, we distinguish the point-game coordinate bound $B = n^4$ from the auxiliary operator spectral ceiling $b_{\mathrm{aux}}$ in Lemma~\ref{lem:uniform_embed}; the latter affects operator eigenvalues but not register dimensions. Because Theorem~\ref{thm:finite_M} already establishes strict resolvent positivity on $z \ge 0$, no coordinate perturbation is needed during the catalytic cycle; positive merge slack $\xi$ enters only in the final two line merges.

\subsection{EBM realizability}
\label{subsec:sm_ebm}

\begin{smlemma}[EBM realization and compression]\label{lem:ebm_compress}
Let $p_{\mathrm{in}}$ and $p_{\mathrm{out}}$ be finitely supported nonnegative measures on $[0,\infty)$ with equal total mass $m := \lVert p_{\mathrm{in}} \rVert_1 = \lVert p_{\mathrm{out}} \rVert_1 \ge 0$ and signed difference $g := p_{\mathrm{out}} - p_{\mathrm{in}}$.
\begin{enumerate}
\item[(i)] If $g = 0$, or if $g$ is \emph{strictly valid} (meaning $\sum_x g(x) = 0$, $\sum_x F_\lambda(x)g(x) > 0$ for all $\lambda > 0$, and $m_1 := \sum_x x\,g(x) > 0$), then $p_{\mathrm{in}} \to p_{\mathrm{out}}$ is an EBM transition realized by finite-dimensional positive semidefinite operators $0 \preceq X \preceq Y$ in a vector $|\psi\rangle$ satisfying $\langle\psi|\psi\rangle = m$.
\item[(ii)] Any EBM transition $p_{\mathrm{in}} \to p_{\mathrm{out}}$ with $m > 0$ can be realized by compressed operators $0 \preceq X_{\mathcal{V}} \preceq Y_{\mathcal{V}}$ on a Hilbert space $\mathcal{V}$ of dimension at most $|\operatorname{supp}(p_{\mathrm{in}})| + |\operatorname{supp}(p_{\mathrm{out}})| - 1$ (cf.\ Ref.~\cite[Lemma~A.2]{Arora2025} and Ref.~\cite[Lemma~21]{Arora2025b}).
\end{enumerate}
\end{smlemma}

\begin{proof}
\emph{Part (i).} If $m = 0$, take $X = Y = 0$ and $|\psi\rangle = 0$. If $m > 0$ and $g = 0$, take $X = Y = \operatorname{diag}(x : x \in \operatorname{supp}(p_{\mathrm{in}}))$ with $|\psi\rangle = \sum_{x\in\operatorname{supp}(p_{\mathrm{in}})} \sqrt{p_{\mathrm{in}}(x)}|x\rangle$. If $g$ is strictly valid, then $g = g^+ - g^-$ has disjoint positive and negative supports of equal mass $m_g := \lVert g^- \rVert_1 = \lVert g^+ \rVert_1 = \tfrac{1}{2}\lVert g \rVert_1 \in (0, m]$. Thus $g^-/m_g$ and $g^+/m_g$ are finitely supported probability measures obeying $\sum_x F_\lambda(x)(g(x)/m_g) > 0$ for all $\lambda > 0$ and $\sum_x x(g(x)/m_g) = m_1/m_g > 0$, so $g^-/m_g \to g^+/m_g$ is EBM by Ref.~\cite[Proposition~3.14]{Arora2025}. Scaling its unit witness vector by $\sqrt{m_g}$ and taking the direct sum with a diagonal witness for the untouched spectator measure $r_{\mathrm{sp}}(x) := \min\{p_{\mathrm{in}}(x), p_{\mathrm{out}}(x)\}$~\cite[Definition~11 and Lemma~14]{Aharonov2016} yields $0 \preceq X \preceq Y$ realizing $p_{\mathrm{in}} \to p_{\mathrm{out}}$ in $|\psi\rangle$ with $\langle\psi|\psi\rangle = m$.

\emph{Obstruction to exact arithmetic-mean merges and explicit witness with slack $\xi > 0$.} For any nontrivial two-point merge $p_{\mathrm{in}} = a[x_1] + b[x_2] \to p_{\mathrm{out}} = m[\bar{x}]$ ($a, b > 0$, $x_1 \ne x_2$, $m := a + b$, $\bar{x} := (a x_1 + b x_2)/m$), strict concavity of $F_\lambda$ gives $\sum_x F_\lambda(x)(p_{\mathrm{out}}(x) - p_{\mathrm{in}}(x)) > 0$ for all $\lambda > 0$, yet $m_1 = 0$ while the second moment strictly drops,
\begin{equation}
a x_1^2 + b x_2^2 - m\bar{x}^2 = \frac{ab}{a + b}(x_1 - x_2)^2 > 0.
\end{equation}
Any realization $0 \preceq X \preceq Y$ in $|\psi\rangle$ would satisfy $\langle\psi|(Y - X)|\psi\rangle = m_1 = 0$, forcing $(Y - X)|\psi\rangle = 0$ and hence $\langle\psi|X^2|\psi\rangle = \langle\psi|Y^2|\psi\rangle$, a contradiction. Thus $m_1 > 0$ cannot be dropped from part~(i). Conversely, lifting the target to $\bar{x} + \xi$ ($\xi > 0$) admits an explicit $2\times 2$ EBM witness. Setting $p := a/m$, $|\psi\rangle := \sqrt{m}(\sqrt{p}, \sqrt{1 - p})^\top$, and $X := \operatorname{diag}(x_1, x_2)$ in the standard basis, transforming to the orthonormal basis $\{|\psi\rangle/\sqrt{m},\, (\sqrt{1 - p}, -\sqrt{p})^\top\}$ gives
\begin{equation}\label{eq:sm_merge_witness}
X = \begin{pmatrix} \bar{x} & c \\ c & d_0 \end{pmatrix}, \qquad Y := \begin{pmatrix} \bar{x} + \xi & 0 \\ 0 & d_0 + c^2/\xi \end{pmatrix}, \qquad Y - X = \begin{pmatrix} \sqrt{\xi} \\ -c/\sqrt{\xi} \end{pmatrix}\begin{pmatrix} \sqrt{\xi} & -c/\sqrt{\xi} \end{pmatrix} \succeq 0,
\end{equation}
where $c := \sqrt{p(1 - p)}(x_1 - x_2)$ and $d_0 := (1 - p)x_1 + p x_2 \ge 0$. Hence $0 \preceq X \preceq Y$ with $Y|\psi\rangle = (\bar{x} + \xi)|\psi\rangle$, realizing $a[x_1] + b[x_2] \to m[\bar{x} + \xi]$ directly in dimension $2$; notice that as $\xi \to 0^+$, the auxiliary eigenvalue $d_0 + c^2/\xi$ grows while the Hilbert-space dimension remains $2$.

\emph{Part (ii).} Let $0 \preceq X \preceq Y$ and $|\psi\rangle$ ($\langle\psi|\psi\rangle = m > 0$) realize $p_{\mathrm{in}} \to p_{\mathrm{out}}$. Set $|\psi_x\rangle := \Pi_X(x)|\psi\rangle \ne 0$ ($x \in \operatorname{supp}(p_{\mathrm{in}})$) and $|\tilde{\psi}_y\rangle := \Pi_Y(y)|\psi\rangle \ne 0$ ($y \in \operatorname{supp}(p_{\mathrm{out}})$), and define
\begin{equation}
\mathcal{V}_X := \operatorname{span}\{|\psi_x\rangle : x \in \operatorname{supp}(p_{\mathrm{in}})\}, \qquad \mathcal{V}_Y := \operatorname{span}\{|\tilde{\psi}_y\rangle : y \in \operatorname{supp}(p_{\mathrm{out}})\}, \qquad \mathcal{V} := \mathcal{V}_X + \mathcal{V}_Y.
\end{equation}
Orthogonality of distinct-eigenvalue eigenvectors gives $\dim\mathcal{V}_X = |\operatorname{supp}(p_{\mathrm{in}})|$ and $\dim\mathcal{V}_Y = |\operatorname{supp}(p_{\mathrm{out}})|$. Since $0 \ne |\psi\rangle \in \mathcal{V}_X \cap \mathcal{V}_Y$, $\dim\mathcal{V} \le |\operatorname{supp}(p_{\mathrm{in}})| + |\operatorname{supp}(p_{\mathrm{out}})| - 1$. Letting $P_{\mathcal{V}}$ project orthogonally onto $\mathcal{V}$, the compressions $X_{\mathcal{V}} := P_{\mathcal{V}} X P_{\mathcal{V}}|_{\mathcal{V}}$ and $Y_{\mathcal{V}} := P_{\mathcal{V}} Y P_{\mathcal{V}}|_{\mathcal{V}}$ obey $0 \preceq X_{\mathcal{V}} \preceq Y_{\mathcal{V}}$. Moreover, for every $x \in \operatorname{supp}(p_{\mathrm{in}})$, the active vector $|\psi_x\rangle \in \mathcal{V}$ satisfies $X|\psi_x\rangle = x|\psi_x\rangle$, so $X_{\mathcal{V}}|\psi_x\rangle = P_{\mathcal{V}} X P_{\mathcal{V}}|\psi_x\rangle = P_{\mathcal{V}}(x|\psi_x\rangle) = x|\psi_x\rangle$. Because these eigenvectors are mutually orthogonal for distinct $x$ and obey $|\psi\rangle = \sum_{x\in\operatorname{supp}(p_{\mathrm{in}})} |\psi_x\rangle$, we have $\Pi_{X_{\mathcal{V}}}(x)|\psi\rangle = |\psi_x\rangle$ and $\langle\psi|\Pi_{X_{\mathcal{V}}}(x)|\psi\rangle = \langle\psi_x|\psi_x\rangle = p_{\mathrm{in}}(x)$; thus $X_{\mathcal{V}}$ preserves the spectral measure $p_{\mathrm{in}}$ in $|\psi\rangle$. The argument for $Y_{\mathcal{V}}$ and $p_{\mathrm{out}}$ is identical.
\end{proof}

Note that the bound $|\operatorname{supp}(p_{\mathrm{in}})| + |\operatorname{supp}(p_{\mathrm{out}})| - 1$ cannot generally be tightened to $|\operatorname{supp}(p_{\mathrm{in}}) \cup \operatorname{supp}(p_{\mathrm{out}})|$. On $\mathbb{C}^3$ with orthonormal basis $\{|a\rangle, |b\rangle, |c\rangle\}$, the operators $X := I_{\mathbb{C}^3} + |a\rangle\langle a| \preceq Y := 2I_{\mathbb{C}^3} - |b\rangle\langle b|$ in $|\psi\rangle := (|a\rangle + |b\rangle + |c\rangle)/\sqrt{3}$ realize $p_{\mathrm{in}} = \tfrac{2}{3}[1] + \tfrac{1}{3}[2] \to p_{\mathrm{out}} = \tfrac{1}{3}[1] + \tfrac{2}{3}[2]$ (union support size $2$), yet no two-dimensional EBM realization $0 \preceq X_2 \preceq Y_2$ exists because both operators would have spectrum $\{1, 2\}$ and equal trace $3$, forcing $\operatorname{tr}(Y_2 - X_2) = 0$ and $Y_2 = X_2$, contradicting $p_{\mathrm{in}} \ne p_{\mathrm{out}}$.

\subsection{Fixed-register and sparse-message encoding}
\label{subsec:sm_fixed_reg}

We first make the register dimensions in the rectangular coordinate-separated compilation of Ref.~\cite[Theorem~3 and Lemma~10]{Aharonov2016} explicit using compressed witnesses (Lemma~\ref{lem:uniform_embed}), and then compress its accepted operations onto the sparse global message support $\Omega$ (Proposition~\ref{prop:sparse_compile}).

\begin{smlemma}[Fixed-register compilation]\label{lem:uniform_embed}
\leavevmode
\begin{enumerate}
\item[(i)] Let $S_{\mathrm{dir}} \subset [0,\infty)$ be a nonempty finite coordinate set of cardinality $k_{\mathrm{dir}} := |S_{\mathrm{dir}}|$, and let $\mathcal{F}$ be a finite collection of EBM transitions $p_{\mathrm{in}} \to p_{\mathrm{out}}$ with $\operatorname{supp}(p_{\mathrm{in}}), \operatorname{supp}(p_{\mathrm{out}}) \subseteq S_{\mathrm{dir}}$. Then there exists a single spectral ceiling $b_{\mathrm{aux}} > \max S_{\mathrm{dir}}$ such that every transition $p_{\mathrm{in}} \to p_{\mathrm{out}}$ in $\mathcal{F}$ is realized inside the fixed $2k_{\mathrm{dir}}$-dimensional space $\mathcal{H}_{\mathrm{enc}} := \operatorname{span}\{|0, z\rangle, |1, z\rangle : z \in S_{\mathrm{dir}}\}$ by operators $0 \preceq X' \preceq Y'$ and a vector $|\psi'\rangle$ of the canonical form
\begin{equation}\label{eq:sm_canonical_embed}
\begin{aligned}
X' &= \sum_{z \in S_{\mathrm{dir}}} z\,|\varphi_z\rangle\langle\varphi_z|, \qquad Y' = \sum_{z \in S_{\mathrm{dir}}} z\,|0, z\rangle\langle 0, z| + b_{\mathrm{aux}}\sum_{z \in S_{\mathrm{dir}}} |1, z\rangle\langle 1, z|, \\[3pt]
|\psi'\rangle &= \sum_{z \in S_{\mathrm{dir}}} \sqrt{p_{\mathrm{in}}(z)}\,|\varphi_z\rangle = \sum_{z \in S_{\mathrm{dir}}} \sqrt{p_{\mathrm{out}}(z)}\,|0, z\rangle,
\end{aligned}
\end{equation}
where $\{|\varphi_z\rangle : z \in S_{\mathrm{dir}}\}$ is an orthonormal set in $\mathcal{H}_{\mathrm{enc}}$.
\item[(ii)] Let $S_A, S_B \subset [0,\infty)$ be the finite global horizontal and vertical coordinate sets of a finite alternating EBM point game from $p_0$ to $p_\beta = [\beta, \beta]$ ($\beta > 0$, with $0, 1, \beta \in S_A \cap S_B$), with cardinalities $k_A := |S_A|$ and $k_B := |S_B|$. Then there exists a single common spectral ceiling $b_{\mathrm{aux}} > \max(S_A \cup S_B)$ such that all moves embed uniformly into fixed registers
\begin{equation}\label{eq:sm_fixed_regs}
\mathcal{H}_A := \mathbb{C}^2 \otimes \mathbb{C}^{k_A}, \qquad \mathcal{H}_B := \mathbb{C}^2 \otimes \mathbb{C}^{k_B}, \qquad \mathcal{H}_{\mathrm{msg}} := \mathcal{M}_A \otimes \mathcal{M}_B = \mathbb{C}^{k_A} \otimes \mathbb{C}^{k_B}
\end{equation}
of dimensions $d_A = 2k_A$, $d_B = 2k_B$, and $d_{\mathrm{msg}} = k_A k_B$, compiling in reverse time (with $O(1)$ reusable private flag qubits) into a stand-alone WCF protocol $\Pi$ with fair honest outcomes and $P^*(\Pi) \le \beta$.
\end{enumerate}
\end{smlemma}

\begin{proof}
\emph{Part (i).} For each positive-mass transition $(p_{\mathrm{in}} \to p_{\mathrm{out}}) \in \mathcal{F}$, Lemma~\ref{lem:ebm_compress}(ii) yields a compressed witness $0 \preceq X_{\mathcal{V}} \preceq Y_{\mathcal{V}}$ and $|\psi\rangle \in \mathcal{V}$ of dimension $d_{\mathcal{V}} := \dim\mathcal{V} \le r_{\mathrm{in}} + r_{\mathrm{out}} - 1$, where $r_{\mathrm{in}} := |\operatorname{supp}(p_{\mathrm{in}})| \le k_{\mathrm{dir}}$ and $r_{\mathrm{out}} := |\operatorname{supp}(p_{\mathrm{out}})| \le k_{\mathrm{dir}}$. Since $\mathcal{F}$ is finite, choose
\begin{equation}\label{eq:sm_baux}
b_{\mathrm{aux}} > \max\!\Big(\{\max S_{\mathrm{dir}}\} \cup \big\{\lVert Y_{\mathcal{V}} \rVert_{\mathrm{op}} : (p_{\mathrm{in}} \to p_{\mathrm{out}}) \in \mathcal{F},\; \lVert p_{\mathrm{in}} \rVert_1 > 0\big\}\Big).
\end{equation}
For zero-mass transitions, $|\varphi_z\rangle := |0, z\rangle$ and $|\psi'\rangle := 0$ satisfy Eq.~\eqref{eq:sm_canonical_embed}. Fix a positive-mass transition $(p_{\mathrm{in}} \to p_{\mathrm{out}}) \in \mathcal{F}$, and set $|\phi_x\rangle := \Pi_{X_{\mathcal{V}}}(x)|\psi\rangle/\sqrt{p_{\mathrm{in}}(x)}$ ($x \in \operatorname{supp}(p_{\mathrm{in}})$), $|\chi_y\rangle := \Pi_{Y_{\mathcal{V}}}(y)|\psi\rangle/\sqrt{p_{\mathrm{out}}(y)}$ ($y \in \operatorname{supp}(p_{\mathrm{out}})$), and $P_{\mathrm{out}} := \sum_{y\in\operatorname{supp}(p_{\mathrm{out}})} |\chi_y\rangle\langle\chi_y|$. Setting
\begin{equation}
X_{\mathrm{lo}} := \sum_{x\in\operatorname{supp}(p_{\mathrm{in}})} x\,|\phi_x\rangle\langle\phi_x|, \qquad Y_{\mathrm{up}} := \sum_{y\in\operatorname{supp}(p_{\mathrm{out}})} y\,|\chi_y\rangle\langle\chi_y| + b_{\mathrm{aux}}(I_{\mathcal{V}} - P_{\mathrm{out}})
\end{equation}
gives $0 \preceq X_{\mathrm{lo}} \preceq X_{\mathcal{V}} \preceq Y_{\mathcal{V}} \preceq Y_{\mathrm{up}}$ on $\mathcal{V}$ while preserving the spectral measures of $|\psi\rangle$.

Define an isometry $J_{\mathcal{V}} : \mathcal{V} \to \mathcal{H}_{\mathrm{enc}}$ mapping each $|\chi_y\rangle \mapsto |0, y\rangle$ ($y \in \operatorname{supp}(p_{\mathrm{out}})$) and mapping an orthonormal basis of $\mathcal{V}\ominus\mathcal{V}_Y$ (dimension $d_{\mathcal{V}} - r_{\mathrm{out}} \le r_{\mathrm{in}} - 1 < k_{\mathrm{dir}}$) onto $d_{\mathcal{V}} - r_{\mathrm{out}}$ distinct auxiliary states $|1, z\rangle$. Set $\mathcal{W} := J_{\mathcal{V}}(\mathcal{V})$ and $|\psi'\rangle := J_{\mathcal{V}}|\psi\rangle$, and define the unused normal-layer and unused auxiliary-layer subspaces
\begin{equation}
\mathcal{W}_{\mathrm{rem},0} := \operatorname{span}\{|0, z\rangle : z \in S_{\mathrm{dir}}\setminus\operatorname{supp}(p_{\mathrm{out}})\}, \qquad \mathcal{W}_{\mathrm{rem},1} := (\mathcal{W} \oplus \mathcal{W}_{\mathrm{rem},0})^\perp.
\end{equation}
Here $\mathcal{W}_{\mathrm{rem},1}$ is spanned by the remaining $k_{\mathrm{dir}} - (d_{\mathcal{V}} - r_{\mathrm{out}})$ auxiliary basis states $|1, z\rangle$. Because $k_{\mathrm{dir}} - (d_{\mathcal{V}} - r_{\mathrm{out}}) \ge k_{\mathrm{dir}} - r_{\mathrm{in}} + 1 > |S_{\mathrm{dir}}\setminus\operatorname{supp}(p_{\mathrm{in}})|$, we may choose distinct orthonormal states $|\varphi_z\rangle \in \mathcal{W}_{\mathrm{rem},1}$ for all $z \in S_{\mathrm{dir}}\setminus\operatorname{supp}(p_{\mathrm{in}})$, while setting $|\varphi_x\rangle := J_{\mathcal{V}}|\phi_x\rangle \in \mathcal{W}$ for $x \in \operatorname{supp}(p_{\mathrm{in}})$. Across the orthogonal decomposition $\mathcal{H}_{\mathrm{enc}} = \mathcal{W} \oplus \mathcal{W}_{\mathrm{rem},0} \oplus \mathcal{W}_{\mathrm{rem},1}$, both $X'$ and $Y'$ in Eq.~\eqref{eq:sm_canonical_embed} are block diagonal and satisfy
\begin{equation}\label{eq:sm_three_blocks}
\begin{aligned}
X'|_{\mathcal{W}} &= J_{\mathcal{V}} X_{\mathrm{lo}} J_{\mathcal{V}}^\dagger \preceq J_{\mathcal{V}} Y_{\mathrm{up}} J_{\mathcal{V}}^\dagger = Y'|_{\mathcal{W}}, \\[2pt]
X'|_{\mathcal{W}_{\mathrm{rem},0}} &= 0 \preceq \sum_{z\in S_{\mathrm{dir}}\setminus\operatorname{supp}(p_{\mathrm{out}})} z\,|0, z\rangle\langle 0, z| = Y'|_{\mathcal{W}_{\mathrm{rem},0}}, \\[2pt]
X'|_{\mathcal{W}_{\mathrm{rem},1}} &= \sum_{z\in S_{\mathrm{dir}}\setminus\operatorname{supp}(p_{\mathrm{in}})} z\,|\varphi_z\rangle\langle\varphi_z| \preceq (\max S_{\mathrm{dir}})\,I_{\mathcal{W}_{\mathrm{rem},1}} \preceq b_{\mathrm{aux}}\,I_{\mathcal{W}_{\mathrm{rem},1}} = Y'|_{\mathcal{W}_{\mathrm{rem},1}},
\end{aligned}
\end{equation}
using $b_{\mathrm{aux}} > \max S_{\mathrm{dir}}$ in the third line. Hence $0 \preceq X' \preceq Y'$ on $\mathcal{H}_{\mathrm{enc}}$, and extending $|\varphi_z\rangle \mapsto |0, z\rangle$ ($z \in S_{\mathrm{dir}}$) gives a unitary $U$ on $\mathcal{H}_{\mathrm{enc}}$.

\emph{Part (ii).} Apply part~(i) to all horizontal ($S_{\mathrm{dir}} = S_A$) and vertical ($S_{\mathrm{dir}} = S_B$) transitions with one common ceiling $b_{\mathrm{aux}}$ exceeding both directional ceilings in Eq.~\eqref{eq:sm_baux}. Allocate the fixed registers in Eq.~\eqref{eq:sm_fixed_regs}, embed $\mathcal{H}_{\mathrm{enc},A}$ into $\mathcal{H}_A \otimes \mathcal{M}_A$ via $V_A : |b, x\rangle \mapsto |b, x\rangle_A \otimes |x\rangle_{\mathcal{M}_A}$ with image $\mathcal{S}_A := V_A(\mathcal{H}_{\mathrm{enc},A})$, and define $V_B$ symmetrically. On $\mathcal{H}_A$ and $\mathcal{H}_A \otimes \mathcal{M}_A$, fix
\begin{equation}
D_A := \sum_{x\in S_A} x\,|0, x\rangle\langle 0, x|_A + b_{\mathrm{aux}}\sum_{x\in S_A} |1, x\rangle\langle 1, x|_A, \qquad E_A := \sum_{x\in S_A} |0, x\rangle\langle 0, x|_A \otimes |x\rangle\langle x|_{\mathcal{M}_A}.
\end{equation}
For any horizontal move and line $y \in S_B$, let $U_y$ on $\mathcal{H}_{\mathrm{enc},A}$ map $|\varphi_x\rangle \mapsto |0, x\rangle$ (with $U_y = I_{\mathcal{H}_{\mathrm{enc},A}}$ on zero-mass lines), and define $\tilde{U}_y$ on $\mathcal{H}_A \otimes \mathcal{M}_A$ as $V_A U_y V_A^\dagger$ on $\mathcal{S}_A$ and $I_{\mathcal{S}_A^\perp}$ on $\mathcal{S}_A^\perp$. Since $D_A \otimes I_{\mathcal{M}_A}$ preserves $\mathcal{S}_A$ and $\mathcal{S}_A^\perp$ with $V_A^\dagger(D_A \otimes I_{\mathcal{M}_A})V_A = Y'$, while $E_A$ annihilates $\mathcal{S}_A^\perp$ and obeys $V_A^\dagger E_A(D_A \otimes I_{\mathcal{M}_A})E_A V_A = \sum_{x\in S_A} x|0, x\rangle\langle 0, x|$, conjugating by $U_y$ gives
\begin{equation}
U_y^\dagger V_A^\dagger E_A(D_A \otimes I_{\mathcal{M}_A})E_A V_A U_y = \sum_{x\in S_A} x\,|\varphi_x\rangle\langle\varphi_x| = X' \preceq Y' = V_A^\dagger(D_A \otimes I_{\mathcal{M}_A})V_A,
\end{equation}
whence $\tilde{U}_y^\dagger E_A(D_A \otimes I_{\mathcal{M}_A})E_A \tilde{U}_y \preceq D_A \otimes I_{\mathcal{M}_A}$ on $\mathcal{H}_A \otimes \mathcal{M}_A$. Setting $\mathcal{U}_A := \sum_{y\in S_B} \tilde{U}_y \otimes |y\rangle\langle y|_{\mathcal{M}_B}$ and $\mathcal{E}_A := E_A \otimes I_{\mathcal{M}_B}$ on $\mathcal{H}_A \otimes \mathcal{H}_{\mathrm{msg}}$ and taking the direct sum over $y \in S_B$ yields
\begin{equation}\label{eq:sm_full_reg_order}
\mathcal{U}_A^\dagger \mathcal{E}_A(D_A \otimes I_{\mathcal{H}_{\mathrm{msg}}})\mathcal{E}_A \mathcal{U}_A = \sum_{y\in S_B} \big[\tilde{U}_y^\dagger E_A(D_A \otimes I_{\mathcal{M}_A})E_A \tilde{U}_y\big] \otimes |y\rangle\langle y|_{\mathcal{M}_B} \preceq D_A \otimes I_{\mathcal{H}_{\mathrm{msg}}},
\end{equation}
and symmetrically for Bob's vertical operator $D_B$ and step $(\mathcal{U}_B, \mathcal{E}_B)$ on $\mathcal{H}_B \otimes \mathcal{H}_{\mathrm{msg}}$. On each active line $y$, applying $U_y$ to Eq.~\eqref{eq:sm_canonical_embed} gives the reverse-time coherent transition
\begin{equation}\label{eq:sm_rev_coherent}
U_y\!\left(\sum_{z\in S_A} \sqrt{p_{\mathrm{out}}(z)}\,|0, z\rangle\right) = U_y|\psi'\rangle = \sum_{z\in S_A} \sqrt{p_{\mathrm{in}}(z)}\,|0, z\rangle.
\end{equation}

We now verify the security conditions of Sec.~\ref{subsec:sm_point_games} directly for this fixed-register construction (following Ref.~\cite[Theorem~3]{Aharonov2016}), where every local operator is implicitly tensored with the identity on systems on which it does not act.
\begin{enumerate}
\item \emph{Product initialization, message schedule, and honest fairness.} For any configuration $p$, define $|\Psi(p)\rangle := \sum_{x,y} \sqrt{p(x,y)}\,|0, x\rangle_A |x, y\rangle_{\mathcal{H}_{\mathrm{msg}}} |0, y\rangle_B$. At $p_\beta = [\beta, \beta]$, $|\Psi(p_\beta)\rangle = |0, \beta\rangle_A |\beta, \beta\rangle_{\mathcal{H}_{\mathrm{msg}}} |0, \beta\rangle_B$ is initialized locally as a product state (with each party setting a private rejection flag to $|0\rangle$ and the message register initialized locally by the party performing the first reverse-time move). By Eq.~\eqref{eq:sm_rev_coherent}, each reverse-time round applies $\mathcal{U}_A$ followed by $\{\mathcal{E}_A, I - \mathcal{E}_A\}$ (or Bob's symmetric pair) and then transmits the message register to the other party along the alternating schedule, mapping $|\Psi(p_{\mathrm{out}})\rangle \mapsto |\Psi(p_{\mathrm{in}})\rangle$ with unit acceptance probability and terminating at
\begin{equation}
|\Psi(p_0)\rangle = \frac{1}{\sqrt{2}}\Big(|0,0\rangle_A|0,1\rangle_{\mathcal{H}_{\mathrm{msg}}}|0,1\rangle_B + |0,1\rangle_A|1,0\rangle_{\mathcal{H}_{\mathrm{msg}}}|0,0\rangle_B\Big).
\end{equation}
Alice measures $\mathcal{H}_A$, outputting $0$ on $|0,0\rangle_A$, $1$ on $|0,1\rangle_A$, and $\perp$ otherwise or if her rejection flag is $1$; symmetrically, Bob measures $\mathcal{H}_B$, outputting $0$ on $|0,1\rangle_B$, $1$ on $|0,0\rangle_B$, and $\perp$ otherwise or if his rejection flag is $1$. Honest execution therefore achieves $\Pr[o_A = o_B = 0] = \Pr[o_A = o_B = 1] = 1/2$.
\item \emph{Dual potential monotonicity.} Suppose Bob cheats using arbitrary finite-dimensional ancillas $\mathcal{H}_{\mathrm{anc}}$. Let $\rho_t := \langle 0|_{\mathrm{flag}_A} \rho_{\mathrm{tot}}^{(t)} |0\rangle_{\mathrm{flag}_A}$ be the subnormalized joint state at step $t$ on Alice's non-rejected branch, and set $V_t := \operatorname{tr}(D_A \rho_t)$. Initially, $V_0 = \langle 0,\beta|D_A|0,\beta\rangle = \beta$. Bob's trace-preserving local operations act outside Alice's private register and flag, preserving her non-rejected reduced state and hence $V_{t+1} = V_t$. During Alice's turn, failure of $\mathcal{E}_A$ sets her flag to $1$ (sending dummy states thereafter); on the accepted branch $\rho_{t+1} = \mathcal{E}_A \mathcal{U}_A \rho_t \mathcal{U}_A^\dagger \mathcal{E}_A$, Eq.~\eqref{eq:sm_full_reg_order} gives
\begin{equation}
V_{t+1} = \operatorname{tr}\!\big(\mathcal{U}_A^\dagger \mathcal{E}_A D_A \mathcal{E}_A \mathcal{U}_A\,\rho_t\big) \le \operatorname{tr}(D_A \rho_t) = V_t.
\end{equation}
\item \emph{Power-of-two qubit embedding and cheating bound.} If $d_A$, $d_B$, or $d_{\mathrm{msg}}$ are not powers of $2$, embed each register isometrically into physical qubit registers $\mathcal{H}_A^{\mathrm{phys}}, \mathcal{H}_B^{\mathrm{phys}}, \mathcal{H}_{\mathrm{msg}}^{\mathrm{phys}}$ of dimension $2^{\lceil\log_2 d\rceil}$. Extend $D_A, D_B$ by zero on unused private directions, and on the orthogonal complements of the logical encoding spaces $\mathcal{H}_A \otimes \mathcal{H}_{\mathrm{msg}}$ and $\mathcal{H}_B \otimes \mathcal{H}_{\mathrm{msg}}$, extend $\mathcal{U}_A, \mathcal{U}_B$ as the identity and $\mathcal{E}_A, \mathcal{E}_B$ by zero. Because $D_A \otimes I_{\mathcal{H}_{\mathrm{msg}}^{\mathrm{phys}}}$ and $D_B \otimes I_{\mathcal{H}_{\mathrm{msg}}^{\mathrm{phys}}}$ preserve these orthogonal decompositions and are positive semidefinite on the complements, the extended consistency checks automatically reject all components outside the logical encoding spaces, and Eq.~\eqref{eq:sm_full_reg_order} and its vertical counterpart hold on the full physical registers. Thus $V_{t+1} \le V_t$ holds throughout execution on the physical qubit registers. At termination, Alice measures only her private register and outputs $1$ on the non-rejected branch via $P_{A,1} := |0,1\rangle\langle 0,1|_A \preceq D_A$ ($1 \in S_A$, $D_A \succeq 0$), yielding
\begin{equation}
\Pr[o_A = 1] = \operatorname{tr}(P_{A,1}\rho_{\mathrm{final}}) \le V_{\mathrm{final}} \le V_0 = \beta.
\end{equation}
\end{enumerate}
Taking the supremum over Bob's strategies yields $P_B^*(\Pi) \le \beta$, and symmetry yields $P_A^*(\Pi) \le \beta$, hence $P^*(\Pi) \le \beta$.
\end{proof}

When a finite EBM point game occupies only a sparse global subset $\Omega$ of the product grid $S_A \times S_B$, the rectangular message register $\mathcal{H}_{\mathrm{msg}}$ of dimension $|S_A|\,|S_B|$ can be replaced directly by a reduced message register of dimension $|\Omega|$ without weakening adversarial security or increasing the round count.

\begin{smproposition}[Sparse message-space compilation]\label{prop:sparse_compile}
Let $(p_j)_{j=0}^N$ be a finite alternating EBM point game from $p_0$ to $p_\beta = [\beta, \beta]$ ($\beta > 0$) with global horizontal and vertical coordinate sets $S_A, S_B \subset [0,\infty)$ ($0, 1, \beta \in S_A \cap S_B$), and let
\begin{equation}
\Omega := \bigcup_{j=0}^{N} \operatorname{supp}(p_j) \subseteq S_A \times S_B
\end{equation}
be the global union of all occupied coordinate pairs across the entire game. Then the game compiles in reverse time into a stand-alone WCF protocol $\Pi$ with fair honest outcomes, $P^*(\Pi) \le \beta$, and the same scheduled message count as Lemma~\ref{lem:uniform_embed}(ii), using fixed logical registers of dimensions
\begin{equation}\label{eq:sm_sparse_dims}
d_A = 2|S_A|, \qquad d_B = 2|S_B|, \qquad d_{\mathrm{msg}} = |\Omega|,
\end{equation}
together with $O(1)$ reusable private flag and check qubits (without allocating the larger rectangular message space).
\end{smproposition}

\begin{proof}
Let $\mathcal{H}_A, \mathcal{H}_B, \mathcal{H}_{\mathrm{msg}}$, fixed security operators $D_A, D_B$, and round operators $(\mathcal{U}_A, \mathcal{E}_A)$ and $(\mathcal{U}_B, \mathcal{E}_B)$ be given by Lemma~\ref{lem:uniform_embed}(ii). Define the reduced message space $\mathcal{H}_{\mathrm{msg}}^{\mathrm{sp}} := \operatorname{span}\{|x, y\rangle : (x, y) \in \Omega\} \subseteq \mathcal{H}_{\mathrm{msg}}$ of dimension $|\Omega|$, and let $J_M : \mathcal{H}_{\mathrm{msg}}^{\mathrm{sp}} \hookrightarrow \mathcal{H}_{\mathrm{msg}}$ be the isometric inclusion ($J_M^\dagger J_M = I_{\mathcal{H}_{\mathrm{msg}}^{\mathrm{sp}}}$), with orthogonal projector $P_M := J_M J_M^\dagger$ onto $\mathcal{H}_{\mathrm{msg}}^{\mathrm{sp}}$.

Consider any reverse-time turn of Alice, with rectangular accepted Kraus operator $K_A := \mathcal{E}_A \mathcal{U}_A$ on $\mathcal{H}_A \otimes \mathcal{H}_{\mathrm{msg}}$. Because $\mathcal{E}_A$ is an orthogonal projector, $K_A^\dagger K_A = \mathcal{U}_A^\dagger \mathcal{E}_A \mathcal{U}_A \preceq I_{\mathcal{H}_A \otimes \mathcal{H}_{\mathrm{msg}}}$, and Eq.~\eqref{eq:sm_full_reg_order} reads $K_A^\dagger D K_A \preceq D$, where $D := D_A \otimes I_{\mathcal{H}_{\mathrm{msg}}} \succeq 0$. Set $J := I_{\mathcal{H}_A} \otimes J_M$, $P := J J^\dagger = I_{\mathcal{H}_A} \otimes P_M$, $D_{\mathrm{sp}} := J^\dagger D J = D_A \otimes I_{\mathcal{H}_{\mathrm{msg}}^{\mathrm{sp}}}$, and define the compressed accepted operator on $\mathcal{H}_A \otimes \mathcal{H}_{\mathrm{msg}}^{\mathrm{sp}}$ by
\begin{equation}
L_A := J^\dagger K_A J.
\end{equation}

\emph{Step 1 (Contraction and dual security inequality).} Since $P \preceq I_{\mathcal{H}_A \otimes \mathcal{H}_{\mathrm{msg}}}$ and $K_A^\dagger K_A \preceq I_{\mathcal{H}_A \otimes \mathcal{H}_{\mathrm{msg}}}$, we have
\begin{equation}
L_A^\dagger L_A = J^\dagger K_A^\dagger P K_A J \preceq J^\dagger K_A^\dagger K_A J \preceq J^\dagger J = I_{\mathcal{H}_A \otimes \mathcal{H}_{\mathrm{msg}}^{\mathrm{sp}}},
\end{equation}
so $L_A$ is a contraction. Because $P = I_{\mathcal{H}_A} \otimes P_M$ acts solely on the message factor whereas $D = D_A \otimes I_{\mathcal{H}_{\mathrm{msg}}}$ acts solely on Alice's private register, the two operators commute ($[P, D] = 0$). Since $D \succeq 0$, it follows that $D - PDP = (I - P)D(I - P) \succeq 0$ and hence $PDP \preceq D$ (requiring no invertibility of $D$, so zero eigenvalues of $D_A$ pose no obstruction). Therefore,
\begin{equation}\label{eq:sm_sparse_order}
L_A^\dagger D_{\mathrm{sp}} L_A = J^\dagger K_A^\dagger (PDP) K_A J \preceq J^\dagger K_A^\dagger D K_A J \preceq J^\dagger D J = D_{\mathrm{sp}}.
\end{equation}
Tensoring Eq.~\eqref{eq:sm_sparse_order} with $I_{\mathcal{H}_{\mathrm{env}}}$ on any private adversarial environment $\mathcal{H}_{\mathrm{env}}$ preserves positive semidefinite order, yielding $\operatorname{tr}[(D_{\mathrm{sp}} \otimes I_{\mathcal{H}_{\mathrm{env}}})(L_A \otimes I_{\mathcal{H}_{\mathrm{env}}})\rho(L_A^\dagger \otimes I_{\mathcal{H}_{\mathrm{env}}})] \le \operatorname{tr}[(D_{\mathrm{sp}} \otimes I_{\mathcal{H}_{\mathrm{env}}})\rho]$ for every subnormalized joint state $\rho \succeq 0$, including arbitrary entangled adversarial inputs.

\emph{Step 2 (Exact preservation of honest amplitudes).} For every $j \in \{0, \dots, N\}$, $\operatorname{supp}(p_j) \subseteq \Omega$, so the honest state $|\Psi(p_j)\rangle$ lies in $\mathcal{H}_A \otimes \mathcal{H}_{\mathrm{msg}}^{\mathrm{sp}} \otimes \mathcal{H}_B$ and can be written as $(J \otimes I_{\mathcal{H}_B})|\Psi^{\mathrm{sp}}(p_j)\rangle$. Because the rectangular step satisfies $(K_A \otimes I_{\mathcal{H}_B})(J \otimes I_{\mathcal{H}_B})|\Psi^{\mathrm{sp}}(p_{\mathrm{out}})\rangle = (J \otimes I_{\mathcal{H}_B})|\Psi^{\mathrm{sp}}(p_{\mathrm{in}})\rangle$, left-multiplying by $J^\dagger \otimes I_{\mathcal{H}_B}$ gives
\begin{equation}
(L_A \otimes I_{\mathcal{H}_B})|\Psi^{\mathrm{sp}}(p_{\mathrm{out}})\rangle = (J^\dagger J \otimes I_{\mathcal{H}_B})|\Psi^{\mathrm{sp}}(p_{\mathrm{in}})\rangle = |\Psi^{\mathrm{sp}}(p_{\mathrm{in}})\rangle,
\end{equation}
so honest amplitudes and unit acceptance probability are preserved identically (and in particular $(0,1), (1,0), (\beta,\beta) \in \Omega$).

\emph{Step 3 (Direct small-register implementation and physical qubit padding).} To realize $L_A$ without allocating $\mathcal{H}_{\mathrm{msg}}$, define the isometry $W_A : \mathcal{H}_A \otimes \mathcal{H}_{\mathrm{msg}}^{\mathrm{sp}} \to \mathcal{H}_A \otimes \mathcal{H}_{\mathrm{msg}}^{\mathrm{sp}} \otimes \mathbb{C}^2_{\mathrm{chk}}$ by
\begin{equation}
W_A |\phi\rangle := L_A |\phi\rangle \otimes |0\rangle_{\mathrm{chk}} + \big(I_{\mathcal{H}_A \otimes \mathcal{H}_{\mathrm{msg}}^{\mathrm{sp}}} - L_A^\dagger L_A\big)^{1/2} |\phi\rangle \otimes |1\rangle_{\mathrm{chk}},
\end{equation}
which is well defined because $L_A^\dagger L_A \preceq I_{\mathcal{H}_A \otimes \mathcal{H}_{\mathrm{msg}}^{\mathrm{sp}}}$. Extend the isometry $|\phi\rangle \otimes |0\rangle_{\mathrm{chk}} \mapsto W_A|\phi\rangle$ to a local unitary on $\mathcal{H}_A \otimes \mathcal{H}_{\mathrm{msg}}^{\mathrm{sp}} \otimes \mathbb{C}^2_{\mathrm{chk}}$ with the check qubit initialized in $|0\rangle_{\mathrm{chk}}$. On the non-rejected branch (private flag $0$), measuring the check qubit yields the accepted state $L_A \rho L_A^\dagger$ on outcome $0$, while outcome $1$ sets Alice's private rejection flag to $1$; if her rejection flag is already $1$ upon entering a turn, she skips $W_A$, keeps her flag at $1$, and writes a fixed dummy state into $\mathcal{H}_{\mathrm{msg}}^{\mathrm{sp}}$ so rejected probability mass never re-enters the accepted branch. The check qubit is then reset and reused in subsequent rounds. If $d_A, d_B$, or $|\Omega|$ are not powers of $2$, embed each register isometrically into physical qubit registers of dimension $2^{\lceil \log_2 d \rceil}$, extending $D_A, D_B$ by zero on unused private directions and extending $L_A, L_B$ by zero on the orthogonal complements of the logical spaces (so unused encoding components are rejected with probability $1$). Both contraction and Eq.~\eqref{eq:sm_sparse_order} (and its vertical counterpart for Bob) hold on the full physical qubit registers, certifying fair honest outcomes and $P^*(\Pi) \le \beta$ by the potential argument of Lemma~\ref{lem:uniform_embed}(ii).
\end{proof}

Notice that commutation $[P, D] = 0$ is essential in Step~1 of Proposition~\ref{prop:sparse_compile}. For a general noncommuting orthogonal projector $P$ and $D \succeq 0$, the inequality $PDP \preceq D$ can fail; for instance, taking $D = \operatorname{diag}(0, 1)$ and $P = \tfrac{1}{2}\begin{pmatrix} 1 & 1 \\ 1 & 1 \end{pmatrix}$ gives $D - PDP = \begin{pmatrix} -1/4 & -1/4 \\ -1/4 & 3/4 \end{pmatrix}$ with determinant $-1/4 < 0$ and negative minimum eigenvalue $(1 - \sqrt{5})/4$.

Applied to our scheduled game of Theorem~\ref{thm:finite_M} and Proposition~\ref{prop:catalyst} (which has $k_A, k_B = O(n^2)$ and $|\Omega_n| = O(n^3)$), different compilation bounds yield the following leading coefficients of $\log_2(1/\epsilon)$ in the honest quantum memory upper bound.
\begin{center}
\setlength{\tabcolsep}{14pt}
\renewcommand{\arraystretch}{1.25}
\begin{tabular}{lc}
\hline\hline
Compilation estimate applied to our scheduled game & Coefficient of $\log_2(1/\epsilon)$ \\
\hline
Point-count bound~\cite[Theorems~2, 3, and~34]{Arora2025b} with naive $\mu_{\max} = O(n^4)$ & $6$ \\
Point-count bound~\cite[Theorems~2, 3, and~34]{Arora2025b} using sparsity $\mu_{\max} = O(n^3)$ & $9/2$ \\
Rectangular coordinate-separated encoding (Lemma~\ref{lem:uniform_embed}; Ref.~\cite{Aharonov2016}) & $4$ \\
Sparse message-space compilation (Proposition~\ref{prop:sparse_compile}) & $7/2$ \\
\hline\hline
\end{tabular}
\end{center}
These are upper bounds on the same scheduled game, not memory lower bounds, and do not claim optimality of the coefficient $7/2$.

\subsection{Catalytic scheduling}
\label{subsec:sm_catalyst}

\begin{figure}[t]
\centering
\includegraphics[width=0.78\textwidth]{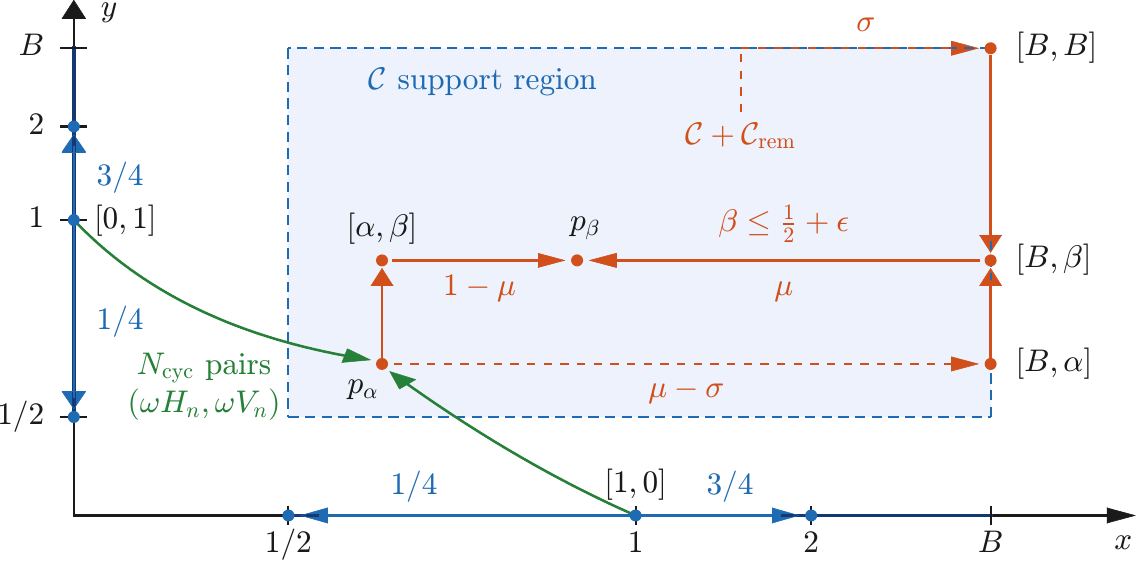}
\caption{Detailed catalytic EBM scheduling in the $(x, y)$ plane (Proposition~\ref{prop:catalyst}; axes not to scale). The ordering $1/2 < \alpha < \beta < 1 < 2 < B$ reflects the parameters in the proof of Theorem~1. Blue arrows mark joint EBM axis splits ($1/4, 3/4$ relative weights conditionally on each reserved half) producing the seeds used to prepare the catalyst $\mathcal{C}$, whose finite support lies inside the shaded region and highlighted axis segments. Green curves indicate the composite action of $N_{\mathrm{cyc}}$ alternating pairs $(\omega H_n, \omega V_n)$ on fixed coordinates. Dashed red paths aggregate the reserved mass $\sigma$ at $[B, B]$ and shift mass $\mu - \sigma$ (with $\mu := \sqrt{\sigma}$) to $[B, \alpha]$; solid red arrows entering a common merge target represent components of a single valid joint transition rather than independent coordinate decreases, culminating in $p_\beta = [\beta, \beta]$ ($\beta \le 1/2 + \epsilon$).}
\label{fig:sm_catalyst}
\end{figure}

\begin{smproposition}[Coordinate-preserving scheduling]\label{prop:catalyst}
Let $(H, V)$ be a valid TIPG obeying $H + V = p_\alpha - p_0$ ($1/2 \le \alpha \le 1$), with $H(0,0) = V(0,0) = 0$ and all nonzero coordinates in $[1/2, B]$ for some $B \ge 2$. Assume that every nonzero horizontal line move of $H$ and every nonzero vertical line move of $V$ is strictly valid. Then for any slacks $\delta, \xi \in (0, 1)$, there exists an alternating EBM point game $(p_j)_{j=0}^{2N_{\mathrm{alt}}}$ from $p_0$ to $p_\beta = [\beta, \beta]$ with $\beta \le \alpha + \delta + \xi$ using
\begin{equation}\label{eq:sm_Nalt}
2N_{\mathrm{alt}} = O\!\left(1 + \frac{(1 + \lVert H \rVert_1)B^2}{\delta^2}\right)
\end{equation}
moves (with an absolute implied constant), such that every intermediate coordinate lies in the union of the original coordinate set of $(H, V)$ with $\{0, 1/2, 2, B, \beta\}$. Moreover, letting $S_A, S_B$ be the global horizontal and vertical coordinate sets of $(p_j)_{j=0}^{2N_{\mathrm{alt}}}$, the global union of all occupied coordinate pairs $\Omega := \bigcup_{j=0}^{2N_{\mathrm{alt}}} \operatorname{supp}(p_j)$ obeys
\begin{equation}\label{eq:sm_global_supp}
|\Omega| \le |\operatorname{supp}(H)| + |\operatorname{supp}(V)| + O(|S_A| + |S_B| + 1).
\end{equation}
\end{smproposition}

\begin{proof}
See Fig.~\ref{fig:sm_catalyst} for the preparation, catalytic cycle, and absorption moves in the $(x, y)$ plane. Since $p_0$ has $x$-marginal $\tfrac{1}{2}[0] + \tfrac{1}{2}[1] \ne [\alpha]$, vertical moves alone cannot reach $p_\alpha$, so $H \ne 0$. Write $H = H^+ - H^-$ with $H^\pm(x,y) := \max(0, \pm H(x,y)) \ge 0$; mass conservation on every horizontal line gives $\lVert H^+ \rVert_1 = \lVert H^- \rVert_1 = \lVert H \rVert_1/2 > 0$. Set
\begin{equation}
\sigma := \left(\frac{\delta}{B}\right)^2 \in \left(0, \frac{1}{4}\right), \qquad \tau_0 := \frac{\sigma}{8}, \qquad \mathcal{C} := \frac{\tau_0 H^-}{\lVert H^- \rVert_1}.
\end{equation}
The catalyst $\mathcal{C}$ has mass $\tau_0$ and is supported in $\operatorname{supp}(H^-) \subseteq (\{0\} \cup [1/2, B])^2 \setminus \{(0,0)\}$.

\emph{Step 1 (Catalyst preparation).}
Reserve mass $\sigma p_0 = \tfrac{\sigma}{2}[0,1] + \tfrac{\sigma}{2}[1,0]$ from $p_0$. Split $[0,1] \to \tfrac{1}{4}[0, 1/2] + \tfrac{3}{4}[0, 2]$ along $x = 0$ and symmetrically $[1,0] \to \tfrac{1}{4}[1/2, 0] + \tfrac{3}{4}[2, 0]$ along $y = 0$. The underlying split $[1] \to \tfrac{1}{4}[1/2] + \tfrac{3}{4}[2]$ is realized by the $2\times 2$ EBM witness $(X_{\mathrm{sp}}, Y_{\mathrm{sp}}, |\psi_{\mathrm{sp}}\rangle)$ verified in Eq.~\eqref{eq:sm_split_witness} of Sec.~\ref{subsec:sm_ebm_loewner}. Scaling $|\psi_{\mathrm{sp}}\rangle$ by $\sqrt{\sigma/2}$ and adding spectator mass (the untouched portion of a configuration left invariant by the transition, realized via a direct sum with a diagonal witness) realizes both splits, leaving reserved mass at $\tau_0[0, 1/2] + \tfrac{3\sigma}{8}[0, 2] + \tau_0[1/2, 0] + \tfrac{3\sigma}{8}[2, 0]$.

Decompose $\mathcal{C} = \mathcal{C}_{>0} + \mathcal{C}_0$ into its restrictions to $\{y > 0\}$ and $\{y = 0\}$ ($\lVert \mathcal{C}_{>0} \rVert_1 + \lVert \mathcal{C}_0 \rVert_1 = \tau_0$). Every $(x, y) \in \operatorname{supp}(\mathcal{C}_{>0})$ obeys $x \ge 0, y \ge 1/2$, and every $(x, 0) \in \operatorname{supp}(\mathcal{C}_0)$ obeys $x \ge 1/2$. Distribute $\mathcal{C}$ in two coordinatewise nondecreasing moves with diagonal EBM witnesses (each move from $x$ to targets $y_j \ge x$ with masses $m_j$ is realized by $X = xI \preceq \operatorname{diag}(y_1, \dots, y_r) = Y$ in $|\psi\rangle = \sum_j \sqrt{m_j}|j\rangle$), first horizontally splitting mass $\lVert \mathcal{C}_{>0} \rVert_1$ from $[0, 1/2]$ along $y = 1/2$ into the $x$-marginal of $\mathcal{C}_{>0}$ while splitting mass $\lVert \mathcal{C}_0 \rVert_1$ from $[1/2, 0]$ along $y = 0$ into $\mathcal{C}_0$, and then vertically raising the mass on $y = 1/2$ along all active $x$-lines into $\mathcal{C}_{>0}$. Preparation takes $O(1)$ directional EBM moves, introduces at most $|S_A|$ intermediate points on $y = 1/2$ and $|S_A|$ points on $y = 0$ plus $O(1)$ seed points, and yields $\tilde{p}_0 := (1 - \sigma)p_0 + \mathcal{C} + \mathcal{C}_{\mathrm{rem}}$, where
\begin{equation}
\mathcal{C}_{\mathrm{rem}} := \frac{3\sigma}{8}[0, 2] + \frac{3\sigma}{8}[2, 0] + (\tau_0 - \lVert \mathcal{C}_{>0} \rVert_1)[0, 1/2] + (\tau_0 - \lVert \mathcal{C}_0 \rVert_1)[1/2, 0]
\end{equation}
is nonnegative, supported in $\{0, 1/2, 2\}^2 \subset [0, B]^2$, and carries mass $7\sigma/8$.

\emph{Step 2 (Catalytic EBM cycle).}
Set $N_{\mathrm{cyc}} := \max(1, \lceil (1 - \sigma)\lVert H^- \rVert_1 / \tau_0 \rceil)$, $\omega := (1 - \sigma)/N_{\mathrm{cyc}}$, and
\begin{equation}
\tilde{p}_j := (1 - \sigma - j\omega)p_0 + j\omega p_\alpha + \mathcal{C} + \mathcal{C}_{\mathrm{rem}} \qquad (0 \le j \le N_{\mathrm{cyc}}).
\end{equation}
In cycle $j + 1$ ($0 \le j < N_{\mathrm{cyc}}$), apply $\omega H$ followed by $\omega V$. After $\omega H$, $\tilde{p}_j + \omega H \ge 0$ because $\omega H^- \le \tau_0 H^-/\lVert H^- \rVert_1 = \mathcal{C}$; after $\omega V$, $H + V = p_\alpha - p_0$ yields $\tilde{p}_j + \omega H + \omega V = \tilde{p}_{j+1} \ge 0$. By positive homogeneity and Lemma~\ref{lem:ebm_compress}(i), every nonzero line component of $\omega H$ and $\omega V$ remains strictly valid under positive scaling, while zero line components are trivially EBM; hence both directional moves are EBM-realizable, and they introduce no new coordinates. Moreover, for every cycle $j$, both $\operatorname{supp}(\tilde{p}_j)$ and $\operatorname{supp}(\tilde{p}_j + \omega H)$ lie inside the fixed union $\operatorname{supp}(p_0) \cup \{(\alpha, \alpha)\} \cup \operatorname{supp}(H) \cup \operatorname{supp}(\mathcal{C}_{\mathrm{rem}})$, independent of $N_{\mathrm{cyc}}$. Each complete pair $(\omega H, \omega V)$ restores the reserve exactly; after $N_{\mathrm{cyc}}$ pairs, we obtain $\tilde{p}_{N_{\mathrm{cyc}}} = (1 - \sigma)p_\alpha + \mathcal{C} + \mathcal{C}_{\mathrm{rem}}$.

\emph{Step 3 (Catalyst absorption).}
Raise all reserved mass $\sigma$ of $\mathcal{C} + \mathcal{C}_{\mathrm{rem}}$ to $[B, B]$ in two orthogonal coordinatewise nondecreasing moves with diagonal EBM witnesses (vertically to $y = B$, occupying at most $|S_A|$ points on $y = B$, then horizontally to $x = B$). If the reserve overlaps the bulk $(1 - \sigma)p_\alpha$ at any coordinate, only the reserved portion is raised, while the overlapping bulk mass is retained as spectator mass. Next, choose $\mu \in (\sigma, 1)$ and shift mass $\mu - \sigma$ from $(1 - \sigma)p_\alpha$ horizontally to $[B, \alpha]$ ($\alpha \le 1 < 2 \le B$), yielding $(1 - \mu)[\alpha, \alpha] + (\mu - \sigma)[B, \alpha] + \sigma[B, B]$. Along $x = B$, the vertical arithmetic mean of $\sigma[B, B] + (\mu - \sigma)[B, \alpha]$ is $\alpha'_v := \alpha + (B - \alpha)\sigma/\mu$; after merging to a common height, the horizontal mean of $1 - \mu$ at $x = \alpha$ and $\mu$ at $x = B$ is $\alpha'_h := \alpha + (B - \alpha)\mu$. Equating $\alpha'_v = \alpha'_h$ fixes
\begin{equation}
\mu := \sqrt{\sigma} = \frac{\delta}{B} \in \left(0, \frac{1}{2}\right), \qquad \alpha' := \alpha'_v = \alpha'_h = \alpha + (B - \alpha)\mu = \alpha + \delta\!\left(1 - \frac{\alpha}{B}\right) \le \alpha + \delta.
\end{equation}
By Lemma~\ref{lem:ebm_compress}, merging to the exact mean $\alpha'$ is not EBM. Lift both merge targets to $\beta := \alpha' + \xi \le \alpha + \delta + \xi$. On $x = B$, merge $\sigma[B, B] + (\mu - \sigma)[B, \alpha]$ vertically to $\mu[B, \beta]$; concavity and strict monotonicity of $F_\lambda$ ($\lambda > 0$) yield
\begin{equation}
(\mu - \sigma)F_\lambda(\alpha) + \sigma F_\lambda(B) \le \mu F_\lambda(\alpha') < \mu F_\lambda(\beta)
\end{equation}
with first-moment gain $\mu\xi > 0$, making this merge strictly valid and directly EBM-realizable by Eq.~\eqref{eq:sm_merge_witness} of Lemma~\ref{lem:ebm_compress}, while simultaneously raising mass $1 - \mu$ along $x = \alpha$ from $[\alpha, \alpha]$ to $[\alpha, \beta]$ via a diagonal EBM witness. Finally, along $y = \beta$, merge $(1 - \mu)[\alpha, \beta] + \mu[B, \beta]$ horizontally to $p_\beta = [\beta, \beta]$; since $(1 - \mu)\alpha + \mu B = \alpha' < \beta$, this merge passes all strict resolvent tests with first-moment gain $\xi > 0$, hence is strictly valid and directly EBM-realizable by Eq.~\eqref{eq:sm_merge_witness}.

Inserting $O(1)$ identity EBM moves enforces strict alternation and an even move count $2N_{\mathrm{alt}} = 2N_{\mathrm{cyc}} + O(1) = O(1 + (1 + \lVert H \rVert_1)B^2/\delta^2)$, proving Eq.~\eqref{eq:sm_Nalt}, with all intermediate coordinates in the original coordinate set of $(H, V)$ together with $\{0, 1/2, 2, B, \beta\}$. Collecting the supports across preparation, all cycles, and absorption establishes Eq.~\eqref{eq:sm_global_supp}.
\end{proof}

\subsection{Resource bounds}
\label{subsec:sm_res_bounds}

\begin{proof}[Proof of Theorem~1 of the main text]
The round lower bound $R(\epsilon) \ge {\rm exp}(c_1\epsilon^{-1/2})$ ($0 < \epsilon < \epsilon_{\mathrm{M}}$) follows from Miller's theorem~\cite[Theorem~8.2]{Miller2020} via the local dilation, output relabeling, and schedule reduction in Sec.~\ref{subsec:sm_model}. For the matching upper bound and logarithmic honest quantum memory bound, set $\epsilon_0 := \min(1/4, \epsilon_{\mathrm{M}})$, fix $0 < \epsilon < \epsilon_0$, and let $n$ be the smallest odd integer satisfying $n \ge \max(101, \sqrt{90/\epsilon})$, so $n = \Theta(\epsilon^{-1/2})$. Theorem~\ref{thm:finite_M}(ii) guarantees
\begin{equation}
\kappa(M_n) < \frac{1}{2} + \frac{45}{n^2} \le \alpha := \frac{1}{2} + \frac{\epsilon}{2} < 1.
\end{equation}

Complete $M_n$ via Proposition~\ref{prop:axis} to a symmetric valid TIPG $(H_n, V_n)$ ending at $p_\alpha$. By Theorem~\ref{thm:finite_M}(iii), $H_n(0,0) = V_n(0,0) = 0$, all nonzero coordinates lie in $[1/2, n^4]$, $\lVert H_n \rVert_1 + \lVert V_n \rVert_1 \le e^{102n} + 3$, and $|\operatorname{supp}(H_n)|, |\operatorname{supp}(V_n)| \le \operatorname{nnz}(M_n) + 2|S_n| + 2 = O(n^3)$. Summing $H_n + V_n = p_\alpha - p_0$ over $y$ uses vertical mass conservation ($\sum_y V_n(x,y) = 0$) to yield the $x$-marginal $H_{n,x} = [\alpha] - \tfrac{1}{2}[0] - \tfrac{1}{2}[1]$; since $0, \alpha, 1$ are distinct, the triangle inequality gives $\lVert H_n \rVert_1 \ge \lVert H_{n,x} \rVert_1 = 2$, so $1 + \lVert H_n \rVert_1 = O(\lVert H_n \rVert_1)$. Set $S_n' := S_n \cup \{\alpha\}$ (adjoining a zero row and zero column with $\pi_\alpha = 0$ if $\alpha \notin S_n$); the same symbol $M_n$ denotes its zero extension to $S_n'$. The horizontal weights are $H_n(\alpha/r, \alpha/s) = \tfrac{1}{2}(M_n)_{rs}$, $H_n(0, \alpha/s) = -\tfrac{1}{2}\pi_s$, and $H_n(\alpha/s, 0) = \tfrac{1}{2}(\pi_s - \delta_{s,\alpha})$ for $r, s \in S_n'$.

We verify strict line validity for every nonzero horizontal line move of $H_n$ (vertical lines of $V_n = H_n^\top$ follow by symmetry). For every $s \in S_n$, applying Eq.~\eqref{eq:sm_strict_res} at $z = \alpha/\lambda > 0$ and $z = 0$ gives
\begin{equation}
\begin{aligned}
\sum_{x} F_\lambda(x)H_n(x, \alpha/s) &= \frac{\alpha}{2\lambda}\sum_{r\in S_n} \frac{(M_n)_{rs}}{r + \alpha/\lambda} > 0 \qquad (\lambda > 0), \\[2pt]
\sum_{x} x\,H_n(x, \alpha/s) &= \frac{\alpha}{2}\sum_{r\in S_n} \frac{(M_n)_{rs}}{r} > 0.
\end{aligned}
\end{equation}
If $\alpha \notin S_n$, the adjoined zero row and column yield the zero move on $y = 1$ while contributing $-\tfrac{1}{2}[1,0]$ on $y = 0$. Along $y = 0$, the strict gap $\alpha > \kappa(M_n)$ and Jensen's inequality give, for all $\lambda > 0$,
\begin{equation}
\begin{aligned}
\sum_{x} F_\lambda(x)H_n(x, 0) &= \frac{1}{2}\sum_{s\in S_n} \frac{\pi_s}{1 + \lambda s/\alpha} - \frac{1}{2(1 + \lambda)} \ge \frac{1}{2}\!\left(\frac{1}{1 + \lambda\kappa(M_n)/\alpha} - \frac{1}{1 + \lambda}\right) > 0, \\[2pt]
\sum_{x} x\,H_n(x, 0) &= \frac{\alpha}{2}\!\left(\sum_{s\in S_n} \frac{\pi_s}{s} - \frac{1}{\alpha}\right) \ge \frac{\alpha}{2}\!\left(\frac{1}{\kappa(M_n)} - \frac{1}{\alpha}\right) > 0.
\end{aligned}
\end{equation}

Applying Proposition~\ref{prop:catalyst} with $B = n^4$ and $\delta = \xi = \epsilon/4$ yields an alternating EBM point game $(p_j)_{j=0}^{2N_{\mathrm{alt}}}$ from $p_0$ to $p_\beta = [\beta, \beta]$ with $\beta \le 1/2 + \epsilon$. Using $1 + \lVert H_n \rVert_1 = O(\lVert H_n \rVert_1)$ and $\epsilon^{-2} \le n^4/90^2$, the move count obeys Eq.~(7) of the main text,
\begin{equation}
2N_{\mathrm{alt}} = O\!\left(1 + \frac{\lVert H_n \rVert_1 B^2}{\epsilon^2}\right) = O(e^{102n} n^{12}) \le \exp(O(n)) = \exp\!\big(O(\epsilon^{-1/2})\big).
\end{equation}
Every intermediate coordinate lies in $Z_n := \{\alpha/s : s \in S_n\} \cup \{0, 1, 1/2, 2, B, \beta\}$, so the global horizontal and vertical coordinate sets $S_A, S_B \subseteq Z_n$ satisfy $k_A := |S_A| \le |S_n| + 6 = O(n^2)$ and $k_B := |S_B| \le |S_n| + 6 = O(n^2)$, with $0, 1, \beta \in S_A \cap S_B$. Moreover, by Eq.~\eqref{eq:sm_global_supp}, the global union $\Omega_n := \bigcup_{j=0}^{2N_{\mathrm{alt}}} \operatorname{supp}(p_j)$ satisfies $|\Omega_n| \le |\operatorname{supp}(H_n)| + |\operatorname{supp}(V_n)| + O(n^2) = O(n^3)$.

By Proposition~\ref{prop:sparse_compile}, reverse-time compilation on fixed logical registers of dimensions $d_A = 2k_A$, $d_B = 2k_B$, and $d_{\mathrm{msg}} = |\Omega_n|$ yields a finite-dimensional, stand-alone WCF protocol $\Pi_\epsilon$ with fair honest outcomes, $P^*(\Pi_\epsilon) \le \beta \le 1/2 + \epsilon$, and round count $r(\Pi_\epsilon) \le 2N_{\mathrm{alt}} + O(1) \le {\rm exp}(c_2\epsilon^{-1/2})$. Including $O(1)$ reusable private flag and check qubits and power-of-two register rounding (via the physical-register extension in Proposition~\ref{prop:sparse_compile}), the peak honest quantum memory obeys Eq.~(8) of the main text,
\begin{equation}
\begin{aligned}
q(\Pi_\epsilon) &\le \lceil\log_2(2k_A)\rceil + \lceil\log_2(2k_B)\rceil + \lceil\log_2|\Omega_n|\rceil + O(1) \\[2pt]
&\le \log_2(k_A k_B |\Omega_n|) + O(1) \le 7\log_2 n + O(1) = \frac{7}{2}\log_2(1/\epsilon) + O(1),
\end{aligned}
\end{equation}
where the $O(1)$ term is bounded independently of $\epsilon$. This completes the proof of Theorem~1 of the main text.
\end{proof}

\begin{smcorollary}[Bias-round trade-off and budget-dependent memory]\label{cor:eps_opt}
Define $\epsilon_{\mathrm{opt}}(T) := \inf_{r(\Pi)\le T}[P^*(\Pi) - 1/2]$ over all finite-dimensional, stand-alone quantum WCF protocols with fair honest outcomes exchanging at most $T$ messages. Then $\epsilon_{\mathrm{opt}}(T) = \Theta((\ln T)^{-2})$ as $T \to \infty$. Moreover, for every sufficiently large integer $T$, there exists a fair stand-alone protocol $\Pi^{(T)}$ with $r(\Pi^{(T)}) \le T$ and $P^*(\Pi^{(T)}) - 1/2 \le c_2^2/(\ln T)^2$ that uses peak honest quantum memory at most $7\log_2\ln T + O(1)$ qubits and at most $3\log_2\ln T + O(1)$ qubits per transmitted message.
\end{smcorollary}

\begin{proof}
Let $c_1, c_2, \epsilon_0 > 0$ be the constants in Theorem~1 ($c_1 \le c_2$), and consider any integer $T > {\rm exp}(c_2\epsilon_0^{-1/2})$. Setting $\epsilon_T := c_2^2/(\ln T)^2 \in (0, \epsilon_0)$, Theorem~1 supplies a protocol $\Pi^{(T)} := \Pi_{\epsilon_T}$ with $P^*(\Pi^{(T)}) - 1/2 \le \epsilon_T$ and $r(\Pi^{(T)}) \le {\rm exp}(c_2\epsilon_T^{-1/2}) = T$, giving $\epsilon_{\mathrm{opt}}(T) \le c_2^2/(\ln T)^2$. Substituting $1/\epsilon_T = (\ln T)^2/c_2^2$ into Eq.~(2) of the main text gives $q(\Pi^{(T)}) \le (7/2)\log_2[(\ln T)^2/c_2^2] + O(1) = 7\log_2\ln T + O(1)$, while for the associated construction order $n_T = \Theta(\epsilon_T^{-1/2}) = \Theta(\ln T)$, the sparse message register of dimension $|\Omega_{n_T}| = O(n_T^3) = O((\ln T)^3)$ uses $\lceil\log_2|\Omega_{n_T}|\rceil \le 3\log_2\ln T + O(1)$ qubits per transmission (hence at most $3T\log_2\ln T + O(T)$ total transmitted qubits; note that Miller's lower bound constrains message count rather than message width or total qubit volume).

Conversely, no finite-message protocol can achieve $P^*(\Pi) = 1/2$, as letting $\eta \to 0^+$ in $r(\Pi) \ge R(\eta) \ge {\rm exp}(c_1\eta^{-1/2})$ diverges. For any protocol $\Pi$ with $r(\Pi) \le T$, write $b(\Pi) := P^*(\Pi) - 1/2 > 0$. If $b(\Pi) \in (0, \epsilon_0)$, then $T \ge R(b(\Pi)) \ge {\rm exp}(c_1 b(\Pi)^{-1/2})$ gives $b(\Pi) \ge c_1^2/(\ln T)^2$; if instead $b(\Pi) \ge \epsilon_0$, then $c_1 \le c_2$ and $T > {\rm exp}(c_2\epsilon_0^{-1/2})$ imply $b(\Pi) \ge \epsilon_0 \ge (c_1/c_2)^2\epsilon_0 > c_1^2/(\ln T)^2$. Taking the infimum over $r(\Pi) \le T$ yields
\begin{equation}
\frac{c_1^2}{(\ln T)^2} \le \epsilon_{\mathrm{opt}}(T) \le \frac{c_2^2}{(\ln T)^2} \qquad \text{for all integers } T > \exp(c_2\epsilon_0^{-1/2}),
\end{equation}
establishing $\epsilon_{\mathrm{opt}}(T) = \Theta((\ln T)^{-2})$.
\end{proof}

\bibliography{Refs}